\pdfoutput=1
\documentclass[acmsmall,screen,nonacm]{acmart}
\AtBeginDocument{%
  }

\setcopyright{acmlicensed}
\copyrightyear{2018}
\acmYear{2018}
\acmDOI{XXXXXXX.XXXXXXX}
\acmConference[Conference acronym 'XX]{Make sure to enter the correct
  conference title from your rights confirmation email}{June 03--05,
  2018}{Woodstock, NY}
\acmISBN{978-1-4503-XXXX-X/2018/06}

\usepackage{listings}
\usepackage{url}
\usepackage[frozencache]{minted}
\usepackage{mathpartir}
\usepackage{cleveref}
\usepackage{xspace}
\usepackage{subcaption}
\usepackage{stmaryrd}

\newcommand{\myparagraph}[1]{\smallskip\noindent\textbf{#1}}

\newcommand{\comments}{false}
\usepackage{ifthen}

\newcommand{\longversion}{false}
\newif\iflong
\ifthenelse{\equal{\longversion}{true}}{\longtrue}{\longfalse}
\newcommand{\longonly}[1]{\iflong#1\fi}

\newcommand{\withappendix}{true}
\newif\ifappendix
\ifthenelse{\equal{\withappendix}{true}}{\appendixtrue}{\appendixfalse}

\ifthenelse{\equal{\comments}{true}}
{
  \DeclareRobustCommand{\son}[1]{ {\begingroup\color{red!60!black}{(Son) #1}\endgroup} }
  \DeclareRobustCommand{\af}[1]{ {\begingroup\color{green!60!black}{(Aymeric) #1}\endgroup} }
  \DeclareRobustCommand{\gb}[1]{ {\begingroup\color{blue!60!green}{(Guillaume) #1}\endgroup} }
}
{
  \DeclareRobustCommand{\son}[1]{ {} }
  \DeclareRobustCommand{\af}[1]{ {} }
  \DeclareRobustCommand{\gb}[1]{ {} }
}
\begin{document}

\title{Borrow Calculus: a Sound Type System for Fine-grained Borrow Checking}

\author{Son Ho}
\authornote{Work performed while at Microsoft Azure Research.}
\email{sonho@google.com}
\affiliation {
  \institution{Google}
  \country{France}
}
\orcid{0000-0003-3297-9156}

\author{Guillaume Boisseau}
\email{guillaume.boisseau@inria.fr}
\affiliation{%
  \institution{Inria}
  \country{France}
}
\orcid{0000-0001-5244-893X}

\author{Aymeric Fromherz}
\email{aymeric.fromherz@inria.fr}
\affiliation{%
  \institution{Inria}
  \country{France}
}
\orcid{0000-0003-2642-543X}

\renewcommand{\shortauthors}{Ho et al.}
\newcommand*{\li}{\lstinline[keywordstyle=\ttfamily\color{black},basicstyle=\ttfamily\color{black},commentstyle=\ttfamily\color{black}]}

%% Notations for the borrow calculus
\newcommand{\kw}[1]{\mathtt{#1}}
\newcommand{\ov}[1]{\overrightarrow{#1}}
\newcommand{\optl}[1]{#1^{?}}
\newcommand{\kmut}{\kw{mut}}
\newcommand{\tmutb}[3]{\&#1\,\kmut\,(#2 \mid #3)}
\newcommand{\stmutb}[2]{\&#1\,\kmut\,#2}
\newcommand{\tshrb}[2]{\&#1\,#2}
\newcommand{\tresb}[4]{\&#1\,\kw{res}\,#2\;#3\,#4}
\newcommand{\tmutl}[2]{\lfloor #1\,\kmut\,#2 \rfloor}
\newcommand{\tshrl}[2]{\lfloor #1\,#2 \rfloor}
\newcommand{\tresl}[5]{\lfloor #1\,\kw{res}\,(#2 \mid #3)\;#4\,#5 \rfloor}
\newcommand{\tbox}[1]{\kw{Box}\langle #1 \rangle}
\newcommand{\tadt}[3]{#1\langle #2, #3 \rangle}
\newcommand{\dcons}[2]{#1.C_{#2}}
\newcommand{\tcons}[4]{\dcons{#1}{#2}\langle #3 \rangle\,#4}
\newcommand{\tbot}[1]{\bot(#1)}
\newcommand{\tfnptr}[4]{\kw{for}\langle #1 \rangle\,\kw{fn}(#3) \to #4\;\kw{where}\;#2}
\newcommand{\tsymb}[2]{#1 : #2}
\newcommand{\tite}[3]{\mathsf{if}\;#1\;\mathsf{then}\;#2\;\mathsf{else}\;#3}
\newcommand{\tvariantsset}[3]{#1\langle #2 \rangle.\{#3\}}
\newcommand{\lbound}[2]{\langle #1, #2 \rangle}
\newcommand{\lftCstrs}{\mathcal{C}}
% Rust-style lifetime ('a), for the examples
\newcommand{\rlft}[1]{\text{\texttt{\textquotesingle#1}}}
\newcommand{\tlit}{\tau_{\mathit{lit}}}
\newcommand{\tint}{\tau_{\mathit{int}}}
\newcommand{\vlit}{\mathit{lit}}
\newcommand{\tbool}{\kw{bool}}
\newcommand{\tu}[1]{\kw{u#1}}
\newcommand{\ti}[1]{\kw{i#1}}
\newcommand{\tusize}{\kw{usize}}
\newcommand{\tisize}{\kw{isize}}
\newcommand{\ktrue}{\kw{true}}
\newcommand{\kfalse}{\kw{false}}

% Places, operands, rvalues, statements
\newcommand{\pempty}{[\,]}
\newcommand{\emove}[1]{\kw{move}\,#1}
\newcommand{\ecopy}[1]{\kw{copy}\,#1}
% An empty 3rd argument (lifetimes) is omitted
\NewDocumentCommand{\ocons}{m m m m m}{\dcons{#1}{#2}\langle \IfBlankF{#3}{#3, }#4 \rangle(#5)}
\newcommand{\embrw}[1]{\&\kmut\,#1}
\newcommand{\ebrw}[1]{\&#1}
\newcommand{\erbrw}[1]{\&\kw{res}\,#1}
\newcommand{\tpbrw}[1]{\erbrw{#1}}
\newcommand{\ecast}[2]{#1\;\kw{as}\;#2}
\newcommand{\enew}[1]{\kw{new}\,#1}
\newcommand{\efnptr}[4]{\kw{for}\langle #2 \rangle\,#1\langle #3, #4 \rangle}
\newcommand{\badd}{+}
\newcommand{\bsub}{-}
\newcommand{\bmul}{*}
\newcommand{\sblock}{\mathit{block}}
\newcommand{\eassign}[2]{#1 := #2}
\newcommand{\eabort}{\kw{abort}}
\newcommand{\efree}[1]{\kw{free}\,#1}
\newcommand{\ecall}[5]{#1 := #2\langle #3, #4 \rangle(#5)}
\newcommand{\ecallptr}[4]{#1 := #2\langle #3 \rangle(#4)}
\newcommand{\ereturn}{\kw{return}}
\newcommand{\ebreak}[1]{\kw{break}\,#1}
\newcommand{\econtinue}[1]{\kw{continue}\,#1}
\newcommand{\enop}{\kw{nop}}
\newcommand{\eswitch}[3]{\kw{switch}\;#1\;\{\,#2\;#3\,\}}
\newcommand{\ematch}[2]{\kw{match}\;#1\;\{\,#2\,\}}
\newcommand{\eloop}[1]{\kw{loop}\;\{\,#1\,\}}
\newcommand{\bnil}{[\,]}
\newcommand{\bcons}[2]{#1 :: #2}

% Judgements (same arguments as in typst; blank context arguments are omitted)
\ExplSyntaxOn
\seq_new:N \l__bc_ctx_seq
% \bcctx{a;b;c}: the non-blank items among a, b, c, separated by commas
\NewDocumentCommand{\bcctx}{m}
  {
    \group_begin:
    \seq_set_split:Nnn \l__bc_ctx_seq { ; } { #1 }
    \seq_remove_all:Nn \l__bc_ctx_seq { }
    \seq_use:Nn \l__bc_ctx_seq { , }
    \group_end:
  }
\ExplSyntaxOff
\newcommand{\ldead}[1]{\kw{dead}(#1)}
\newcommand{\jlftle}[3]{#1 \vdash #2 \le #3}
\newcommand{\jlftlive}[2]{#1 \vdash #2}
\newcommand{\jallvalid}[2]{#1 \vdash \kw{valid}(#2)}
\newcommand{\jreorg}[6]{\bcctx{#1;#2} \vdash #3, #4 \Rrightarrow #5, #6}
\newcommand{\pendablelifetimectx}[2]{\kw{endable\_lifetime\_ctx}(#1, #2)}
\newcommand{\lfrozen}[1]{\kw{frozen}(#1)}
\newcommand{\pendable}[4]{\bcctx{#1;#2;#3} \vdash \kw{end}(#4)}
\newcommand{\jend}[4]{\bcctx{#1;#2} \vdash #3 \simeq #4}
\newcommand{\jsubenv}[5]{\bcctx{#1;#2;#3} \vdash #4 \le #5}
\newcommand{\lsubst}[2]{#1(#2)}
\newcommand{\vcovar}{+}
\newcommand{\vcontra}{-}
\newcommand{\vinv}{=}
\newcommand{\jdeclsborrowcheck}[1]{\vdash #1}
\newcommand{\plEvalProgram}[5]{#1 \vdash_{#2} #3(#4) \Downarrow #5}
\newcommand{\ooutoffuel}{\kw{out\_of\_fuel}}
\newcommand{\oabort}{\kw{abort}}
% Unnumbered theorems (defined like acmart's numbered ones)
\AtEndPreamble{\theoremstyle{acmplain}\newtheorem*{theorem*}{Theorem}}
\newcommand{\mfnptr}{\kw{fnptr}}
\newcommand{\pshare}[1]{\kw{share}(#1)}
\newcommand{\plftfilter}[3]{\kw{filter}_{#1, #2}(#3)}
\newcommand{\lconstr}[2]{#1 \le #2}
\newcommand{\lclosure}[2]{\kw{closure}(#1, #2)}
\newcommand{\lkill}[2]{#1 \setminus \lclosure{#1}{#2}}
\newcommand{\jsubtype}[6]{\bcctx{#1;#2;#3;#4} \vdash #5 \le #6}
% The mode (5th argument) is a superscript; an empty mode means out
\NewDocumentCommand{\jforgetbc}{m m m m m m}{\bcctx{#1;#2;#3;#4} \vdash \kw{forget}\IfBlankF{#5}{^{#5}}(#6)}
\newcommand{\kin}{\kw{in}}
\newcommand{\kout}{\kw{out}}
\newcommand{\jevalstmt}[6]{\bcctx{#1;#2;#3;#4} \vdash #5 \Downarrow #6}
\newcommand{\kOut}{\kw{Out}}
\newcommand{\jeval}[7]{\bcctx{#1;#2;#3;#4} \vdash #5 \Downarrow #6, #7}
\newcommand{\jcopy}[4]{\bcctx{#1;#2} \vdash \kw{copy}(#3) = #4}
\NewDocumentCommand{\jcompat}{m m m}{\IfBlankF{#1}{#1 \vdash} #2 \sim #3}
\newcommand{\pmoveable}[3]{\bcctx{#1;#2} \vdash \kw{move}(#3)}
\newcommand{\jtyvar}[3]{#1 \vdash #2 : #3}
\newcommand{\jtycopy}[2]{\jtyvar{#1}{#2}{\kw{Copy}}}
\newcommand{\jtymove}[2]{\jtyvar{#1}{#2}{\kw{Move}}}
\newcommand{\jtyforget}[2]{\jtyvar{#1}{#2}{\kw{Forget}}}
\newcommand{\kimmut}{\kw{immut}}
% Arrow of place evaluation with the capability above it; the starred version
% (for running text) hides the height of the capability to preserve the line spacing
\newcommand{\placearrow}[2]{\mathrel{\overset{\IfBooleanTF{#1}{\smash}{}{\makebox[0pt]{$\scriptstyle #2$}}}{\Rightarrow}}}
\NewDocumentCommand{\jplace}{s m m m m m}{#2 \vdash #3 \placearrow{#1}{#4} #5, #6}
% (an empty path argument is omitted)
\NewDocumentCommand{\jplaceg}{s m m m m m m}{\bcctx{#2;#3} \vdash #4 \placearrow{#1}{#5} \bcctx{#6;#7}}
\NewDocumentCommand{\jplacetyg}{s m m m m m m}{#2 \vdash #3[#4] \placearrow{#1}{#5} \bcctx{#6;#7}}
\newcommand{\plfts}[1]{\kw{lifetimes}(#1)}
\newcommand{\knoshrderef}{\kw{no\text{-}deref\text{-}shared}}
\newcommand{\kderef}[1]{\kw{deref}(#1)}
\newcommand{\pconcat}{\mathbin{+\!\!+}}
\newcommand{\mregular}{\kw{regular}}
\newcommand{\mshared}{\kw{shared}}
\newcommand{\jmsubtype}[7]{\bcctx{#1;#2;#3;#4;#5} \vdash #6 \le #7}
\NewDocumentCommand{\jplacety}{s m m m m m}{\vdash #2[#3] \placearrow{#1}{#4} #5, #6}
\newcommand{\jread}[3]{\vdash #1[#2] = #3}
\newcommand{\jreadty}[3]{\vdash #1[#2] = #3}
\newcommand{\elookup}[2]{#1[#2]}
\newcommand{\efindpos}[2]{\kw{pos}(#1, #2)}
\newcommand{\tpath}[2]{(#1, #2)}
\newcommand{\jwrite}[4]{\vdash #1[#2] \leftarrow #3 = #4}
\newcommand{\runit}{()}
% Short maps-to arrow (used for environment bindings, substitutions)
\newcommand{\shortmapsto}{\mathrel{\mapstochar\shortrightarrow}}
\newcommand{\ostate}[3]{\bcctx{#1;#2;#3}}

% Rule names: \rulename defines a link target (on its first occurrence), \ruleref links to it
\newcommand{\rulename}[1]{%
  \ifcsname bcrule@#1\endcsname\textsc{#1}%
  \else\expandafter\gdef\csname bcrule@#1\endcsname{}\hypertarget{rule:#1}{\textsc{#1}}\fi}
\newcommand{\ruleref}[1]{\hyperlink{rule:#1}{\textsc{#1}}}
% Label a line of a minted snippet (creates a link anchor on the line)
\newcommand{\lnlabel}[1]{\phantomsection\label{#1}}

\begin{abstract}

Spearheaded by the success of Rust, borrow checking is nowadays considered
a practical approach to guarantee the memory safety of industrial-grade software.
However, while the core ideas behind borrow checking are well understood,
their application to real-world, feature-rich languages is tricky.
Despite significant effort to improve the precision and correctness of
existing borrow checkers, some borrowing patterns remain out of reach,
forcing users to resort to unsafe code that defeats the purpose of borrow checking.
Worse, the interaction between advanced language features can lead to subtle
unsoundnesses.

To address these issues, this paper investigates foundations for fine-grained
borrow checking of a realistic language.
We propose a novel ownership-based type system to
extend the expressiveness of Rust-like borrow checking,
which generalizes mutable borrows by separating between
a current and a promised type, and additionally supports concepts
such as loans as first-class types.
Our work applies to a Rust-inspired language which includes features like type polymorphism,
function pointers, recursive datatypes, and self-referential types; we prove in Lean its
soundness with respect to a low-level, heap-based semantics.
Based on this approach, we finally implement a prototype borrow checker
for Rust, and empirically show that it supports the majority of the \li`rustc`
borrow-checking test suite, furthermore providing foundations for future extensions
of the language.
\end{abstract}

\maketitle

\section{Introduction}
% 2 pages

Low-level languages like C or C++ have long
suffered from memory safety violations, leading to high-impact vulnerabilities~\cite{sokmemory}.
To address this issue, seminal work on Cyclone~\cite{jim2002cyclone} proposed a combination
of region-based memory management~\cite{tofte97regions,grossman02regions} with affine typing
to statically guarantee the memory safety of programs written in a dialect of C.
These ideas led to a flourishing line of research and
further evolved to an industrial level: they form the cornerstone of
Rust~\cite{klabnik2023rust}, whose
\emph{borrow checker} has been a resounding success for writing safe software at
scale~\cite{whitehouse2024,rustlinux,rustmostpopular}.

Operating on a real-world language, to be sound, the Rust borrow checker however cannot be
complete.
This leads developers to either rewrite parts of their programs to avoid
problematic borrowing patterns, or to rely on unsafe blocks, thus losing
static safety guarantees.
As a consequence, several efforts have evolved the Rust borrow checker
to gain precision over time, first with the non-lexical lifetimes (NLL)
rework~\cite{nllstable},
and more recently with the two iterations of the Polonius
borrow checker
that rely on flow-sensitive analyses~\cite{polonius,poloniusalpha}.

Developing increasingly precise borrow checking for a complex language is however tricky:
subtle interactions between advanced features can lead to unsoundnesses,
defeating the purpose of borrow checking~\cite{sim2026rust}.
Case in point, subtyping of function pointers
led to one of the oldest soundness issues in \li`rustc`~\cite{rust25860}.
This raises the need for solid, formal foundations for borrow checking,
justifying existing designs while opening avenues for sound extensions
and improvements.

To tackle this issue, several works formally studied the essence of
borrowing~\cite{ho2024sound,wagner2025,nowacki2026borrow,marshall2024ownership,rustbelt,lorenzen2024oxcaml}.
These works however typically focus on core calculi that either fail to
capture the most subtle borrow patterns, or cannot encode advanced language
features, preventing their application to full-fledged languages like Rust.
Building on this line of research, we investigate a fine-grained borrow-checking
system applicable to realistic languages, supported by a formal soundness argument.
This system justifies relaxations to existing borrow-checking constraints
while capturing ongoing extensions to the Rust language.
We present our core contributions next.

\myparagraph{The Borrow Calculus.}
We introduce a novel language and
type system, the Borrow Calculus (BC).
BC is a feature-rich language adapted from \li`rustc`'s MIR
(Mid-Level Intermediate Representation)~\cite{mir} which includes, e.g., function
pointers and recursive, polymorphic data types, self-referential types, and comes equipped with
an expressive ownership-based type system.
As Rust's borrow-checkers rely on dataflow analyses to properly track, e.g.,
moved or borrowed values, we define BC as a flow-sensitive type system.
BC supports shared, mutable and two-phase borrows~\cite{twophaserust},
and can validate some programs too subtle for \li`rustc`'s existing
borrow checkers (\Cref{sec:example}).
Its expressivity relies on three key ingredients.
First, BC's mutable borrows separate between a \emph{current} type, that applies to the value
they currently have access to, and a \emph{promised} type, that captures
the contract the value should satisfy when the borrow ends;
this allows us, e.g., to support complex reborrowing patterns.
Second, compared to \li`rustc`, we relax constraints between lifetimes.
For instance, when considering nested borrows, we do not require the inner
borrows to outlive the outer borrows.
Third, our language includes a wider range of first-class types.
For instance, we define a type for places that have been borrowed, commonly called
loans;
being first-class, this type can be used in datatype definitions
and function signatures, as well as for polymorphic type instantiations.

\myparagraph{Soundness.}
To reason about the soundness of our approach, we define a 
low-level semantics for BC, inspired by CompCert's CLight,
where borrows are modeled as pointers into a heap of structured values.
Building on this semantics, we then establish that successful borrow checking
guarantees safe, low-level program executions.
To achieve this, we interpret our type system as an operational semantics
for BC where types are seen as values, and frame the soundness theorem
as a simulation between this high-level semantics and BC's low-level semantics.
The proof is mechanized in Lean~\cite{borrow-calculus-repo}, totalling 964k lines of code.

\myparagraph{Comparison with Rust.}
To evaluate the expressiveness and applicability of our approach,
we finally investigate its integration into Rust.
To this end, we develop a prototype implementation of a borrow checker
on top of MIR.
As a language, Rust provides language features which are not natively supported by BC.
To analyze existing Rust programs, we first show that several idioms,
including destructors (drops in Rust parlance) and panics along with the
corresponding unwinding, can be naturally encoded in BC.
For the remaining features, such as traits,
arrays, or consts, we rely on partial, trusted extensions whose formalization we leave
for future work.

We evaluate our implementation on the \li`rustc` borrow-checking test suite.
We observe that, despite being a prototype, our borrow checker supports
the majority of the existing \li`rustc` tests, largely agreeing with the
existing borrow checkers.
For several tests rejected by our implementation, we encode the
corresponding programs in our mechanized Lean semantics and formally
exhibit a successful borrow-checking derivation, hinting at possible
algorithmic improvements.
Finally, we show that BC
provides foundations for recently proposed extensions of Rust, such as owned
(\li`&own T`) and uninitialized (\li`&uninit T`) references~\cite{ownrefs,boisseau25algebra}.

\myparagraph{}
The rest of the paper is organized as follows. \Cref{sec:example} introduces the key ideas of
BC through an example; \Cref{sec:formal} presents the type system and its
soundness theorem; \Cref{sec:evaluation} describes the integration of BC into Rust, and
\Cref{sec:related} discusses related work.

\section{Borrow Checking by Example}
\label{sec:example}
% (running example, for high-level idea of our system, 4 pages):

Designing a type system for an ownership-based language with borrows is challenging
for several reasons.
First, such a system needs to precisely track strong updates performed by, e.g., moving
values.
%;this naturally fits into a flow sensitive type system.
Moreover, borrows introduce non-local constraints:
when terminating a lifetime, the corresponding strong updates are global, further
complexifying the analysis.
Solving these problems requires combining several ideas that we
present through an example, shown in \Cref{fig:mutiter}.
On the left is an iterator over a mutably borrowed linked list,
written in Rust.
On the right is the same example with explicit semantic details that typically
appear only in the MIR.

\begin{figure}
\begin{minipage}[t]{0.45\textwidth}
\vspace{0pt}
\begin{minted}[xleftmargin=2em,fontsize=\small,escapeinside=@@]{rust}
enum List<T> {
  Nil, Cons(T, Box<List<T>>)
}
fn next<'a, 'b, T>(
  it : &'a mut &'b mut List<T>)
  -> Option<&'b mut T> {
  match it {
    | List::Nil => None,
    | List::Cons(hd, tl) => {
      *it = &mut *tl;
      return Some(hd); } } }
\end{minted}
\end{minipage}%
\begin{minipage}[t]{0.55\textwidth}
\vspace{0pt}
\begin{minted}[linenos,firstnumber=1,xleftmargin=2em,fontsize=\small,escapeinside=``]{rust}
fn next<'a, 'b, T>(
  it : &'a mut &'b mut List<T>)
  -> Option<&'b mut T>
  where 'a `\ensuremath{\le}` 'b {
  match **it { `\lnlabel{ln:match}`
    | List::Nil => None,
    | List::Cons => {
      let hd = &mut (**it as Cons).0;`\lnlabel{ln:iter-hd}`
      let tl = &mut (**it as Cons).1;`\lnlabel{ln:iter-tl}`
      *it = &mut *tl;`\lnlabel{ln:iter-it}`
      @out = Some(move hd); return;`\lnlabel{ln:iter-return}` } } }
\end{minted}
\end{minipage}
\caption{A Mutable Iterator: in Rust surface syntax (left), with explicit ownership operations (right)}
\label{fig:mutiter}
\end{figure}

The \li`List` datatype is parameterized by a type \li`T`,
and consists of two variants: the \li`Nil` constructor for the empty list,
and the \li`Cons` constructor that carries an element of type \li`T`
and a heap-allocated owning pointer to the tail of the list, \li`Box<List<T>>`.
We use \li`&mut &mut List<T>` as an iterator over a (borrowed) list,
where each call to the \li`next` function returns
a mutable reference to the next list element, encapsulated in an option
type to cover the case where the list is empty.
Each reference (also called borrow) is associated with a lifetime, here 
\li`'a` or \li`'b`, which
specify when a reference is valid. The constraint $\rlft{a} \le \rlft{b}$ captures that the inner reference must be valid at least as long as the outer reference;
in Rust parlance, we say that \li`'b` outlives \li`'a`\footnote{For nested borrows, Rust
leaves the outlive relation between the inner and outer lifetimes implicit. We discuss in
\Cref{sec:nested} the advantages of making it explicit.}.

Despite its apparent simplicity, type-checking this function requires
reasoning about subtle borrowing patterns that leverage all the key components of our
system.
Interestingly, none of \li`rustc`'s existing or proposed borrow checkers
are able to conclude about its safety.
In the rest of this section, we present how our system allows borrow-checking this program.

\paragraph{A Flow-Sensitive Type System.}
To properly track strong updates,
we design BC as a flow-sensitive type system, meaning that each local variable
may take a different type at each program point.
We store the borrowing information as a mapping from variables
to types, ranging over literals and different kinds of loans and borrows, as well as composite elements such as structs or abstract data types.
When entering the function, this environment therefore consists of the mapping $\mathit{it} \shortmapsto \stmutb{\rlft{a}}{\stmutb{\rlft{b}}{\kw{List}\langle \kw{T}\rangle}}$,
complemented with the lifetime constraint $\rlft{a} \le \rlft{b}$.

\paragraph{Tracking Variants.}
Pattern matching requires tracking active variants: we solve this with
\emph{variant} types.
Here \li`**it` is a place of type \li`List<T>`, and control-flow branches
to either the \li`Nil` or \li`Cons` case.
To reflect this, in the \li`Cons` branch, BC updates the place associated to
\li`**it` with type \li`List::Cons(T, Box<List<T>>)`;
this allows safely accessing the variant fields in that branch.

\paragraph{Extending Borrows with Dual Types.}
We now turn to the most important component of BC.
Upon creating a mutable borrow for a given lifetime,
the lender temporarily loses access to its
value, while the borrower gets full mutable permission: it may read
it, write it, or even invalidate it by, e.g., being itself (re-)borrowed.
This permission is however not without limits:
the borrower must guarantee that the lender recovers a valid value
once the lifetime ends.
In BC, we capture this by separating the type $\tmutb{\rlft{a}}{\tau_p}{\tau_c}$
of \emph{mutable borrows}
between a \emph{promised} type $\tau_p$, and a \emph{current}
type $\tau_c$.
The intuition is that, when borrowing from a place at a given type, the borrow commits
to giving back a value of a specific type, represented by $\tau_p$.
However, for a mutable borrow, as the mutability XOR aliasing rule prevents
concurrent accesses to the borrowed value, one can either refine or even modify
the current type $\tau_c$ as long as the borrow is
live\footnote{Provided the types have compatible layouts; this
is made precise in the formalism.}.
Therefore, when entering the \li`Cons` branch, we associate to \li`it` the type 
$\tmutb{\rlft{a}}{\stmutb{\rlft{b}}{\kw{List}\langle \kw{T}\rangle}}{\tmutb{\rlft{b}}{\kw{List}\langle \kw{T}\rangle}{\kw{Cons}(\kw{T}, \tbox{\kw{List}\langle \kw{T}\rangle})}}$.
The standard type $\stmutb{\rlft{a}}{\tau}$ is syntactic sugar for $\tmutb{\rlft{a}}{\tau}{\tau}$.

\paragraph{Loans.}
Dually, borrowing a place requires replacing
its type with a loan, that marks it as currently borrowed.
More specifically, a mutable loan $\tmutl{\rlft{a}}{\tau}$ forbids
read and write accesses, and turns into type $\tau$ once its lifetime $\rlft{a}$ ends.
In the present case, we introduce loans with fresh lifetimes \li`b1` and \li`b2`,
leading to the following environment (marking promised types in blue for readability):
{\small
\[
\begin{array}{@{}l@{}}
  \rlft{a} \le \rlft{b} \\
  \mathit{it} \shortmapsto \&\rlft{a}\,\kmut\,(\textcolor{blue}{\stmutb{\rlft{b}}{\kw{List}\langle \kw{T}\rangle}} \mid \tmutb{\rlft{b}}{\textcolor{blue}{\kw{List}\langle \kw{T}\rangle}}{\kw{Cons}(\tmutl{\rlft{b1}}{\kw{T}}, \tbox{\tmutl{\rlft{b2}}{\kw{List}\langle \kw{T}\rangle}})}) \\
  \mathit{hd} \shortmapsto \tmutb{\rlft{b1}}{\textcolor{blue}{\kw{T}}}{\kw{T}} \quad\quad\quad\quad \mathit{tl} \shortmapsto \tmutb{\rlft{b2}}{\textcolor{blue}{\kw{List}\langle \kw{T}\rangle}}{\kw{List}\langle \kw{T}\rangle}
\end{array}
\]}%
Importantly, borrowing under an existing borrow (i.e., reborrowing) does not
immediately create constraints between the different lifetimes; we will see the
implications of this design choice next.

\paragraph{Forgettability.}
The next step is the assignment of \li`move tl` into \li`*it`.
The \li`move` expression corresponds to the underlying ownership-based semantics: after moving a
value out, its corresponding place (here, \li`tl`)
is assigned the special type $\bot$, characterizing invalid values.

The main difficulty appears when attempting to update \li`*it`.
Conceptually, we aim to overwrite the current type of \li`*it` with the type of \li`tl`.
However, the current type of \li`*it` contains important semantic information, namely,
that its fields have been borrowed, and that they thus must not be accessed again before ending
the corresponding borrows.
To be sound, we may only overwrite a type when this does not lose semantic information:
the type must be \emph{forgettable}.

Before the assignment, the type associated to \li`*it` is
{\small
  \[
\tmutb{\rlft{b}}{\textcolor{blue}{\kw{List}\langle \kw{T}\rangle}}{\kw{Cons}(\tmutl{\rlft{b1}}{\kw{T}}, \tbox{\tmutl{\rlft{b2}}{\kw{List}\langle \kw{T}\rangle}})}.
\]
}
To soundly forget this type, we must ensure
that when the lifetime \li`'b` ends,
the value stored in the borrow abides by what the corresponding loan expects, i.e.,
that the current borrow type is a subtype of the promised borrow type.
A solution would be to immediately
terminate \li`'b1` and \li`'b2`, getting the loaned values back; this is however too restrictive,
as it would terminate the borrow stored in \li`tl`, preventing the ongoing assignment. Instead, it suffices
to make sure that \li`'b1` and \li`'b2` end before \li`'b`, captured  by
the constraints
$\rlft{b1} \le \rlft{b}$ and $\rlft{b2} \le \rlft{b}$.
After the assignment, we therefore have
the following environment, where the old type of \li`tl` is now in the place corresponding
to \li`*it`.
{\small
\[
\begin{array}{@{}l@{}}
  \rlft{a} \le \rlft{b}, \rlft{b1} \le \rlft{b}, \rlft{b2} \le \rlft{b} \\
  \mathit{it} \shortmapsto \tmutb{\rlft{a}}{\textcolor{blue}{\stmutb{\rlft{b}}{\kw{List}\langle \kw{T}\rangle}}}{\tmutb{\rlft{b2}}{\textcolor{blue}{\kw{List}\langle \kw{T}\rangle}}{\kw{List}\langle \kw{T}\rangle}} \\
  \mathit{hd} \shortmapsto \tmutb{\rlft{b1}}{\textcolor{blue}{\kw{T}}}{\kw{T}}  \quad\quad\quad\quad \mathit{tl} \shortmapsto \bot
\end{array}
\]}

\paragraph{Exiting a Function.}
The last step is to process the \li`return` expression.
We model the output parameter as a special variable \li`@out`; in this example,
\li`@out` is assigned \li`Some(move hd)`, hence
$\kw{@out} \shortmapsto \kw{Some}(\stmutb{\rlft{b1}}{\kw{T}})$.
When exiting a function, we then check two things.
First, to allow their deallocation, all local variables must be forgettable;
in our example, \li`hd` and \li`tl` contain $\bot$ which is trivially forgettable;
for \li`it` to be forgettable,
$\stmutb{\rlft{b2}}{\kw{List}\langle \kw{T}\rangle}$ must be a subtype of $\stmutb{\rlft{b}}{\kw{List}\langle \kw{T}\rangle}$.
It suffices to add the constraint $\rlft{b} \le \rlft{b2}$, capturing that one may give a longer borrow
when a shorter one is expected.
Second, the current environment must match the function signature.
This requires the type of \li`@out`, \li`Some(&'b1 mut T)`, to be
a subtype of \li`Option<&'b mut T>`.
For this we add $\rlft{b} \le \rlft{b1}$ to the environment, and fold the variant type away.
Additionally, the lifetime constraints must be implied by the ones declared
in the signature.
The lifetime constraints allow us to unify
$\rlft{b1}, \rlft{b2}$, and $\rlft{b}$,
which makes our environment equivalent to the initial
$\rlft{a} \le \rlft{b}$ constraint.
From all this, we conclude that
the function borrow-checks.

\section{Borrow Checking, Formally}
\label{sec:formal}

In this section, we now formally present our type system, starting with core
concepts related to ownership and borrows, before discussing extensions to
support features such as recursive ADTs and function pointers.

\subsection{An Ownership-Based Type System}

\begin{figure}
  \small
\[
\begin{array}{@{}r@{\;\;}c@{\;\;}l@{\qquad}l@{}}
  \tau & ::= & & \text{type} \\
    & \mid & \tlit & \text{literal type} \\
    & \mid & a, b, \ldots & \text{type variable} \\
    & \mid & (\ov{\tau}) & \text{tuple (or unit)} \\
    & \mid & \tmutb{\alpha}{\tau}{\tau} & \text{mutable borrow} \\
    & \mid & \tmutl{\alpha}{\tau} & \text{mutable loan} \\
    & \mid & \tshrb{\alpha}{\tau} & \text{shared borrow} \\
    & \mid & \tshrl{\alpha}{\tau} & \text{shared loan} \\
    & \mid & \tresb{\alpha}{\tau}{\beta}{\tau} & \text{two-phase borrow} \\
    & \mid & \tresl{\alpha}{\tau}{\tau}{\beta}{\tau} & \text{two-phase loan} \\
    & \mid & \tbox{\tau} & \text{box} \\
    & \mid & \tadt{T}{\ov{\alpha}}{\ov{\tau}} & \text{ADT} \\
    & \mid & \tcons{T}{n}{\ov{\tau}}{\ov{\tau}} & \text{ADT variant} \\
    & \mid & \tbot{\tau} & \text{bottom (invalid value) with layout} \\
    & \mid & \tfnptr{\ov{\alpha}}{\lftCstrs}{\ov{\tau}}{\tau} & \text{function pointer} \\[1ex]
    % & \mid & \tsymb{s}{\tlit} & \text{symbolic literal} \\
    % & \mid & \tite{s}{\tau_0}{\tau_1} & \text{conditional type} \\[1ex]
  \tlit & ::= & \tbool \mid \tint & \text{literal type} \\
  \tint & ::= & \tu{8} \mid \ldots \mid \tu{128} \mid \tusize
    \mid \ti{8} \mid \ldots \mid \tisize & \text{integer type} \\
  % \vlit & ::= & \ktrue \mid \kfalse \mid n : \tint & \text{literal value} \\
  \alpha, \beta, & \ldots & & \text{lifetime (including the dead lifetime $\emptyset$)} \\
  \lftCstrs & ::= & \{ \ov{\alpha \le \beta} \} & \text{lifetime constraints}
\end{array}
\]
\caption{Grammar of types}
\label{fig:types}
\end{figure}

\begin{figure}
\small
\begin{subfigure}[b]{0.5\textwidth}
\centering
\[
\begin{array}{@{}r@{\;\;}c@{\;\;}l@{\quad}l@{}}
  x & & & \text{variable} \\
  p & ::= & (x, P) & \text{place} \\
  P & ::= & & \text{projections} \\
    & \mid & \pempty & \text{empty} \\
    & \mid & * :: P & \text{deref} \\
    & \mid & .f :: P & \text{field} \\[1ex]
  op & ::= & & \text{operand} \\
    & \mid & \emove{p} & \text{move} \\
    & \mid & \ecopy{p} & \text{scalar copy} \\
    & \mid & \vlit & \text{literal} \\
    & \mid & (\ov{op}) & \text{tuple (or unit)} \\
    & \mid & \ocons{T}{n}{}{\ov{\tau}}{\ov{op}} & \text{variant}
\end{array}
\]
\caption{Places and operands}
\label{fig:operands}
\end{subfigure}%
\begin{subfigure}[b]{0.5\textwidth}
\centering
\[
\begin{array}{@{}r@{\;\;}c@{\;\;}l@{\quad}l@{}}
  rv & ::= & & \text{r-value} \\
    & \mid & op & \text{operand} \\
    & \mid & \embrw{p} \mid \ebrw{p} & \text{mut., shared borrow} \\
    & \mid & \tpbrw{p} & \text{two-phase borrow} \\
    & \mid & !op \mid -op & \text{unary operators} \\
    & \mid & op \odot op & \text{binary operators} \\
    & \mid & \ecast{op}{\tint} & \text{cast} \\
    & \mid & \enew{op} & \text{box allocation} \\
    & \mid & \efnptr{f}{\ov{\alpha}}{\ov{\beta}}{\ov{\tau}} & \text{function pointer} \\[1ex]
  \odot & ::= & {\badd} \mid {\bsub} \mid {\bmul} \mid \ldots & \text{binary operators}
\end{array}
\]
\caption{Rvalues}
\label{fig:rvalues}
\end{subfigure}
\begin{subfigure}[b]{\textwidth}
\[
\begin{array}{@{}r@{\;\;}c@{\;\;}l@{\qquad}l@{}}
  s & ::= & & \text{statement} \\
    & \mid & \eassign{p}{rv} & \text{assignment} \\
    & \mid & \eabort & \text{abort execution} \\
    & \mid & \efree{p} & \text{deallocate a box} \\
    & \mid & \ecall{p}{f}{\ov{\alpha}}{\ov{\tau}}{\ov{op}} & \text{function call} \\
    & \mid & \ecallptr{p}{op}{\ov{\alpha}}{\ov{op}} & \text{function pointer call} \\
    & \mid & \ereturn & \text{return} \\
    & \mid & \ebreak{n} & \text{break out of $n$-th enclosing loop} \\
    & \mid & \econtinue{n} & \text{continue to $n$-th enclosing loop} \\
    & \mid & \enop & \text{no-op} \\
    & \mid & \eswitch{p}{\mid \ov{\vlit \to \sblock}}{(\mid \_ \to \sblock)^?}
      & \text{switch (includes if-then-else)} \\
    & \mid & \ematch{p}{\mid \ov{\dcons{T}{n} \to \sblock}} & \text{match over an ADT} \\
    & \mid & \eloop{\sblock} & \text{loop} \\[1ex]
  \sblock & ::= & & \text{block} \\
    & \mid & \bnil & \text{empty} \\
    & \mid & \bcons{s}{\sblock} & \text{sequence (cons)}
\end{array}
\]
\caption{Statements}
\label{fig:statements}
\end{subfigure}
\begin{subfigure}[b]{\textwidth}
\[
\begin{array}{@{}l@{}}
\begin{array}{@{}l@{\;}l@{}}
  \multicolumn{2}{@{}l@{}}{\kw{fn}\; f\langle \ov{\alpha}, \ov{a} \rangle
    (\ov{x : \tau}) \to \tau\;
  \{\, \ov{\kw{let}\; {x : \tau}};\; \sblock \,\}} \\
  \quad \kw{where} & \ov{\alpha \le \beta},\; \ov{a : \kw{Move}},\;
    \ov{a : \kw{Copy}},\; \ov{a : \kw{Forget}}
\end{array} \\[2ex]
\begin{array}{@{}l@{}}
  \kw{type}\; T\langle \ov{\alpha^{v}}, \ov{a^{v}} \rangle
    = C_0\langle \ov{\gamma} \rangle(\ov{\tau}) \mid \ldots \mid C_m\langle \ov{\gamma} \rangle(\ov{\tau}) \\
  \quad \kw{where}\; \ov{\alpha \le \beta},\; \ov{a : \kw{Forget}} \\
  \quad (\kw{has}\; \kw{Move}\; \kw{if}\; \ov{a : \kw{Move}})^? \\
  \quad (\kw{has}\; \kw{Copy}\; \kw{if}\; \ov{a : \kw{Copy}})^?
\end{array}
\end{array}
\]
\caption{Declarations (functions and ADTs), where $v \in \{{\vcovar}, {\vcontra}, {\vinv}\}$ is a variance}
\label{fig:decls}
\end{subfigure}
\caption{Core Grammar}
\label{fig:langgrammar}
\end{figure}

\subsubsection{Types}
\label{sec:types}

We present in \Cref{fig:types} the grammar of BC types.
The grammar includes standard literal types such as integers, as well as mutable and shared borrows.
As shown in \Cref{sec:example}, mutable borrows contain two types, the promised type,
and the current type.
Shared borrows contain a single type, which consists in a view over the shared value.
Two-phase borrows~\cite{twophaserust} have two
lifetimes: they initially start in a reservation phase during which they behave like
loans, before turning into full mutable borrows once their activation lifetime ends.

Types also include type variables to enable polymorphism, composite tuples, \li`Box`, and function pointers, as well as ADTs, and
\emph{variants} of ADTs; both are parameterized by a list of types, while ADTs also have a list of lifetimes, and variants include their payload,
represented as a list of types.
The last element in our grammar is the $\bot$ type, which represents moved-out or deallocated
values. It is parameterized by the type of the previously stored value, which we need to
only allow a new value to be written if it has a compatible layout.
All the types we present are first-class in our system: loans, bottom and ADT variants
can appear in, e.g., function signatures or abstract data types (ADT) definitions.

\subsubsection{The Borrow Calculus}
\label{sec:ownership}

\Cref{fig:langgrammar} presents the syntax of BC.
Most statements manipulate \emph{places}, which consist of a variable
followed by a (possibly empty) succession of field or dereference projections.
The right hand side of an assignment is an \emph{rvalue}, which can
be an operand, a unary or binary operation on operands, a borrow of a
place, a box (heap) allocation, or the creation of a function pointer.
Operands capture the heart of our ownership-based language:
using a place requires either \emph{moving} or \emph{copying} its contents; moving a value transfers the
ownership out of the corresponding place, leaving it invalid until a new value is stored. Operands
also include literals, tuples, and ADT variants.
A program is a list of declarations, i.e., function and ADT definitions; both are lifetime- and type-polymorphic.
Functions include type-annotated arguments and a return type; their body 
is a list of local variables declarations, followed by a block of statements. ADT definitions contain a list
of constructors, each including a list of types corresponding to the variant's payload;
anticipating on \Cref{sec:self-ref}, constructors also bind a list of existentially quantified lifetimes $\ov{\gamma}$, that we use to support self-referential types.
Both function and ADT
definitions can contain constraints on the polymorphic lifetimes and types, akin to Rust's
lifetime constraints and trait bounds; we discuss this in \Cref{sec:functions,sec:adts}.

\begin{figure}
  \small
  \centering
\begin{mathpar}
\inferrule*[lab=\rulename{Eval-Assign}]
  {\jeval{}{\Delta}{\Gamma}{\Omega}{rv}{\tau_{\mathit{rv}}}{\Omega_1} \\
   \jplaceg{\Gamma}{\Omega_1}{p}{\kmut}{\tau_{\mathit{dest}}}{} \\\\
   \jforgetbc{}{\Delta}{\Gamma}{\emptyset}{}{\tau_{\mathit{dest}}} \\
   \jcompat{}{\tau_{\mathit{rv}}}{\tau_{\mathit{dest}}} \\\\
   \jwrite{\Omega_1}{p}{\tau_{\mathit{rv}}}{\Omega_2}}
  {\jevalstmt{}{\Delta}{\Gamma}{\Omega}{\eassign{p}{rv}}{\ostate{\runit}{\Gamma}{\Omega_2}}}
\quad
\inferrule*[lab=\rulename{Op-Literal}]
  { }
  {\jeval{}{\Delta}{\Gamma}{\Omega}{\vlit}{\tlit}{\Omega}}
\quad
\inferrule*[lab=\rulename{Op-Move}]
  {\jplaceg{\Gamma}{\Omega}{p}{\kmut}{\tau}{} \\\\
   \pmoveable{}{\Delta}{\tau} \\\\
   \jwrite{\Omega}{p}{\tbot{\tau}}{\Omega'}}
  {\jeval{}{\Delta}{\Gamma}{\Omega}{\emove{p}}{\tau}{\Omega'}}
\\
\inferrule*[lab=\rulename{Place-Base}]
  {\elookup{\Omega}{x} = \tau \\
   \jplacetyg{\Gamma}{\tau}{P}{k}{\tau'}{}}
  {\jplaceg{\Gamma}{\Omega}{(x, P)}{k}{\tau'}{}}
\quad
\inferrule*[lab=\rulename{PlaceProj-Base}]
  { }
  {\jplacetyg{\Gamma}{\tau}{\pempty}{k}{\tau}{}}
\quad
\inferrule*[lab=\rulename{PlaceProj-Deref-Shared}]
  {\alpha \neq \emptyset \\
   \jplacetyg{\Gamma}{\tau}{P}{\kimmut}{\tau'}{}}
  {\jplacetyg{\Gamma}{(\tshrb{\alpha}{\tau})}{* :: P}{\kimmut}{\tau'}{}}
\quad
\inferrule*[lab=\rulename{Compat-Rfl}]
  { }
  {\jcompat{}{\tau}{\tau}}
\\
\inferrule*[lab=\rulename{Compat-Bot}]
  {\jcompat{}{\tau}{\tau'}}
  {\jcompat{}{\tbot{\tau}}{\tau'}}
\quad
\inferrule*[lab=\rulename{Compat-MutLoan}]
  {\jcompat{}{\tau}{\tau'}}
  {\jcompat{}{\tmutl{\alpha}{\tau}}{\tau'}}
\quad
\inferrule*[lab=\rulename{Forget-Type}]
  {\jtyforget{\Delta}{a} }
  {\jforgetbc{}{\Delta}{\Gamma}{A}{}{a}}
\quad
\inferrule*[lab=\rulename{Subtype-Bot}]
  {\jforgetbc{}{\Delta}{\Gamma}{A}{}{\tau}}
  {\jmsubtype{}{\Delta}{\Gamma}{A}{}{\tau}{\tbot{\tau}}}
\end{mathpar}
\caption{Core assignment rules for the Borrow-Calculus}
\label{fig:assign-move-copy}
\end{figure}

\subsubsection{Type System}
We present in \Cref{fig:assign-move-copy} core rules defining the BC type system,
which we frame as an operational semantics where types are values.
Evaluating a statement $s$ is performed through the judgment
$\jevalstmt{}{\Delta}{\Gamma}{\Omega}{s}{\ostate{r}{\Gamma'}{\Omega'}}$,
where $r \in \{(), \ereturn,\econtinue i,\ebreak i\}$ is a control-flow outcome
used to model non-local control-flow~\cite{blazy09clight,norrish98phd,huisman2000java}.
$\Omega$ is an environment which maps variable identifiers to their types; we assume that
all local variables have been declared and initialized with $\bot$ (with the proper
layout type) when entering a function,
and that they thus belong to $\Omega$'s domain.
$\Gamma$ is
the lifetime environment, containing both the set of currently live lifetimes and the
lifetime constraints; both can be updated during statement evaluation.
We maintain the invariant that all types in $\Omega$ and all lifetime constraints
in $\Gamma$ only refer to live lifetimes (that is, lifetimes present in $\Gamma$),
with the exception of the dead lifetime $\emptyset$ (\Cref{sec:reorg}).
$\Delta$ is the type variable environment; it keeps
track of the current set of type variables, together with constraints on these properties, e.g.,
that a polymorphic type \li`a` must be \emph{forgettable}.
To lighten the notations, we leave the global declaration context containing function and ADT definitions implicit.

Assigning an rvalue \li`rv` to a place \li`p` is handled by rule \ruleref{Eval-Assign},
which showcases the essence of our semantics. We first evaluate \li`rv` using the
judgment $\jeval{}{\Delta}{\Gamma}{\Omega}{rv}{\tau_{\mathit{rv}}}{\Omega_1}$, which resembles statement evaluation,
and obtain its corresponding type $\tau_{\mathit{rv}}$. We then evaluate the place to retrieve its
type $\tau_{\mathit{dest}}$, and require that both types are compatible, expressed through the judgment
$\jcompat{}{\tau_{\mathit{rv}}}{\tau_{\mathit{dest}}}$. This compatibility judgment
ensures that places preserve their layout; we
may not, e.g., store a $\tu{32}$ into a place that expects a $\tbool$, but are
allowed to reuse a place with a compatible $\bot$ type (\ruleref{Compat-Bot}).
It is worth noting that one may instead be tempted to require the rvalue to be a \emph{subtype}
of the destination: in practice this is too restrictive and would prevent
the mutable iterator example (\Cref{sec:example}) from borrow checking.
Importantly, the place evaluation judgment $\jplaceg*{\Gamma}{\Omega}{p}{k}{\tau}{}$ is parameterized by a capability
$k \in \kmut, \kimmut, \knoshrderef, \kderef{\alpha}$, which restricts accesses to a place depending
on its intended use. For instance, rule \ruleref{PlaceProj-Deref-Shared} allows dereferencing
a shared borrow when using a place immutably, but the corresponding rule with capability $\kmut$ does not
exist to prevent mutable uses of a shared borrow. The last two capabilities allow us to handle shared reborrows,
we discuss them in \Cref{sec:shared}.

In an ownership-based language, rvalues commonly consist of moving a place, expressed as $\emove{p}$,
thus replacing its value by $\bot$. A subtlety is that, in our system, we must first ensure that the
value is \emph{moveable} (\ruleref{Op-Move}). Literals and borrows are naturally moveable, however,
loans are not: as borrows are actually pointers, we must ensure that loaned values stay in the same
location.
The last step is to ensure that the current type of the place is \emph{forgettable}, which is captured through
the judgment $\jforgetbc{}{\Delta}{\Gamma}{A}{}{\tau}$. The set $A$ is used 
during control-flow joins to handle shared loans (\Cref{sec:joins}), and can be safely ignored for now.
A literal type is always forgettable,
while a polymorphic type is only forgettable if the environment $\Delta$ contains the associated constraint
(\ruleref{Forget-Type}).
Note that a forgettable type is a subtype of $\bot$
(\ruleref{Subtype-Bot}): intuitively, assignment requires subtyping the destination to $\bot$ before
overwriting it.
If all premises are satisfied, we can finally update the place $p$ in the environment $\Omega_1$,
leading to the outcome $\ostate{\runit}{\Gamma}{\Omega_2}$

\subsubsection{Mutable borrows}
\label{sec:mut-borrows}

\begin{figure}
  \small
\begin{mathpar}
\inferrule*[lab=\rulename{Rv-MutBorrow}]
  {\jplaceg{\Gamma}{\Omega}{p}{\kmut}{\tau_c}{} \\
   \jcompat{}{\tau_p}{\tau_c} \\\\
   \plfts{\tau_p} \subseteq \Gamma \\
   \beta \in \Gamma \\
   \Gamma \vdash \beta \le \alpha \\\\
   \jwrite{\Omega}{p}{\tmutl{\alpha}{\tau_p}}{\Omega'}}
  {\jeval{}{\Delta}{\Gamma}{\Omega}{\embrw{p}}{\tmutb{\beta}{\tau_p}{\tau_c}}{\Omega'}}
\quad
\inferrule*[lab=\rulename{Subtype-MutBorrow}]
  {\Gamma \vdash \alpha \ge \beta \\
   \jmsubtype{}{\Delta}{\Gamma}{\emptyset}{}{\tau'_p}{\tau_p} \\\\
   \jmsubtype{}{\Delta}{\Gamma}{\plftfilter{\Gamma}{\alpha}{A}}{}{\tau_c}{\tau'_c}}
  {\jmsubtype{}{\Delta}{\Gamma}{A}{}{\tmutb{\alpha}{\tau_p}{\tau_c}}{\tmutb{\beta}{\tau'_p}{\tau'_c}}}
\\
\inferrule*[lab=\rulename{Subtype-MutLoan-Dead}]
  {\alpha \notin \Gamma \\
   \jmsubtype{}{\Delta}{\Gamma}{A}{}{\tau}{\tau'}}
  {\jmsubtype{}{\Delta}{\Gamma}{A}{}{\tmutl{\alpha}{\tau}}{\tau'}}

% \inferrule*[lab=\rulename{Lft-Refl}]
%   { }
%   {\jlftle{\Gamma}{\alpha}{\alpha}}
%
\inferrule*[lab=\rulename{Lft-Assum}]
  {(\lconstr{\alpha}{\beta}) \in \Gamma}
  {\jlftle{\Gamma}{\alpha}{\beta}}

\inferrule*[lab=\rulename{Lft-Trans}]
  {\jlftle{\Gamma}{\alpha}{\beta} \\
   \jlftle{\Gamma}{\beta}{\gamma}}
  {\jlftle{\Gamma}{\alpha}{\gamma}}

\inferrule*[lab=\rulename{Lft-Dead-Le}]
  {\alpha \notin \Gamma}
  {\jlftle{\Gamma}{\alpha}{\beta}}
% \;\;
% \inferrule*[lab=\rulename{Subtype-Refl}]
%   { }
%   {\jmsubtype{}{\Delta}{\Gamma}{A}{}{\tau}{\tau}}
% \;\;
% \inferrule*[lab=\rulename{Move-MutBorrow}]
%   { }
%   {\pmoveable{}{\Delta}{\tmutb{\alpha}{\tau_p}{\tau_c}}}
% \;\;
% \inferrule*[lab=\rulename{Move-MutLoan}]
%   {\pmoveable{}{\Delta}{\tau}}
%   {\pmoveable{}{\Delta}{\tmutl{\emptyset}{\tau}}}
\\
\inferrule*[lab=\rulename{Forget-MutBorrow}]
  {\jmsubtype{}{\Delta}{\lkill{\Gamma}{\alpha}}{\emptyset}{}{\tau_c}{\tau_p} \\\\
   \jforgetbc{}{\Delta}{\Gamma}{\plftfilter{\Gamma}{\alpha}{A}}{\kin}{\tau_c}}
  {\jforgetbc{}{\Delta}{\Gamma}{A}{\iota}{\tmutb{\alpha}{\tau_p}{\tau_c}}}
\qquad
\inferrule*[lab=\rulename{Forget-MutLoan}]
  {\jforgetbc{}{\Delta}{\Gamma}{A}{\iota}{\tau} \\
   \iota = \kin \lor \alpha \notin \Gamma}
  {\jforgetbc{}{\Delta}{\Gamma}{A}{\iota}{\tmutl{\alpha}{\tau}}}

\plftfilter{\Gamma}{\alpha}{A} =
  \{\gamma \mid \gamma \in \Gamma \land \Gamma \vdash \gamma \le \alpha
    \land \exists \beta \in A.\; \Gamma \vdash \gamma \le \beta\}
\end{mathpar}
\caption{Mutable borrows and loans, selected rules}
\label{fig:mut-borrows}
\label{fig:subtyping-mut}
\end{figure}

\Cref{fig:mut-borrows} presents selected rules to handle mutable borrows.
To illustrate them, we rely on the following code snippet,
exhibiting both mutable borrows and reborrows.

\begin{minted}[fontsize=\small,linenos,xleftmargin=2em,texcomments,escapeinside=||]{rust}
x = 0;
// $x \shortmapsto \tu{32}$
p = &mut x;|\lnlabel{ln:mut-borrow}|
// $\alpha$
// $x \shortmapsto \tmutl{\alpha}{\tu{32}},\; p \shortmapsto \tmutb{\alpha}{\tu{32}}{\tu{32}}$
p = &mut (*p);|\lnlabel{ln:self-reborrow}|
// $\alpha, \beta, \beta \le \alpha$
// $x \shortmapsto \tmutl{\alpha}{\tu{32}},\; p \shortmapsto \tmutb{\beta}{\tu{32}}{\tu{32}}$
\end{minted}

\gb{imo dommage d'avoir choisi ce snippet, parce qu'il masque le coté intéressant de notre
reborrowing mutable en le faisant ressembler aux cas immutable}
To mutably borrow $x$ (line~\ref{ln:mut-borrow}), we first evaluate
its place with capability $\kmut$, retrieving the current type $\tau_c$
(\ruleref{Rv-MutBorrow}).
The promised type $\tau_p$ can be freely chosen upon creating the borrow:
the borrower ensures its current type is a subtype of the promised type
only upon ending the borrow.
To ensure the well-formedness of the system, we however require 
that $\tau_p$ only uses lifetimes from $\Gamma$ (it may not use fresh lifetimes),
as well as compatibility between $\tau_p$ and $\tau_c$.

Under these conditions, we can finally update the type of $p$ with the mutable loan
$\tmutl{\alpha}{\tau_p}$, and return a new mutable borrow with a shorter lifetime $\beta$.
Associating different lifetimes to the borrow/loan pair can appear surprising,
however, enforcing the equality is not needed. Conceptually, we only need to ensure
that, as long as the borrow is live, we cannot terminate the corresponding loan: this
is captured by the $\beta \le \alpha$ premise.
Additionally, we require the lifetime $\beta$ to be live, i.e., present in $\Gamma$.
This implies the liveness of $\alpha$, as constraints in $\Gamma$ only refer to live
lifetimes.
Adding fresh lifetimes and constraints to $\Gamma$ is done through a \emph{reorganization} phase,
which occurs before each statement evaluation (\Cref{sec:reorg}); this separation allows us
to only perform local updates to the environment as part of statement evaluation.
In our case, we pick $\tu{32}$ for the current and promised type, and use the same lifetime $\alpha$
for the borrow of $x$ and the corresponding loan.

The last statement reborrows $p$ with itself (line~\ref{ln:self-reborrow}); while seemingly
degenerate, this is a common pattern when traversing recursive data structures, as done for instance
in \Cref{fig:mutiter}.
Similarly to the previous borrow, $\embrw{(*p)}$ evaluates to
$\tmutb{\beta}{\tu{32}}{\tu{32}}$ while updating the environment to
$x \shortmapsto \tmutl{\alpha}{\tu{32}},\; p \shortmapsto \tmutb{\alpha}{\tu{32}}{\tmutl{\beta}{\tu{32}}}$.

We now need to write to place $p$, whose current type is
$\tmutb{\alpha}{\tu{32}}{\tmutl{\beta}{\tu{32}}}$,
that is, a mutable borrow whose current value has been re-borrowed;
to do so, this type must be forgettable (\ruleref{Eval-Assign}).
We now need to distinguish two requirements that forgettability must
enforce.
First, we must not allow overwriting a loan that is
not below a borrow.
For instance, the inner value $\tmutl{\beta}{\tu{32}}$ is not forgettable,
thus forbidding assignments to \li`*p` (note the dereference),
as otherwise we would allow overwriting a value from which we temporarily lost ownership.
However, this is not a problem when writing to \li`p` (without dereference),
as the mutable loan is behind a borrow (i.e., pointer) indirection: we're overwriting
the pointer, not the pointee.
To tackle this subtlety, we parameterize the forgettability judgment by a mode
$\iota \in \{\kin, \kout\}$, that tracks whether we are below a borrow or not.
If so, loans can be safely forgotten (\ruleref{Forget-MutLoan}). 
When the mode is not specified, we implicitly consider it to be $\kout$.

Second, we require that every mutable borrow disappearing from
the environment because of the assignment is safe to end once
its lifetime is dead.
\gb{phrase trop compliquée}
This is formally captured by rule \ruleref{Forget-MutBorrow}, with several premises.
First, we must ensure that, under the assumption that the borrow's lifetime is dead, $\tau_c$
is a subtype of the promised type $\tau_p$. Terminating a lifetime is defined through $\lkill{\Gamma}{\alpha}$,
which removes $\alpha$ (and all smaller lifetimes) from the lifetime context $\Gamma$.
To prove this premise, we apply \ruleref{Subtype-MutLoan-Dead}, which formalizes that
when a loan has been terminated (i.e., its lifetime is dead), a mutable loan
is equivalent to its inner type; this rule applies as $\beta \le \alpha$.
Then, \ruleref{Forget-MutBorrow} recursively
requires the current value to be forgettable, to assess that all the inner
borrows will also be endable in the future.
As we recurse with mode $\kin$, we can safely ignore the loan
(\ruleref{Forget-MutLoan}) and thus only need $\tu{32}$ to
be forgettable, which is always the case for literal types.
As before, the parameter $A$ and the corresponding $\plftfilter{\Gamma}{\alpha}{A}$
can safely be ignored for now (see \Cref{sec:joins}).

\subsubsection{Nesting Borrows}
\label{sec:nested}
When nesting borrows, \ruleref{Rv-MutBorrow} does not impose constraints between
the lifetimes of outer and inner borrows. As an example, consider the program below;
at line~\ref{ln:nestedmut}, assigning to \li`pp` requires mutably borrowing
\li`p`, leading to the nested borrow $\stmutb{\beta}{\stmutb{\alpha}{\tu{32}}}$.
Importantly, as all the semantic information related to lifetimes is encoded in lifetime constraints,
such nested borrows do not include a strong notion of \emph{well-formedness}, which would require that
the inner borrow outlives the outer borrow; well-formedness can be subtle with
complex types such as function pointers, sometimes leading to unsoundnesses~\cite{rust25860}.

Lifting this constraint, we can preserve the outer borrow when terminating the inner
lifetime $\alpha$. Anticipating on reorganizations (\Cref{sec:reorg}),
ending a lifetime replaces its occurrences with the dead lifetime $\emptyset$
(line~\ref{ln:inner-end}):
$\emptyset$ is the bottom element in the lattice of lifetimes
(i.e., $\jlftle{\Gamma}{\emptyset}{\alpha}$ for all $\Gamma$, $\alpha$),
and an $\emptyset$-borrow cannot be dereferenced
(\ruleref{PlaceProj-Deref-Mut}, \ruleref{PlaceProj-Deref-Shared}).
Next, we leverage the fact that mutable borrows are
covariant in their current type, i.e., we can lose information about the borrowed
value, and contravariant in their promised type, i.e., we can strengthen the contract
with the loan; this naturally implies Rust's invariance of mutable borrows
(\ruleref{Subtype-MutBorrow}):
when assigning a new borrow inside of \li`pp`
(line~\ref{ln:inner-reassign}),
we use the contravariance of the promised type
to subtype \li`pp` to a fully valid nested borrow (line~\ref{ln:inner-subtype}),
thus permitting the last function call (line~\ref{ln:inner-call}).

\begin{minted}[fontsize=\small,linenos,xleftmargin=2em,texcomments,escapeinside=||]{rust}
fn consume_nested<'a, 'b>(x : &'a mut &'b mut u32);

x = 0;
p = &mut x;  // $p \shortmapsto \stmutb{\alpha}{\tu{32}}$
pp = &mut p; // $pp \shortmapsto \stmutb{\beta}{\stmutb{\alpha}{\tu{32}}}$\lnlabel{ln:nestedmut}
assert!(x == 0); // requires ending inner lifetime:\lnlabel{ln:inner-end} $pp \shortmapsto \stmutb{\beta}{\stmutb{\emptyset}{\tu{32}}}$
*pp = &mut x;|\lnlabel{ln:inner-reassign}| // create borrow for $\gamma$
// $pp \shortmapsto \tmutb{\beta}{\stmutb{\emptyset}{\tu{32}}}{\stmutb{\gamma}{\tu{32}}} \le\tmutb{\beta}{\stmutb{\gamma}{\tu{32}}}{\stmutb{\gamma}{\tu{32}}}$\lnlabel{ln:inner-subtype}
consume_nested(move pp);|\lnlabel{ln:inner-call}| // borrow-checks!
\end{minted}

\subsubsection{Shared borrows}
\label{sec:shared}

\begin{figure}
  \small
\begin{mathpar}
\inferrule*[lab=\rulename{Rv-SharedBorrow-Fresh}]
  {\jplaceg{\Gamma}{\Omega}{p}{\knoshrderef}{\tau}{} \\
   \beta \in \Gamma \\
   \Gamma \vdash \beta \le \alpha \\\\
   \jwrite{\Omega}{p}{\tshrl{\alpha}{\tau}}{\Omega'}}
  {\jeval{}{\Delta}{\Gamma}{\Omega}{\ebrw{p}}{\tshrb{\beta}{\tau}}{\Omega'}}

\inferrule*[lab=\rulename{Rv-SharedBorrow-Loan}]
  {\jplaceg{\Gamma}{\Omega}{p}{\knoshrderef}{\tshrl{\alpha}{\tau_l}}{} \\
   \beta \in \Gamma \\
   \Gamma \vdash \beta \le \alpha \\\\
   \jplacetyg{\Gamma}{\tau_l}{P}{\kderef{\beta}}{\tau}{}}
  {\jeval{}{\Delta}{\Gamma}{\Omega}{\ebrw{(p \pconcat P)}}{\tshrb{\beta}{\tau}}{\Omega}}

\inferrule*[lab=\rulename{Rv-SharedBorrow-Borrow}]
  {\jplaceg{\Gamma}{\Omega}{p}{\kimmut}{\tshrb{\alpha}{\tau_l}}{} \\
   \beta \in \Gamma \\
   \Gamma \vdash \beta \le \alpha \\\\
   \jplacetyg{\Gamma}{\tau_l}{P}{\kderef{\beta}}{\tau}{}}
  {\jeval{}{\Delta}{\Gamma}{\Omega}{\ebrw{(p \pconcat [*] \pconcat P)}}{\tshrb{\beta}{\tau}}{\Omega}}

\inferrule*[lab=\rulename{Subtype-SharedBorrow}]
  {\Gamma \vdash \beta \le \alpha \\
   \jmsubtype{}{\Delta}{\Gamma}{\emptyset}{}{\tau}{\tau'}}
  {\jmsubtype{}{\Delta}{\Gamma}{A}{}{\tshrb{\alpha}{\tau}}{\tshrb{\beta}{\tau'}}}
\\
\inferrule*[lab=\rulename{Subtype-SharedLoan}]
  {\Gamma \vdash \alpha \le \beta \\
   \jmsubtype{}{\Delta}{\Gamma}{A \cup \{\beta\}}{}{\tau}{\tau'}}
  {\jmsubtype{}{\Delta}{\Gamma}{A}{}{\tshrl{\alpha}{\tau}}{\tshrl{\beta}{\tau'}}}
\quad
\inferrule*[lab=\rulename{Subtype-SharedLoan-Dead}]
  {\alpha \notin \Gamma \\
   \jmsubtype{}{\Delta}{\Gamma}{A}{}{\tau}{\tau'}}
  {\jmsubtype{}{\Delta}{\Gamma}{A}{}{\tshrl{\alpha}{\tau}}{\tau'}}
\quad
\inferrule*[lab=\rulename{Forget-SharedBorrow}]
  { }
  {\jforgetbc{}{\Delta}{\Gamma}{A}{\iota}{\tshrb{\beta}{\tau}}}
\end{mathpar}
\caption{Shared borrows (selected rules)}
\label{fig:shared-borrows}
\end{figure}

Selected rules for shared borrows are shown in \Cref{fig:shared-borrows}.
The example below illustrates them, borrowing
the same value immutably twice, before performing a shared reborrow.

\begin{minted}[fontsize=\small,linenos,xleftmargin=2em,texcomments,escapeinside=||]{rust}
x = 0;
// $x \shortmapsto \tu{32}$
p1 = &x;|\lnlabel{ln:shr-fresh}|
// $\alpha, \beta_1, \quad \beta_1 \le \alpha$
// $x \shortmapsto \tshrl{\alpha}{\tu{32}},\; p_1 \shortmapsto \tshrb{\beta_1}{\tu{32}}$
p2 = &x;|\lnlabel{ln:shr-loan}|
// $\alpha, \beta_1, \beta_2, \quad \beta_1 \le \alpha, \beta_2 \le \alpha$
// $x \shortmapsto \tshrl{\alpha}{\tu{32}},\; p_1 \shortmapsto \tshrb{\beta_1}{\tu{32}},\; p_2 \shortmapsto \tshrb{\beta_2}{\tu{32}}$
p3 = &(*p1);|\lnlabel{ln:shr-reborrow}|
// $\alpha, \beta_1, \beta_2, \gamma, \quad \beta_1 \le \alpha, \beta_2 \le \alpha, \gamma \le \beta_1$
// $x \shortmapsto \tshrl{\alpha}{\tu{32}},\; p_1 \shortmapsto \tshrb{\beta_1}{\tu{32}},\; p_2 \shortmapsto \tshrb{\beta_2}{\tu{32}},\; p_3 \shortmapsto \tshrb{\gamma}{\tu{32}}$
\end{minted}

To borrow $x$ (line~\ref{ln:shr-fresh}), we first apply \ruleref{Rv-SharedBorrow-Fresh},
which allows immutably borrowing a place $p$.
To do so, we first evaluate the place to retrieve its type $\tau$ before updating it with a shared
loan $\tshrl{\alpha}{\tau}$. To permit updates, the place evaluation uses 
the $\knoshrderef$ capability, which forbids dereferencing a shared borrow. Similarly to mutable
borrows, the newly created borrow can have a different lifetime $\beta$, as long as
it is outlived by the loan's lifetime ($\beta \le \alpha$).

The second borrow of $x$ (line~\ref{ln:shr-loan}) could also be handled by the same rule, updating
$x$ to contain a shared loan of a shared loan.
We however prefer reusing the existing shared loan instead of creating a new one;
this is what rule~\ruleref{Rv-SharedBorrow-Loan} captures.
We first evaluate the place with capability $\knoshrderef$ until we reach a shared loan.
From there, we keep evaluating the place with capability $\kderef{\beta}$, which also
allows dereferencing borrows outliving $\beta$: when creating a borrow
starting from a shared loan, we have to make sure the borrowed value stays
accessible from the loan, and thus immutable, for as long as the new borrow lives.
In our example, the second part
of the place $P$ is empty, directly yielding $\tshrb{\beta_2}{\tu{32}}$.

The last step is to process the reborrow on line~\ref{ln:shr-reborrow} using rule~\ruleref{Rv-SharedBorrow-Borrow}.
Similarly to the previous case, this rule allows splitting the place evaluation at a shared
borrow, performing the dereference, and then
allowing further dereferences of borrows that outlive $\beta$.
This split allows reborrowing shared borrows of
mutable borrows.
For instance,
the borrow \li`&(**x)`, where \li`x`
has type $\tshrb{\alpha}{\stmutb{\beta}{\tu{32}}}$,
must reborrow the \emph{outer} borrow and thus
use a lifetime $\gamma$ shorter than both $\alpha$ and $\beta$:
the borrowed $\tu{32}$ is indeed immutable only as long as both the mutable
borrow doesn't give its access back, and the encompassing shared loan lives to prevent
all mutable modifications.
If the inner borrow was instead shared
(i.e., $\kw{x}\shortmapsto\tshrb{\alpha}{\tshrb{\beta}{\tu{32}}}$),
we could reborrow it directly, resulting in the single constraint $\gamma \le \beta$.

As the values immutably borrowed cannot be mutated, both shared borrows and loans are covariant in their
underlying type (\ruleref{Subtype-SharedBorrow}, \ruleref{Subtype-SharedLoan}). Furthermore, a shared borrow
can always be subtyped into a borrow with a shorter lifetime; the dual holds for a shared loan.
Finally, if the lifetime associated to a shared loan is not live ($\alpha \notin \Gamma$), the loan
has ended, and we can safely consider it equivalent to its underlying type (\ruleref{Subtype-SharedLoan-Dead}).

\longonly{
\myparagraph{Two-phase borrows}
Two-phase borrows
start in a reservation phase before being activated into full mutable borrows.
We give the high-level intuition here, and refer the reader to \Cref{sec:appendix-bc}
for the full rules.
A two-phase borrow $\tresb{\alpha}{\tau_a}{\beta}{\tau_p}$ with activation lifetime
$\alpha$ and activation type $\tau_a$, borrowing lifetime $\beta$ and promised
type $\tau_p$, initially behaves like a (mutable) loan,
before activating into a mutable borrow $\tmutb{\beta}{\tau_p}{\tau_a}$ once $\alpha$ is dead.
The corresponding two-phase loan $\tresl{\alpha}{\tau_a}{\tau_c}{\beta}{\tau_p}$ initially
starts like a mutable borrow with current type $\tau_c$: its current type remains accessible
as long as $\alpha$ is live, and must be a subtype of the activation type $\tau_a$ at
the moment $\alpha$ ends, at which point it turns into a mutable loan $\tmutl{\beta}{\tau_p}$.
}

\subsection{Reorganizing Environments}
\label{sec:reorg}

The judgments presented so far were local, relying on, e.g., evaluating or updating specific places.
Global operations, such as terminating a lifetime and all associated borrows and loans, are performed
using \emph{reorganizations}. Reorganizations, formally defined through the judgment
$\jreorg{}{\Delta}{\Gamma}{\Omega}{\Gamma'}{\Omega'}$, can be performed before the evaluation
of any statement.
\gb{imo faut une phrase sur nondeterminism/inference/whatnot}

Reorganization rules include adding a fresh lifetime (\ruleref{Reorg-FreshLifetime}) or
constraints between two live lifetimes (\ruleref{Reorg-AddConstraint});
earlier examples used both.
They also allow to subtype any binder at any time in the environment
(\ruleref{Reorg-Subtype}).

The most complex transformation relates to ending a (set of)
lifetime(s) (\ruleref{Reorg-EndLifetimes}),
under the constraint that we do not terminate a \li`frozen` lifetime (second premise
of the rule), which correspond to lifetimes appearing in the signature of a function; we
discuss them more in \Cref{sec:functions}.
Remember that $\lkill{\Gamma}{A}$ removes the set of lifetimes $A$ and shorter lifetimes from $\Gamma$,
as well as constraints mentioning them;
ending the set of lifetimes $A$ therefore updates
$\Gamma$, while replacing lifetimes from $\lclosure{\Gamma}{A}$ in $\Omega$ by
the empty lifetime: the corresponding borrows become unusable, while the loans
stop constraining access to their inner values.
To safely perform this operation, we must therefore guarantee that all permissions
in $\Omega'$ are properly transferred from borrows back to their loans;
we capture this through the \emph{endable} predicate ($\pendable{}{\Delta}{\Gamma}{\tau}$).
Literals are always endable (\ruleref{Endable-Lit}). The main difficulty occurs
when handling mutable borrows.
If a borrow has a live lifetime, we simply recurse into its current type (\ruleref{Endable-MutBorrow-Live}).
If it has a dead lifetime, we must ensure that its current type abides by its promised type \emph{now},
and that all borrows inside the current type will satisfy this contract
when their lifetime ends \emph{later}; as this corresponds exactly to the definition of
forgettability for mutable borrows, we simply require dead borrows to be forgettable
(\ruleref{Endable-MutBorrow-Dead}).
Ending lifetimes preserves subtyping and forgettability; this
is important to establish the soundness of the system.
Reorganizations additionally maintain that lifetimes in $\Omega$
are either $\emptyset$ or present in $\Gamma$, and that $\emptyset$ never belongs to
$\Gamma$.

Once a lifetime ended, we can replace the associated loans and borrows through
subtyping, e.g., by combining the global reorganization \ruleref{Reorg-Subtype}
with \ruleref{Subtype-MutLoan-Dead} to eliminate mutable loans, and \ruleref{Subtype-Bot}
to replace borrows with $\bot$.
One may wonder why we use two steps, substitute lifetimes then
subtype, instead of directly eliminating borrows and loans upon ending lifetimes.
The reason is that replacing dead borrows would be a valid thing to do in mutable borrows'
current types, but not necessarily in their promised types;
we chose to define the rule with a lifetime substitution to make the environment update
uniform.

\begin{figure}
  \small
\begin{mathpar}
\inferrule*[lab=\rulename{Reorg-FreshLifetime}]
  {\alpha \notin \Gamma}
  {\jreorg{}{\Delta}{\Gamma}{\Omega}{\Gamma \cup \{\alpha\}}{\Omega}}
\;\;
\inferrule*[lab=\rulename{Reorg-AddConstraint}]
  {\alpha \in \Gamma \\
   \beta \in \Gamma}
  {\jreorg{}{\Delta}{\Gamma}{\Omega}{\Gamma \cup \{\lconstr{\alpha}{\beta}\}}{\Omega}}
\;\;
\inferrule*[lab=\rulename{Reorg-Subtype}]
  {\Omega[x] = \tau \\
   \jmsubtype{}{\Delta}{\Gamma}{}{}{\tau}{\tau'} \\\\
   \plfts{\tau'} \subseteq \Gamma \\
   \Omega' = \Omega[x := \tau']}
  {\jreorg{}{\Delta}{\Gamma}{\Omega}{\Gamma}{\Omega'}}
\\

\inferrule*[lab=\rulename{Reorg-EndLifetimes}]
  {\Gamma' = \lkill{\Gamma}{A} \\\\
   \forall \alpha.\; \Gamma \vdash \lfrozen{\alpha} \Rightarrow \alpha \in \Gamma' \\
   \pendable{}{\Delta}{\Gamma'}{\Omega} \\\\
   \Omega' = \kw{subst}(\{\alpha \shortmapsto \emptyset \mid \alpha \in \lclosure{\Gamma}{A}\}, \Omega)}
  {\jreorg{}{\Delta}{\Gamma}{\Omega}{\Gamma'}{\Omega'}}
\;\;
\inferrule*[lab=\rulename{Reorg-CollapseLifetimes}]
  {\alpha, \beta \in \Gamma \\
   \lsubst{\sigma}{\beta} = \alpha \\\\
   \Gamma \vdash \alpha = \beta \\
   \beta \notin \Gamma.\kw{frozen} \\\\
   \forall \beta' \neq \beta.\; \lsubst{\sigma}{\beta'} = \beta'}
  {\jreorg{}{\Delta}{\Gamma}{\Omega}{\lsubst{\sigma}{\Gamma}}{\lsubst{\sigma}{\Omega}}}
\\
\inferrule*[lab=\rulename{Endable-Lit}]
  { }
  {\pendable{}{\Delta}{\Gamma}{\tlit}}
\;\;
\inferrule*[lab=\rulename{Endable-MutBorrow-Dead}]
  {\alpha \notin \Gamma \\
   \jforgetbc{}{\Delta}{\Gamma}{\emptyset}{}{\tmutb{\alpha}{\tau_p}{\tau_c}}}
  {\pendable{}{\Delta}{\Gamma}{\tmutb{\alpha}{\tau_p}{\tau_c}}}
\;\;
\inferrule*[lab=\rulename{Endable-MutBorrow-Live}]
  {\alpha \in \Gamma \\
   \pendable{}{\Delta}{\Gamma}{\tau_c}}
  {\pendable{}{\Delta}{\Gamma}{\tmutb{\alpha}{\tau_p}{\tau_c}}}
\end{mathpar}
\caption{Reorganization rules and endability (excerpt)}
\label{fig:reorg}
\end{figure}

\longonly{
Finally, it is worth noting that when ending a group of lifetimes, all such
lifetimes end instantly.
For instance, the type
$\tmutb{\alpha}{\tshrb{\alpha}{\tu{32}}}{\tshrb{\beta}{\tu{32}}}$
is endable for $\alpha$ without any assumption about $\beta$: it is indeed sound
to give back a borrow of any lifetime to a place that expects a dead borrow.
}

\subsection{Function Definitions}
\label{sec:functions}

BC functions (\Cref{fig:decls}) are parameterized by lifetime parameters $\ov{\alpha}$
and type parameters $\ov{a}$. They consume inputs $\ov{x}_{\kw{arg}}$,
and output a value of type $\tau_{\kw{out}}$. Their body consists of
a list of statements, prefixed by a list of local variables $\ov{x}_{\kw{local}}$.
Standard syntactic well-formedness criteria ensure, e.g., that all type variables
are bound in the signature, or that all variables used in the function belong to the locals or list of arguments.

Lifetime constraints must be satisfied at call-time when instantiating
lifetime parameters. Compared to Rust, all constraints are explicit: BC does not rely, e.g., on implied bounds for
nested borrows. When borrow checking a function, lifetime parameters are assumed to be live, forming
the initial lifetime environment. To ensure this, calling a function requires the instantiation of
lifetime and type parameters to only include live lifetimes, therefore excluding the empty lifetime.

Last, function definitions include constraints on the type parameters, allowing to specify
that a parametric type must be moveable, copyable, or forgettable; these constraints are stored
in the type variable environment $\Delta$. Indeed, contrary to Rust, all types are not by default
moveable, which allows us to instantiate type variables with loans. The following example, where
the reborrow function is called with a shared borrow of a mutable loan, is
therefore a valid BC program.

\begin{minted}[fontsize=\small,texcomments]{rust}
fn reborrow<'a, T>(x : &'a T) -> &'a T {  @out = &*x; return }

x = 0;
p0 = &mut x;            // p0 $\shortmapsto \stmutb{\alpha}{\tu{32}}$
p1 = &x;                // borrow x without ending $\alpha$: p1 $\shortmapsto \tshrb{\beta}{\tmutl{\alpha}{\tu{32}}}$
p2 = reborrow(move p1); // p2 $\shortmapsto \tshrb{\beta}{\tmutl{\alpha}{\tu{32}}}$
*p0 = 1;                    // p0 can still modify x
assert!(*p2 == 1);          // end $\alpha$, allowing p2 to read the value
\end{minted}

In contrast, the \li`swap` function below explicitly requires \li`T` to be moveable;
this is needed to satisfy the $\emove(\tau)$ premise in \ruleref{Op-Move}, otherwise
preventing the assignments to proceed.

\begin{minted}[fontsize=\small]{rust}
fn swap<'a, 'b, T : Move>(x : &'a mut T, y : &'b mut T) {
  let tmp = move *x; *x = move *y; *y = move tmp; return }
\end{minted}

Readers familiar with Rust might be surprised by several of our semantic choices.
First, BC allows moving values out of borrows, as showcased in the \li`swap` function above.
Rust forbids this because a value would have to be put back before
any unwinding panic, e.g., any function call, making this impractical.
Second, our rules are too permissive for existing semantic models for
Rust~\cite{stackedborrows,treeborrows}, which are needed to account for unsafe code;
their retag operation conflicts with functions like \li`reborrow`.
We discuss in \Cref{sec:evaluation} how we address
these issues in our implementation.

\subsection{Abstract Data Types}
\label{sec:adts}

Similarly to functions, ADTs are lifetime- and type-polymorphic (\Cref{fig:decls});
lifetime and type parameters additionally possess a variance
$v \in \{{\vcovar}, {\vcontra}, {\vinv}\}$,
which determines how subtyping can be applied without unfolding the ADT definition.
ADTs consist of a list of constructors, each binding a list of existentially quantified lifetimes (\Cref{sec:self-ref}) and a list of fields; this encapsulates
both enumerations and structures. The moveability and copyability of an ADT is conditional:
the optional $\kw{has}\;\kw{Move}$ clause states that the ADT is moveable only if the variables
marked as $\kw{Move}$ are moveable; in its absence, the ADT is unmoveable; a similar clause 
applies to copyability.

Last, the lifetime and \li`Forget` constraints capture sufficient conditions to either
forget the ADT or terminate one of its lifetime parameters (we make the two equivalent):
they require
that all lifetime constraints hold, and that type parameters marked as \li`Forget`
are forgettable. In practice, because BC
does not have a notion of implied bounds, most ADTs do not require lifetime
constraints;
for similar reasons, BC does not allow constraining the lifetimes appearing
in type parameters (e.g., \li`T : 'a` in Rust).
While Rust would require $\alpha \le \beta$, the following is
a valid BC definition:

\begin{minted}[fontsize=\small]{rust}
struct Nested<'a, 'b, T>(&'a mut &'b mut T) where T : Forget;
\end{minted}

Ending a lifetime used as an ADT parameter requires the whole ADT to be forgettable;
the following (contrived) definition thus requires $\beta \le \alpha$.

\begin{minted}[fontsize=\small,escapeinside=@@]{rust}
struct Reborrowed<'a, 'b, T>(&'a mut (T | @\ensuremath{\tmutl{\rlft{b}}{\kw{T}}}@)) where 'b <= 'a, T : Forget;
\end{minted}

Our system allows ending the lifetimes of an ADT independently of each other.
For instance, provided a value of type $\tadt{\kw{Wrapper}}{\alpha, \beta}{\tau}$,
for the structure defined below, we are allowed to end $\alpha$
independently of $\beta$; this simply replaces the corresponding lifetime with $\emptyset$:

\begin{minted}[fontsize=\small]{rust}
struct Wrapper<'a, 'b, T>(&'a mut T, &'b mut T) where T : Forget;
\end{minted}

As demonstrated in our mutable iterator example (\Cref{fig:mutiter}),
ADT \emph{variants} are also first-class types, enabling type refinements
when pattern-matching over an ADT. Beyond BC's flow-sensitive type checking,
these types can thus appear in function
signatures. This allows us to support lightweight refinement types,
e.g., to specify that a function expects a non-empty list \li`Cons(T, Box<List<T>>)`.

To conclude about ADTs, we finally showcase an interesting property of our system.
By considering loans as first class types, we can create cycles in the borrow graph
in the presence of recursive ADTs; we show below such an example,
that uses the fact that boxes containing loans are moveable.
While surprising, this is actually safe, although leading to memory leaks.
Constraining the type system to prevent this is orthogonal to establishing
memory safety, and we leave it as future work.

\begin{minted}[fontsize=\small,linenos,xleftmargin=2em,texcomments,escapeinside=||]{rust}
struct Cycle { inner: Option<Box<Cycle>> }

x = Box::new(Cycle { inner: None });
c = &mut *x;
c.inner = Some(move x); // c contains its own loan!
\end{minted}

\subsection{Handling Control-Flow}
\label{sec:joins}

BC supports structured control-flow, such as \li`match`es and loops.
As is typical in flow-sensitive analyses, checking a branching operation is performed
by checking each branch independently.
Upon exiting, we require a \emph{joined} environment that subsumes each of the branches' environment through
a series of reorganizations (including subtyping, \ruleref{Reorg-Subtype}).
This is where a borrow-checker implementation, i.e., an algorithm that infers valid types
and environments, has to do the most work: finding joined environments may require
heuristics, and, around loops, fixpoints.

\begin{figure}
  \small
\begin{mathpar}
\inferrule*[lab=\rulename{Subtype-MutLoan-Forget}]
  {\jmsubtype{}{\Delta}{\lkill{\Gamma}{\alpha}}{A}{}{\tau}{\tau'} \\\\
   \jforgetbc{}{\Delta}{\Gamma}{A}{\kin}{\tau}}
   {\jmsubtype{}{\Delta}{\Gamma}{A}{}{\tmutl{\alpha}{\tau}}{\tmutl{\alpha}{\tau'}}}
\quad
\inferrule*[lab=\rulename{Subtype-SharedLoan-Right}]
  {\jmsubtype{}{\Delta}{\Gamma}{A \cup \{\alpha\}}{}{\tau}{\tau'}}
  {\jmsubtype{}{\Delta}{\Gamma}{A}{}{\tshrl{\alpha}{\tau}}{\tshrl{\alpha}{\tau'}}}
\quad
\inferrule*[lab=\rulename{Subtype-SharedLoan-Subsumed}]
  {\beta \in A \\\\
  \Gamma \vdash \alpha \le \beta}
  {\jmsubtype{}{\Delta}{\Gamma}{A}{}{\tshrl{\alpha}{\tau}}{\tau}}
\end{mathpar}
\caption{Subtyping rules to push loans outside of values}
\label{fig:subtyping-loans}
\end{figure}

\myparagraph{Validating joined environments.}
Subtyping and reorganization rules seen so far were constructed to validate many
joined environments. For instance, if $x$ is respectively associated
to types $\tshrl{\alpha}{\tau}$ and $\tshrl{\beta}{\tau'}$ in different
branches, \ruleref{Subtype-SharedLoan} determines that $x \shortmapsto \tshrl{\gamma}{\tau''}$
is a valid candidate, assuming that $\alpha \le \gamma$, $\beta \le \gamma$, and that
$\tau''$ is a supertype of $\tau$ and $\tau'$.
The main technical difficulty occurs when environments contain ADTs, in particular
when variants contain loans. To illustrate the issue, consider the following
program:

\begin{minted}[fontsize=\small,texcomments]{rust}
match o { // $o \shortmapsto \kw{Option}\langle \kw{T} \rangle$
 None => { p = None; }, // $o \shortmapsto \kw{None}, p \shortmapsto \kw{None}$
 Some => {p = Some(&mut (o as Some).0);}} // $o \shortmapsto \kw{Some}(\tmutl{\alpha}{\kw{T}}), p \shortmapsto \kw{Some}(\stmutb{\alpha}{\kw{T}})$
\end{minted}

When exiting the \li`match`, $o$ can safely be associated type 
$\tmutl{\alpha}{\kw{Option}\langle \kw{T}\rangle}$. Conceptually, this
overapproximates the current state of the option,
considering that the entire ADT is loaned -- and therefore inaccessible --
instead of precisely tracking that only some fields are.

The core step to enable this subtyping is \ruleref{Subtype-MutLoan-Forget}, which
defines subtyping between two mutable loans. 
Seeing $\tmutl{\alpha}{\tau}$ as a promise of a future value of type $\tau$,
we want to allow subtyping to $\tau'$ once the promise is fulfilled, that is,
once $\alpha$ ended; this is captured by the first premise.
Additionally, we need to ensure that subtyping does not accidentally lose relations between
lifetimes, as captured by the second premise.
Subtyping $\kw{Some}(\tmutl{\alpha}{\kw{T}})$ into $\tmutl{\alpha}{\kw{Option}\langle \kw{T}\rangle}$ then proceeds as follows:
we first subtype to $\tmutl{\alpha}{\kw{Some}(\tmutl{\alpha}{\kw{T}})}$, before applying \ruleref{Subtype-MutLoan-Forget};
the first premise is established by combining ADT variant subtyping and \ruleref{Subtype-MutLoan-Dead}. The \li`None`
case is similar, although simpler.

Subtyping rules for shared loans are more subtle:
inner shared loans may be subsumed by outer shared loans.
In $\tshrl{\beta}{\tshrl{\alpha}{\tau}}$, if $\alpha \le \beta$, the inner
loan is redundant and can be removed
(\ruleref{Subtype-SharedLoan-Subsumed}) as $\tau$ is already immutable for a longer lifetime $\beta$.
% there is indeed no need to mark $\tau$ as
% immutable for $\alpha$ if it is already marked as immutable for a longer lifetime $\beta$.
To apply this simplification, we must keep track of the lifetimes corresponding to outer
shared loans: this is the set $A$ present in subtyping judgments, extended
when diving into shared loans (\ruleref{Subtype-SharedLoan-Right}).
A subtlety appears when subtyping under mutable borrows (\ruleref{Subtype-MutBorrow}):
when the borrow ends, access to the borrowed value is transferred back to its original place
that might not be inside shared loans using lifetimes $A$.
We thus only allow removing shared loans outlived by the mutable borrow, as captured by
$\plftfilter{\Gamma}{\alpha}{A}$. Similarly, subtyping of a mutable borrow's
promised type sets $A$ to $\emptyset$, avoiding assumptions about the location of the corresponding loan.

\myparagraph{Merging and Resurrecting Lifetimes.}
During type checking, each branch can perform reorganizations to introduce fresh lifetimes
and terminate existing lifetimes;
beyond types, we must thus also reconcile lifetime environments.
As an example, consider the following program, where the mutable borrow $p$ is ended,
and then recreated with a fresh lifetime in only one branch.

\begin{minted}[fontsize=\small,linenos,xleftmargin=2em,texcomments,escapeinside=||]{rust}
x = 0;
p = &mut x;|\lnlabel{ln:resurrect-borrow1}| // $\alpha, \quad x \shortmapsto \tmutl{\alpha}{\tu{32}},\; p \shortmapsto \tmutb{\alpha}{\tu{32}}{\tu{32}}$
if b {
  x = 1; // (kill $\alpha$) $x \shortmapsto \tu{32},\; p \shortmapsto \tmutb{\emptyset}{\tu{32}}{\tu{32}}$ \lnlabel{ln:resurrect-end}
  p = &mut x;|\lnlabel{ln:resurrect-borrow2}| // $\beta, \quad x \shortmapsto \tmutl{\beta}{\tu{32}},\; p \shortmapsto \tmutb{\beta}{\tu{32}}{\tu{32}}$
} else {} // The join gives us $\beta = \alpha$ ($\alpha$ is allowed to live)
\end{minted}

At the end of the first branch, the lifetime environment $\Gamma$ only consists of lifetime $\beta$,
requiring us to perform several reorganizations.
First, we apply \ruleref{Reorg-FreshLifetime} to resurrect $\alpha$.
Importantly, this is possible because BC does not explicitly track dead lifetimes:
$\Gamma$ only stores information about live lifetimes.
As killing $\alpha$ previously removed it from the environment (\ruleref{Reorg-EndLifetimes}), the premise is indeed satisfied.
We additionally specify that $\alpha = \beta$ (expressed through two inequalities) through \ruleref{Reorg-AddConstraint}.
Finally, if two lifetimes are provably equal and one of them is not frozen, we can unify them (\ruleref{Reorg-CollapseLifetimes});
this step allows us to substitute $\alpha$ for $\beta$, yielding identical environments in both branches.

To further illustrate the expressiveness of our system, we conclude this section
with the following example, inherited from the \li`rustc` test suite~\cite{rustflowsensitiveinvariance};
while accepted by the legacy version of Polonius, neither the current NLL borrow checker nor the latest
iteration of Polonius supports it.

\begin{minted}[fontsize=\small,linenos,xleftmargin=2em,texcomments,escapeinside=||]{rust}
struct Invariant<|\ensuremath{\alpha}|>; // invariant in $\alpha$
fn create<|\ensuremath{\alpha}|>() -> Invariant<|\ensuremath{\alpha}|>;

fn use_it<|\ensuremath{\alpha}|, |\ensuremath{\beta}|>(b: bool) -> Sum<Invariant<|\ensuremath{\alpha}|>, Invariant<|\ensuremath{\beta}|>> {
  let x = create();               //\lnlabel{ln:invariant-create} $x \shortmapsto \kw{Invariant}\langle\gamma\rangle$
  if b { @out = Left(move x);|\lnlabel{ln:invariant-ok}| }   // requires: $\kw{Invariant}\langle\gamma\rangle\le\kw{Invariant}\langle\alpha\rangle$
  else { @out = Right(move x);|\lnlabel{ln:invariant-err}| }; // requires: $\kw{Invariant}\langle\gamma\rangle\le\kw{Invariant}\langle\beta\rangle$
  return }
\end{minted}

The call to \li`create` creates a new invariant with lifetime $\gamma$, which will need to be unified with either $\alpha$ or $\beta$
depending on the executed branch; eagerly deciding how to perform unification is too restrictive and prevents borrow checking.
Our system instead allows us to perform unification lazily: when type-checking the first (resp. second) branch, we add the constraint
$\gamma = \alpha$ (resp. $\gamma = \beta$) before unifying lifetimes (\ruleref{Reorg-CollapseLifetimes}); lifetime substitutions ensure
that constraints remain local to each branch.

\subsection{Function pointers}
\label{sec:fnptrs}

Function pointers universally quantify over a set of lifetimes; similarly to function definitions,
all lifetime constraints must be explicitly provided.
As the rules are quite technical, this section presents our handling of function pointers through several examples, showcasing
salient features of our system. We refer the interested reader to \Cref{sec:appendix-bc} for the full rules.

Calling a function pointer is straightforward, one only needs to instantiate the lifetime parameters in a way compatible
with the specified lifetime constraints. The key subtleties, however, relate to subtyping, which we illustrate through
the following example.
\begin{minted}[fontsize=\small,escapeinside=@@]{rust}
for<'a> fn(&'x &'a (), &'a &'y ()) -> &'y () where 'x <= 'a, 'a <= 'y @\ensuremath{\le}@
for<'a> fn(&'x &'a (), &'a &'y ()) -> &'x () where 'x <= 'a, 'a <= 'y
\end{minted}
Conceptually, we wish to prove that, if we have a value of the subtype,
we can always use it in a context where the supertype is expected. To establish this, we
first introduce fresh, live lifetimes for all bound lifetimes of the supertype (here, \li`'a`).
We then allow to freely instantiate bound variables in the subtype (here, with the fresh \li`'a`),
while ensuring that lifetime constraints for the supertype imply those of the subtype, i.e., we
have a valid instantiation. Once lifetimes are instantiated, we can then apply standard function subtyping,
relying on contravariance for the arguments and on covariance for the return type. While rejected by \li`rustc`,
this subtyping relation
is however valid in BC: we can derive the inequality \li`'x` $\le$ \li`'y`, which allows us to conclude that
\li`&'y ()` $\le$ \li`&'x ()`.

A few restrictions apply to function pointer subtyping.
To illustrate the issue, consider
the example below. Function \li`g` allocates a box, borrows its contents, then
passes it to \li`f`; \li`f` may not free the box: all it can do is leak it.
When creating a function pointer for \li`g`, our general subtyping would permit
ending $\alpha$ and eliminating the corresponding loan (\ruleref{Subtype-MutLoan-Dead}), leading to
a use after free.
To prevent this, function pointer subtyping is performed in a specific mode which forbids, e.g.,
eliminating loans or activating two-phase borrows (which are first-class types in BC).

\begin{minted}[fontsize=\small,linenos,xleftmargin=2em,texcomments,escapeinside=||]{rust}
fn g<|\ensuremath{\alpha}|>(f: fn(Box<|\ensuremath{\tmutl{\alpha}{\tu{32}}}|>)) {
  let b = Box::new(0);
  let r = &|\ensuremath{\alpha}| mut *b;
  f(move b); // f may not deallocate b as it contains a loan
  *r = 1; // we can still use r here - triggers a use after free below
}

let g = g::<|\ensuremath{\alpha}|>; // $g \shortmapsto \kw{fn}(\kw{fn}(\tbox{\tmutl{\alpha}{\tu{32}}}))$
// end $\alpha$: $g \shortmapsto \kw{fn}(\kw{fn}(\tbox{\tmutl{\emptyset}{\tu{32}}})) \le \kw{fn}(\kw{fn}(\tbox{\tu{32}}))$
let f: fn(Box<u32>) = free<u32>;
g(move f) // use after free
\end{minted}

As a last comment, when operating on function pointers, BC can reject programs accepted
by \li`rustc`, such as the example below where \li`WrapFunPointer` must be invariant
in \li`'b` (it is covariant in \li`&'b &'a ()` and contravariant in \li`'b` $\le$ \li`'a`),
while \li`rustc` allows covariance.
We however emphasize that our type system comes equipped with a formal soundness theorem (\Cref{sec:soundness}),
thus avoiding thorny issues present in Rust~\cite{rust25860,sim2026rust}. This mechanization
paves the way for studying safe relaxations of subtyping to either retrieve
or rule out some of Rust's expressiveness in future work.

\begin{minted}[fontsize=\small]{rust}
struct WrapFunPointer<'b> { // covariant in 'b for rustc
    f: for<'a> fn(&'a ()) -> &'b &'a () where 'b <= 'a }
\end{minted}

\subsection{Existential Lifetimes and Self-Referential Types}
\label{sec:self-ref}

In BC, ADT constructors may capture existentially quantified lifetimes.
In combination with loans as first-class types, this allows supporting
self-referential types. Similarly to function pointers, in this section
we present our handling of existential lifetimes and self-referential types through examples; we refer
the reader to \Cref{sec:appendix-bc} for the full rules.

As an example, consider the structure \li`S` below that existentially quantifies
lifetime \li`'a`, and uses it to express the fact that field
\li`y` borrows the content of field \li`x`.

\begin{minted}[linenos,xleftmargin=2em,texcomments,escapeinside=||]{rust}
struct S { exists 'a, x : Box<|\ensuremath{\tmutl{\rlft{a}}{\tu{32}}}|>, y : &'a mut u32, }
\end{minted}

Unfolding a structure or matching over an enumeration reveals its existentially quantified lifetimes by introducing fresh lifetimes in the context.
In the other direction, folding a constructor into a datatype consumes existential lifetimes that then become hidden; such lifetimes must not be used anywhere else in the environment, and must not be related to other lifetimes by means of lifetime constraints.
For instance, in the function \li`new` below, that creates an element of type \li`S`, we first allocate a box for \li`x` (line~\ref{ln:selfref-box}) then borrow its content with \li`y` (line~\ref{ln:selfref-borrow}),
before moving these values to initialize the structure (line~\ref{ln:selfref-init}); we leverage the fact that a value that contains a loan behind a box (i.e., a pointer)
indirection is moveable.
We then subtype \li`@out` into \li`S` by folding the constructor, consuming lifetime \li`'a`.

\begin{minted}[linenos,xleftmargin=2em,texcomments,escapeinside=||]{rust}
fn new() -> S {
  let x = Box::new(0);|\lnlabel{ln:selfref-box}|
  let y = &mut *x;|\lnlabel{ln:selfref-borrow}|
  // $x \shortmapsto \tbox{\tmutl{\rlft{a}}{\tu{32}}},\; y \shortmapsto \stmutb{\rlft{a}}{\tu{32}}$
  @out = S { x : move x, y : move y };|\lnlabel{ln:selfref-init}|
  // $@\mathit{out} \shortmapsto \{\, x : \tbox{\tmutl{\rlft{a}}{\tu{32}}},\; y : \stmutb{\rlft{a}}{\tu{32}} \,\}$
  return;
}
\end{minted}

Our type system also allows more powerful operations, needed to borrow-check the function below which performs a reborrow through a borrow whose lifetime is existentially quantified.

\begin{minted}[linenos,xleftmargin=2em,texcomments,escapeinside=||]{rust}
fn reborrow<'b>(s : &'b mut S) -> &'b mut u32 {
  @out = &mut *(*s).y;|\lnlabel{ln:selfref-reborrow}|
  // $s \shortmapsto \&\rlft{b}\,\kmut\,(S \mid \{\, x : \tbox{\tmutl{\rlft{a}}{\tu{32}}},\; y : \tmutb{\rlft{a}}{\tu{32}}{\tmutl{\rlft{b}}{\tu{32}}} \,\})$
  // $@\mathit{out} \shortmapsto \stmutb{\rlft{b}}{\tu{32}}$
  return;
}
\end{minted}

The difficulty stems from the fact that upon returning, we need \li`s` to be forgettable so that we can pop the stack; in return, this requires proving that under the assumption that \li`'b` is terminated, $\{\, x : \tbox{\tmutl{\rlft{a}}{\tu{32}}},\; y : \tmutb{\rlft{a}}{\tu{32}}{\tmutl{\rlft{b}}{\tu{32}}} \,\}$ is a subtype of \li`S`.
The problematic field is \li`y`, for which we need $\tmutl{\rlft{b}}{\tu{32}} \le \tu{32}$, i.e., the constraint $\rlft{b} \le \rlft{a}$.
We are not allowed to introduce this constraint globally, as we would then not be allowed to hide $\rlft{a}$ by binding it in the existential.
Instead, we leverage the fact that $\rlft{a}$ is only used in a sub-value inside a mutable
borrow that lives for $\rlft{b}$: as we are forgetting this borrow, we will not be able to use it before ending $\rlft{b}$; i.e., we will be able to open the structure again to reveal the existentially bound lifetime only through the corresponding loan, once it is terminated. This allows us to assume $\rlft{b} \le \rlft{a}$ when
subtyping the fields of $S$, which in turn gives us that $s$ is forgettable.

\subsection{Soundness}
\label{sec:soundness}

To ensure the soundness of our system, we prove
that successful BC type checking implies that all
executions in a low-level semantics resembling
CompCert's CLight are safe.
This semantics interprets borrows as pointers
operating on a heap from abstract addresses to typed values which, e.g., allow
accessing a field in an ADT, but do not enable inspecting or reasoning about
byte-level representations. As executions can diverge, the semantics is parameterized
by a notion of fuel, returning the $\ooutoffuel$ outcome if fuel is exhausted.

Type checking is performed modularly on each function, assuming the lifetime and type constraints
declared in its signature.
The soundness theorem then states that, if a program type-checks,
then its evaluation from a proper entry point either gives $\ooutoffuel$ for all fuel values (i.e., it safely diverges),
or there exists an integer $n$ and an outcome $o$ which is either $\oabort$ (due to an $\eabort$ statement)
or a result value, and such that any execution with fuel greater than $n$ evaluates to $o$.
As the semantics is deterministic, this captures that the program is memory safe.

This theorem is mechanized,
consisting of about 964k lines of Lean, including 6kLoC for the type system rules and 780
lines for its low-level semantics.
The main proof challenges relate to 1) fine-grained interactions between shared and mutable borrows;
2) handling cycles in the borrow graph that the expressiveness of our ADTs permits (\Cref{sec:adts});
3) the empty lifetime, and its interaction with subtyping;
4) existential lifetimes, which need subtle non-local constraints to support examples like in \Cref{sec:self-ref}; and
5) ensuring the modularity of type checking for functions, allowing to only reason about function signatures
when performing function calls. This last point is the main reason for frozen lifetimes. The Lean development is publicly available~\cite{borrow-calculus-repo}.

\section{Application to Rust}
\label{sec:evaluation}

To evaluate the expressiveness and applicability of our approach,
we now explain how we adapt BC to implement a prototype borrow checker
for Rust (\Cref{sec:implrust}). We then use it to evaluate
how we fare compared to \li`rustc` on its borrow-checking test suite
(\Cref{sec:evalrustc}), before discussing how BC provides semantic
foundations for recently proposed Rust extensions (\Cref{sec:newtypes}).

\subsection{Adapting BC to Rust}
\label{sec:implrust}

To implement a prototype BC-based borrow checker for Rust, we rely on the
Charon framework~\cite{ho2025charon}, which extracts an analysis-friendly
representation of MIR from a given Rust crate.
Our prototype, Charon-BC~\cite{charon-bc-repo}, implements in 6k lines of Rust code a type (inferencer and)
checker that extends Rust types with BC-specific types.
The main challenge relates to handling several Rust-specific concepts, which are not
natively supported by our type system.

\myparagraph{Drops.}
When a variable exits a scope, it gets automatically deallocated.
The compiler does this by inserting calls to a built-in
$\kw{unsafe}\;\kw{fn}\;\kw{drop\_glue}\langle \rlft{a}, \kw{T}\rangle(\&\rlft{a}\,\kmut\,\kw{T})$
function
that does the deallocation logic, and by ensuring the now-invalid value is never accessed
again.
In effect, \li`drop_glue` does not really manipulate
a mutable borrow, as the value recovered upon ending \li`'a` is not a valid
\li`T`.
This notion is naturally encoded in BC by giving it the type
$\kw{fn}\;\kw{drop\_glue}\langle \rlft{a}, \kw{T}\rangle(\tmutb{\rlft{a}}{\tbot{\kw{T}}}{\kw{T}})$,
capturing that the borrowed value will be invalid once the borrow ends.

\begin{figure}
\begin{minipage}[t]{0.42\textwidth}
\begin{minted}[fontsize=\small]{rust}
fn f(b : bool, x : Box<u32>)
  -> Box<u32> {
  if b { x }
  else {
    Box::new(0u32)
  }
}
\end{minted}
\end{minipage}%
\begin{minipage}[t]{0.5\textwidth}
\begin{minted}[fontsize=\small,linenos,texcomments,escapeinside=||]{rust}
fn f(b : bool, x : Box<u32>) -> Box<u32> {
  let mut b1 = true; // drop flag
  if b { b1 = false; @out = move x; }
  else { @out = Box::new(0u32); }
  // $\mathit{b1} \shortmapsto \tsymb{s}{\tbool},\; @\mathit{out} \shortmapsto \tbox{\tu{32}}$\lnlabel{ln:dropflag-env}
  // $x \shortmapsto \tite{s}{\tbox{\tu{32}}}{\tbot{\tbox{\tu{32}}}}$
  if b1 { drop_glue(&mut x); }|\lnlabel{ln:dropflag-drop}|
  return; }
\end{minted}
\end{minipage}
\caption{Conditional drops: Rust source (left), with explicit drops and drop flags (right)}
\label{fig:dropflag}
\end{figure}

An additional difficulty relates to the interaction between drops and control-flow,
as demonstrated by the program in \Cref{fig:dropflag}. In this example,
whether to drop \li`x` at the end of scope depends on the branch taken.
To encode this dependency, \li`rustc` introduces
a \emph{drop flag} boolean \li`b1` as part of lowering to MIR. To capture this pattern,
we extend BC with singleton literal types
(e.g., $\ktrue$, $\kfalse$), symbolic values (e.g., $\tsymb{s}{\tbool}$), conditional
types ($\tite{s}{\tau_0}{\tau_1}$), and sets of constructors ($\tvariantsset{T}{\ov{\tau}}{C_0\,\ov{\tau_0}, C_1\,\ov{\tau_1}, \ldots}$), thus refining type checking with
a lightweight value analysis well-suited for conditional drops.
This extension of BC is fully mechanized in our Lean development~\cite{borrow-calculus-repo};
we omit the corresponding rules here and refer the interested reader to \Cref{sec:appendix-bc}.

\myparagraph{Panics.}
Rust \li`panic`s cleanly abort executions, \li`drop`ping values as part of unwinding;
we treat unwind paths as regular execution paths, that we borrow-check.

\myparagraph{Traits.}
BC does not support any notion of traits, which we leave as future work.
It is however impossible to avoid them in realistic Rust code;
we leverage the fact that Charon makes
trait proofs into explicit terms to verify the validity of trait uses
by treating trait proofs like normal values.

\myparagraph{Type and Lifetime Constraints.}
BC allows specifying \li`Move`, \li`Copy`, and \li`Forget` constraints on type parameters.
Rust types are implicitly considered moveable and forgettable: we therefore add
the corresponding constraints on all type parameters and ADTs, and leverage
the Rust \li`Copy` trait to determine copyability.
Additionally, we turn Rust's implied bounds into explicit lifetime constraints,
and model the \li`'static` lifetime as a lifetime parameter which is always \li`frozen`.

\myparagraph{Aliasing model.}
BC relies on an operational semantics that is simpler than Rust:
existing Rust opsem proposals include aliasing models~\cite{stackedborrows,treeborrows} that
forbid operations such as taking a borrow of an already-loaned place.
To avoid accepting unsound Rust code, we restrict BC
to forbid such patterns. This is validated against
\li`rustc`'s test suite; a formal development is left as future work.

\myparagraph{Unsafe Code.}
Unsafe code is inherently tricky to model: the soundness of unsafe code
must hold for all possible safe programs that may use it.
But "what safe code can do" is restricted by the borrow checker!
Improvements to the borrow checker could thus break assumptions of existing unsafe code.
For example, the \li`partial_borrows` crate is unsound if safe code
is allowed to move values out of mutable references~\cite{rust161168}.
For this reason, we forbid moving values out of borrows.

\longonly{
\myparagraph{Niche Optimizations.} The \li`rustc` compiler may store an enumeration's
discriminant in the unused bits of its byte representation; for instance, a value of
type \li`Option<&mut T>` is compiled to a single pointer, leveraging
the fact that valid references are non-null.
Because of this, we must forbid matching over the discriminant of an enumeration that
contains mutable loans.
}

\myparagraph{Other Features.}
Charon-BC additionally required a long tail of features to apply to Rust:
to name a few, slices and arrays, static memory, closures,
associated types, and type outlives constraints.

\subsection{Evaluating against \li`rustc`}
\label{sec:evalrustc}

To evaluate BC's expressiveness, we compare Charon-BC against \li`rustc`.
To this end, we selected 40 folders
of the \li`rustc` test suite that relate to borrow checking,
including for instance folders \li`borrowck`, \li`move` and \li`lifetimes`.
We evaluate against the three \li`rustc` borrow checkers
(NLL, Polonius Alpha, and Polonius Legacy), and consider
that \li`rustc` successfully borrow-checks an example if any of them
succeeds.
We summarize the results in~\Cref{tab:evalrustc}.

\begin{table}
  \small
\begin{tabular}{lr}
\toprule
Outcome & Tests (with \% of total) \\
\midrule
Charon-BC could not process the test & 1,130 (26.4\%) \\
\li`rustc` and Charon-BC agree & 3,027 (70.8\%) \\
\li`rustc` accepts; Charon-BC rejects & 91 (2.1\%) \\
\li`rustc` rejects; Charon-BC accepts & 26 (0.6\%) \\
\midrule
Total & 4,274 \\
\bottomrule
\end{tabular}
\caption{Comparison between our prototype borrow checker (implemented in Charon) and
  \li`rustc`'s
  outcome on the borrow-checking tests of the \li`rustc` test suite.
}
\label{tab:evalrustc}
\end{table}

On the large majority of examples, our implementation and \li`rustc` agree
(3,027 tests, i.e.,
96\% of the tests our prototype can process).
1,130 cases are unsupported by our prototype, either because they rely on features we
do not support (307 files) such as slice patterns or higher-ranked traits, or
because they are not supported by the underlying Charon infrastructure (823 files).
The interesting categories are the remaining two.

In the 26 tests rejected by \li`rustc` but accepted by our Charon-BC,
22 come from the incompleteness of our prototype,
for example in handling user-provided annotations or trait clauses.
The remaining 4 are tests where BC is more precise than \li`rustc`;
the following example shows a typical case, where Charon-BC correctly
asserts that \li`cell` is not borrowed at line~\ref{ln:drop-cell}.

\begin{minted}[fontsize=\small,linenos,xleftmargin=2em,texcomments,escapeinside=||]{rust}
fn dead_borrow_in_enum() {
    let cell = std::cell::RefCell::new(0);
    let maybe_guard = cell.try_borrow_mut();
    if let Ok(guard) = maybe_guard { drop(guard); }
    drop(cell); } //\lnlabel{ln:drop-cell} rustc error: cannot move out of `cell` because it is borrowed
\end{minted}

For the 91 tests accepted by \li`rustc` but rejected by Charon-BC,
34 come from improper handling of non-borrow-checking Rust features such as, e.g.,
associated types and traits;
12 more are due to missing reasoning about match exhaustiveness;
the last 45 stem from Charon-BC's incompleteness in inferring BC types, such as
when drop flags involve several enum variants.

To further evaluate the expressiveness of BC independently of our implementation, we
port several tests to Lean and exhibit a BC evaluation, amounting to
successful borrow checking.
They include the \li`Invariant` example described in \Cref{sec:joins},
which Charon-BC is unable to prove.

\subsection{Providing Foundations for Future Language Features}
\label{sec:newtypes}

The Forget and Move traits, that we needed to make our formalism work, turn out to have
already been proposed for the Rust project~\cite{rust-move-trait}.
Our generalized mutable references
also naturally capture new reference types 
that have been proposed over the
years: owning references \li`&own T`~\cite{ownrefs}, which drop their pointee when ended,
uninitialized references \li`&uninit T`~\cite{boisseau25algebra} to a not-yet-initialized location,
and out pointers \li`&out T`~\cite{rust-out-fun-args},
that resemble \li`&uninit T` but additionally guarantee that the place will get initialized before
expiry.
They correspond respectively to
$\tmutb{}{\tbot{\kw{T}}}{\kw{T}}$,
$\tmutb{}{\tbot{\kw{T}}}{\tbot{\kw{T}}}$, and
$\tmutb{}{\kw{T}}{\tbot{\kw{T}}}$.
These can even be turned into each other and a plain $\stmutb{}{T}$
by moving values in or out.
Lastly, supporting loans as first-class values and existentially quantified
lifetimes allows supporting
self-referential types;
\citet{matsushita2026} make a similar observation when considering
a borrow-based type system for Haskell.

\section{Related Work}
\label{sec:related}

% \emph{Aeneas}.
Our work is directly inspired by Aeneas~\cite{ho2022aeneas,ho2024sound},
a compiler from a subset of safe Rust to pure models
for the purpose of program verification.
They introduce LLBC, a borrow-centric semantics for Rust equipped with
a \emph{symbolic semantics} resembling an abstract interpretation
that acts as a borrow checker.
This work includes a pen-and-paper proof that successful borrow checking
implies the safety of evaluations in a heap-and-pointer language.
\citet{reynaudmichez2026} and \citet{pak2026partialborrows} mechanize a subset
of the proofs in Rocq; in the process they identify and fix issues in the proofs.
\citet{reynaudmichez2026} cover integers, booleans and mutable references;
\citet{pak2026partialborrows} cover a bigger subset with, e.g., pairs, sums, shared references, and functions with a single lifetime, omitting loops, two-phase borrows, and
recursive ADTs, while extending the type system with view types.
BC can be seen as a more abstract version of LLBC, a variant of which we actually
reuse in our proofs; we also adopt a similar simulation-based proof strategy,
with several mechanization choices inherited from~\citet{reynaudmichez2026}.
While the Aeneas framework supports a large subset of safe Rust, its formalized
semantic foundations are more restricted~\cite{ho2024sound}.
They exclude, e.g., ADTs and type instantiations
containing borrows, as well as nested borrows in function signatures. Our work supports these features,
is mechanized in Lean, and additionally supports extensions to Rust such as
loans as first-class types.
Extending BC with view types would be an interesting next step.

RustBelt~\cite{rustbelt} introduces $\lambda_{\text{Rust}}$, a continuation-passing style language
inspired by MIR. Its main contribution is a semantic soundness proof, mechanized in Coq on top of
Iris~\cite{jung2018iris}: types are interpreted as predicates in separation logic, and
every typing rule is proven sound with respect to this interpretation;
this makes the approach extensible.
RustBelt and BC address different questions.
RustBelt leverages its extensibility to prove that libraries implemented with unsafe code
are safely encapsulated by their types; lifetime inference is orthogonal:
$\lambda_{\text{Rust}}$ uses ghost instructions to explicitly state where lifetimes
start and end, which can be placed anywhere, yielding non-lexical lifetimes.
In contrast, unsafe code is out of scope for BC, which instead focuses on a type system
that can be used for lifetime inference, and from which we derive a borrow checker
implementation (\Cref{sec:evaluation}).
The scope of the supported safe Rust also differs:
$\lambda_{\text{Rust}}$ does not model two-phase borrows, drops,
or unwinding.

Several works have brought notions of linearity, ownership and
borrowing to functional languages including OCaml~\cite{lorenzen2024oxcaml,georges2025},
Haskell~\cite{linearhaskell,matsushita2026} or ML
(Affe~\cite{radanne2020affe}), or designed new calculi and languages around
them~\cite{orchard2019,marshall2024ownership,wagner2025,brandon2026}.
% we focus on the most relevant.
Wagner et al.'s Borrow Calculus (BoCa)~\cite{wagner2025} defines a type system
for an untyped $\lambda$-calculus with manual memory management, that supports
linearity and immutable and mutable borrows with lexical lifetimes; it comes
with a pen and paper proof of memory safety and leakage freedom.
Pure Borrow~\cite{matsushita2026} implements Rust-style borrowing as a library
in Linear Haskell~\cite{linearhaskell}. Like in BC, loans are first class:
borrowing a value yields a borrower and a lender, which can be used to reclaim
the value once the lifetime has ended.
Lifetimes are either lexically scoped, by means of high-level combinators, or manually
threaded with lifetime tokens in the style of RustBelt, yielding a form of non-lexical
lifetimes.
They conjecture memory safety and prove on paper that safety implies
leakage freedom.
Both works target functional languages that have coarser notions of borrowing
and updates than imperative languages like Rust: for instance, borrows are created by
calling dedicated functions that consume values, while we use a finer notion
of places like in Rust, for which we had to introduce a notion of forgettability.
Brandon et al.~\cite{brandon2026} design L\&, a pure, first-order functional
language with shared borrows and non-lexical lifetimes.
They use borrows to avoid relying on reference-counting operations and
use an interprocedural lifetime inference algorithm, while BC leverages
function signatures for modularity.
As L\& is pure, all borrows are immutable, and additionally not first-class.

Nowacki et al.~\cite{nowacki2026borrow} present a type system for the borrow checker of
Move; they mechanize a soundness proof in Lean.
Like in Rust, borrows target places, allowing fine-grained borrowing.
However, Move borrows are second class: nested borrows are not supported,
and borrows cannot be stored in data structures.
Move thus does not need a notion of lifetimes: instead, the
relation between a borrower and its lender can be tracked by regular
expressions; aliasing checks then reduce to checking the emptiness of a regexp.

\son{\emph{Other formalizations of Rust's borrow checker}.Oxide~\cite{aaron2019}.
  Random stuff: FeatherWeight Rust~\cite{pearce2021}, the K-MIR
  things~\cite{kan2020,wang2018}: limited subsets of Rust that do not support the most
  intricate features.
  Please don't make me write something about these.}

The Rust compiler ships with several borrow checkers: NLL~\cite{nllstable},
used by default on the stable version of \li`rustc`, and the two versions
of its in-development successor, Polonius~\cite{polonius,poloniusalpha},
available on the nightly version of \li`rustc`.
Polonius computes, at every program point, the set of loans each lifetime may depend on,
where a loan is identified by the program point of the borrow which created it.
In practice this is extremely powerful, as illustrated in \Cref{sec:joins};
we intentionally model lifetimes as identifiers that can be substituted or resurrected
for the purpose of capturing this expressivity.
None of the Rust borrow checkers has a formal soundness argument, and the
interaction of lifetimes with other features of the language (e.g., implied bounds,
traits) is a known source of soundness bugs~\cite{rust25860,sim2026rust};
we see our work, that comes with mechanized proofs, as a first step in this direction.
Their scope however goes far beyond this paper: 
their performance allows borrow checking at scale, while supporting the entire Rust
language including, e.g., traits or async.

Verona~\cite{arvidsson2023}
takes a different approach from Rust by enforcing ownership and memory safety at
the granularity of isolated regions.
Each region uses its own local memory management by means of, e.g., garbage collection,
permitting arbitrary aliasing inside regions, while using a notion of reference
capabilities to enforce isolation between regions and safely open and access them.

Place Capability Graphs~\cite{pcg2025}
leverage \li`rustc`'s lifetime inference to capture the links between borrowers
and lenders at every program point, allowing, e.g., a graph visualization.

\son{a-mir-formality (\url{https://github.com/rust-lang/a-mir-formality})?MiniRust?}

\son{typestate~\cite{typestate1986}}

\af{Mezzo}

% \section{Conclusion}
% \label{sec:conclusion}
% 0.5 pages

\myparagraph{AI Use.}
We used Opus 5, Opus 5.5, GPT-6.1 Sol, GPT-6 Astra, and Gemini 4 Neon in the course of this project.
We designed the rules for BC  and the top-level theorem statements
ourselves, with LLM assistance only for the typesetting.
Agents then ported the rules and statements to Lean and mechanized the proofs.
The design of the type system was done alongside and informed by this Lean mechanization,
and proceeded in a series of incremental extensions.
In the process of doing the proofs, we initially gave strict guidance to the agents,
then gradually allowed them more freedom
as we transitioned to more capable models, starting in particular with Opus 5.5.
Specifically, when proving the soundness of the subset of BC that
includes shared, mutable, reserved borrows, and (recursive) datatypes,
we provided all the invariants and high-level proof strategies, including semantics for intermediate languages
to help with the simulation proof.
We gave the agents more freedom to infer invariants when extending the proof to
function pointers, then gave them complete autonomy
for the proofs about self-referential types.
We carefully reviewed the mechanization of BC and the top level theorems;
we consider the rest to be proof artifacts.
The implementation of the prototype borrow checker
was driven and authored by us also
with LLM assistance, particularly for bug-fixing.

\begin{acks}
We thank Matthew Parkinson and Jonathan Protzenko for useful comments about preliminary versions of this paper.
This work received funding from the France 2030 program managed by the French National Research Agency under grant agreement ANR-22-PTCC-0001.
\end{acks}

\section*{Data-Availability Statement}

Our Lean mechanization of BC and its soundness proof are publicly
available~\cite{borrow-calculus-repo}, together with our prototype Rust borrow checker
(Charon-BC) and the \li`rustc` borrow-checking testsuite~\cite{charon-bc-repo},
that serve as a replication package for our experimental evaluation.

\bibliographystyle{ACM-Reference-Format}
\bibliography{conferences,cited}

\ifappendix
\pagebreak
\appendix
\crefalias{section}{appendix}
\crefalias{subsection}{subappendix}
% Formal rules of the Borrow Calculus (appendix).
% Ported from the reference typst documents (borrow-check repository, doc/BC/*.typ).
% Included by paper.tex when \withappendix is true.

% Additional notations, only used in the appendix
\newcommand{\ploan}{{\downarrow}}
\newcommand{\pconsfield}[3]{\dcons{#1}{#2}.#3}
\newcommand{\dlookup}[1]{\mathcal{D}[#1]}
\newcommand{\dfield}[2]{#1.\kw{#2}}
\newcommand{\dat}[3]{#1.\kw{#2}[#3]}
\newcommand{\dconsfield}[3]{\dcons{#1}{#2}.\kw{fields}[#3]}
\newcommand{\dlen}[1]{|#1|}
\newcommand{\ttyof}[1]{\kw{type}(#1)}
\newcommand{\padtmode}[3]{\kw{adt\_mode}(#1, #2, #3)}
\newcommand{\vmsubtype}[6]{\kw{subtype}(#1, #2, #3, #4, #5, #6)}
\newcommand{\jmequiv}[5]{#1, #2, #3 \vdash #4 \equiv #5}
\newcommand{\vlftcomp}[4]{\kw{lifetime\_comp}(#1, #2, #3, #4)}
\newcommand{\preplacedead}[3]{\kw{replace\_dead}(#1, #2, #3)}
\newcommand{\lfreshbelow}[2]{#1 \cup \{#2\} \cup \{#2 \le \alpha \mid \alpha \in #1\}}
\newcommand{\lremove}[2]{#1.\kw{remove}\;#2}
\newcommand{\lextend}[3]{#1 \cup \{#2, #3\}}
\newcommand{\pfreshv}[2]{\kw{fresh}(#1, #2)}
\newcommand{\tfnsig}[4]{\kw{sig}(#1, #2, #3, #4)}
\newcommand{\padtlftforgettable}[3]{\kw{adt\_lft\_forgettable}(#1, #2, #3)}
\newcommand{\jlftctxle}[2]{#1 \le #2}
\newcommand{\jevalblock}[6]{\bcctx{#1;#2;#3;#4} \vdash #5 \Downarrow #6}
\newcommand{\olift}[1]{\kw{lift}(#1)}
\newcommand{\pexpand}[3]{\kw{expand}(#1, #2, #3)}
\newcommand{\psymbof}[1]{\kw{symbolic\_ids}(#1)}
\newcommand{\pwellformed}[2]{#1 \vdash \kw{wf}(#2)}
\newcommand{\pcopyable}[3]{\bcctx{#1;#2} \vdash \kw{copyable}(#3)}
\newcommand{\pislit}[1]{\kw{is\_literal\_type}(#1)}
\newcommand{\psigned}[1]{\kw{signed}(#1)}
\newcommand{\jalllive}[2]{#1 \vdash \kw{live}(#2)}
\newcommand{\oarith}{\odot_{\kw{arith}}}
\newcommand{\ocmp}{\odot_{\kw{cmp}}}
\newcommand{\obit}{\odot_{\kw{bit}}}
\newcommand{\oshift}{\odot_{\kw{shift}}}
\newcommand{\kcall}{\kw{Call}}
\newcommand{\nodup}[1]{\kw{nodup}(#1)}
\newcommand{\tvariants}[3]{#1\langle #2 \rangle.\{\ov{#3}\}}
\newcommand{\vlookup}[2]{#1(#2)}
\newcommand{\psome}[1]{\kw{some}(#1)}
\newcommand{\pnone}{\kw{none}}
\newcommand{\dconsexists}[2]{\dcons{#1}{#2}.\kw{exists}}
\newcommand{\dconsexistsat}[3]{\dcons{#1}{#2}.\kw{exists}[#3]}
\newcommand{\dfieldtypes}[5]{#1.\kw{field\_types}\;#2\;#3\;#4\;#5}
\newcommand{\jfold}[6]{\bcctx{#1;#2;#3} \vdash #5 \mathrel{\underset{#4}{\overset{\kw{fold}}{\rightsquigarrow}}} #6}
\newcommand{\pnoborrowloanpath}[2]{\kw{no\_borrow\_loan\_path}(#1, #2)}
\newcommand{\pnoshared}[2]{\kw{no\_shared}(#1, #2)}

\section{Formal Rules of the Borrow Calculus}
\label{sec:appendix-bc}

This appendix provides the full rules of BC;
the full rules, with detailed explanations, can also be found in the PDFs that accompany
the Lean development~\cite{borrow-calculus-repo}.
The rules presented in the body of the paper are slightly simplified for the purpose
of clarity.
We detail the differences below:
\begin{itemize}
\item The subtyping judgement $\jmsubtype{}{\Delta}{\Gamma}{A}{m}{\tau}{\tau'}$
  carries a \emph{mode} $m \in \{\mregular,\mshared,\mfnptr\}$.
  We use the mode $\mfnptr$ to restrict subtyping of function pointers
  (\Cref{sec:fnptrs}).
  We additionally introduce the mode $\mshared$ to allow eliminating shared loans
  inside of shared borrows (see \ruleref{Subtype-SharedBorrow},
    \ruleref{Subtype-Shared-SharedLoan-Left}).
    In the body of the paper, we implicitly assume the mode is $\mregular$.
  The mode $\mshared$ is strictly more permissive than $\mregular$, which is
  strictly more permissive than $\mfnptr$.  
\item Place evaluation $\jplaceg{\Gamma}{\Omega}{p}{k}{\tau}{\pi}$ evaluates
  to a \emph{path} $\pi$; reads and writes operate over such paths rather
  than directly over places. Paths are useful to disambiguate sub-expressions in the presence of
  loans; this is a technical detail that we omit in the body of the paper.
\item We simplified some rules in the body of the paper (e.g., \ruleref{Subtype-MutLoan-Forget} and
  \ruleref{Subtype-SharedLoan-Subsumed}); we give the general rules in this appendix
  (the general rules imply the simplified ones).
\item We include the extension of BC with singleton literal types, symbolic values,
  conditional types, and sets of variants, which we use to model drop flags and
  partially dropped enumerations (\Cref{sec:implrust}).
\item We include the folding, unfolding, and forgetting rules for ADTs with existential lifetimes, that we use to encode self-referential types (\Cref{sec:self-ref}).
\item The statement evaluation rules (see \ruleref{Eval-Assign}) evaluate to \emph{sets} of outcomes.
\end{itemize}
As in the body of the paper, the declaration context $\mathcal{D}$ is implicit
in the judgements, and we only use it explicitly when looking up a
declaration.

\begin{figure}[h!]
\[
\begin{array}{@{}r@{\;\;}c@{\;\;}l@{\qquad}l@{}}
  \tau & ::= & \ldots \mid \tsymb{s}{\tlit} \mid \tite{s}{\tau}{\tau}
    \mid \tvariantsset{T}{\ov{\tau}}{C_n\,\ov{\tau}, \ldots}
    & \text{type (extended for drops)} \\
  \tlit & ::= & \tbool \mid \tint \mid \vlit & \text{literal type (with singletons)} \\
  \vlit & ::= & \ktrue \mid \kfalse \mid n : \tint & \text{literal value} \\
  s & & & \text{symbolic identifier} \\[1ex]
  \Pi & ::= & \pempty \mid * :: \Pi \mid .f :: \Pi \mid \ploan :: \Pi
    & \text{path projections} \\
  \pi & ::= & \tpath{i}{\Pi} & \text{path} \\
  k & ::= & \kmut \mid \kimmut \mid \knoshrderef \mid \kderef{\alpha}
    & \text{capability ($\alpha \neq \emptyset$)} \\
  m & ::= & \mregular \mid \mshared \mid \mfnptr & \text{subtyping mode} \\
  \iota & ::= & \kin \mid \kout & \text{forgettability mode} \\[1ex]
  \Gamma & ::= & \{\kw{live} = \ov{\alpha};\; \kw{frozen} = \ov{\alpha};\;
    \kw{constraints} = \lftCstrs\} & \text{lifetime context} \\
  \Delta & ::= & \{\kw{vars} = \ov{a};\; \kw{constraints} = \ov{\delta}\}
    & \text{type-variable context} \\
  \delta & ::= & a : \kw{Copy} \mid a : \kw{Move} \mid a : \kw{Forget}
    & \text{type-variable constraint} \\
  \Omega & ::= & \pempty \mid (x \shortmapsto \tau) :: \Omega & \text{environment} \\[1ex]
  r & ::= & \runit \mid \ereturn \mid \ebreak{n} \mid \econtinue{n} & \text{result} \\
  o & ::= & \ostate{r}{\Gamma}{\Omega} & \text{outcome} \\
  \kOut & & & \text{set of outcomes}
\end{array}
\]
\caption{Extensions to the grammar of \Cref{fig:types,fig:langgrammar}}
\label{fig:appendix-grammar}
\end{figure}

\myparagraph{Sets of variants.}
We use sets of variants $\tvariantsset{T}{\ov{\tau}}{C_n\,\ov{\upsilon}, \ldots}$
when dropping values: some fields of a variant may have been dropped and thus
become invalid, forbidding us from folding the ADT; sets of variants allow us to
precisely keep track of the dropped fields (the type arguments $\ov{\tau}$ serve
only as layout information).
Note that we allow the set to be empty, in which case the value is not
constructible (like enumerations with no variants).
We represent a set of variants as a partial function $V$ of length $\dlen{V}$
from constructor indices $n$ to optional lists of field types
($\psome{\ov{\upsilon}}$ or $\pnone$), and use the alternative notation
$\tvariants{T}{\ov{\tau}}{\vlookup{V}{n}}$ to refer to this function.

\subsection{Declarations and Type Variables}
\label{sec:appendix-decls}

Compared to the grammar shown in the body of the paper, type declarations
additionally have \emph{callability} clauses $\ov{a : \kcall}$, that
list the type parameters that may be used inside function pointers.
We use the $\mfnptr$ subtyping mode on the type parameters marked as callable
(see the $\mfnptr$ subtyping mode, and \ruleref{Subtype-Adt}).

We write $\dlookup{T} = T_d$ (resp.\ $\dlookup{f} = f_d$) to state that looking up
$T$ (resp.\ $f$) in declaration context $\mathcal{D}$ gives the type declaration
$T_d$ (resp.\ the function declaration $f_d$).
Given a type declaration $T_d$, we write:
$\dfield{T_d}{lifetimes}$ and $\dfield{T_d}{typeVars}$ for its lifetime and type
parameters, with $\dat{T_d}{lifetimes}{i}.\kw{variance}$ and
$\dat{T_d}{typeVars}{j}.\kw{variance}$ their variances;
$\dfield{T_d}{constructors}$ for its constructors, $\dcons{T_d}{n}$ for its
$n$-th constructor, $\dfield{\dcons{T_d}{n}}{fields}$ for the types of the fields of
$\dcons{T_d}{n}$, $\dconsfield{T_d}{n}{k}$ for the type of its $k$-th field, and
$\dconsexists{T_d}{n}$ for its list of existentially quantified lifetimes
(with $\dconsexistsat{T_d}{n}{l}$ its $l$-th existential lifetime);
$\dfield{T_d}{lifetimeConstraints}$ for its lifetime constraints;
$\dat{T_d}{forget}{j}$ (resp.\ $\dat{T_d}{call}{j}$) to state that the $j$-th type
parameter is marked $\kw{Forget}$ (resp.\ $\kcall$);
$\dfield{T_d}{move}$ (resp.\ $\dfield{T_d}{copy}$) for its optional moveability
(resp.\ copyability) clause, which we model as a vector of booleans $C$ such that
$C[j]$ states whether the $j$-th type parameter must be moveable (resp.\ copyable).
Given a function declaration $f_d$, we similarly write $\dfield{f_d}{lifetimes}$,
$\dfield{f_d}{typeVars}$, $\dfield{f_d}{lifetimeConstraints}$, $\dfield{f_d}{inputs}$
(a list of pairs $(x, \tau)$; $\dat{f_d}{inputs}{k}.\kw{type}$ is the type of the
$k$-th input), $\dfield{f_d}{output}$, $\dfield{f_d}{locals}$, $\dfield{f_d}{body}$,
and $\dat{f_d}{move}{j}$, $\dat{f_d}{copy}{j}$, $\dat{f_d}{forget}{j}$ to state that
the $j$-th type parameter is subject to the corresponding clause.

\begin{mathparpagebreakable}
\inferrule*[lab=\rulename{TyVar-Copy}]
  {(a : \kw{Copy}) \in \dfield{\Delta}{constraints}}
  {\jtycopy{\Delta}{a}}

\inferrule*[lab=\rulename{TyVar-Move}]
  {(a : \kw{Move}) \in \dfield{\Delta}{constraints}}
  {\jtymove{\Delta}{a}}

\inferrule*[lab=\rulename{TyVar-Forget}]
  {(a : \kw{Forget}) \in \dfield{\Delta}{constraints}}
  {\jtyforget{\Delta}{a}}
\end{mathparpagebreakable}

For a type declaration $T_d$ instantiated at lifetime arguments $\ov{\alpha_i}$,
type arguments $\ov{\tau_j}$, and existential lifetimes $\ov{\gamma_l}$ for its
$n$-th constructor, we write:
\begin{align*}
\dfieldtypes{T_d}{n}{\ov{\alpha_i}}{\ov{\tau_j}}{\ov{\gamma_l}} \;&::=\;
  \lsubst{\sigma}{\dfield{\dcons{T_d}{n}}{fields}} \\
\text{where}\quad \sigma \;&=\;
  \{\dat{T_d}{lifetimes}{i} \shortmapsto \alpha_i,\;
    \dat{T_d}{typeVars}{j} \shortmapsto \tau_j, \\
  &\phantom{=\;\{}\;
    \dconsexistsat{T_d}{n}{l} \shortmapsto \gamma_l\}
\end{align*}
for the instantiated field types of constructor $\dcons{T_d}{n}$.

\myparagraph{Well-formed existential lifetimes.}
In a well-formed type declaration $T_d$, the existential lifetimes $\dconsexists{T_d}{n}$
of each constructor are pairwise distinct, distinct from $\dfield{T_d}{lifetimes}$,
and do not appear in $\dfield{T_d}{lifetimeConstraints}$; copyable ADTs (those with a
copy clause) are not allowed to have existential lifetimes.
Furthermore, existential lifetimes may only appear in borrows and
loans in \emph{current} positions (not in function pointers, ADT arguments, promised types of
mutable borrows, or \emph{promised/future} types of reserved borrows and loans).

\subsection{Lifetimes}
\label{sec:appendix-lifetimes}

A lifetime context $\Gamma$ contains a set of live lifetimes, a set of
\emph{frozen} lifetimes (the lifetimes that must outlive the function body, e.g.,
the lifetimes of the signature) and a set of lifetime constraints. We only
manipulate \emph{well-formed} lifetime contexts, whose live lifetimes do not
contain the dead lifetime $\emptyset$ (i.e., $\emptyset \notin \dfield{\Gamma}{live}$),
whose frozen lifetimes are included in the live lifetimes, and whose constraints
only refer to live lifetimes. We write:
\begin{align*}
\alpha \in \Gamma \;&::=\; \alpha \in \dfield{\Gamma}{live} &
\Gamma \vdash \lfrozen{\alpha} \;&::=\; \alpha \in \dfield{\Gamma}{frozen}
\end{align*}
We write $\Gamma \cup \{\alpha\}$ (resp., $\Gamma \cup \lftCstrs$)
for $\Gamma$ extended with a live lifetime (resp., a set of constraints), $\Gamma \vdash \alpha = \beta$
for $\jlftle{\Gamma}{\alpha}{\beta} \land \jlftle{\Gamma}{\beta}{\alpha}$, and
$\Gamma \vdash \lftCstrs$ for
$\forall (\lconstr{\alpha}{\beta}) \in \lftCstrs.\; \jlftle{\Gamma}{\alpha}{\beta}$.

\begin{mathparpagebreakable}
\inferrule*[lab=\rulename{Lft-Refl}]
  { }
  {\jlftle{\Gamma}{\alpha}{\alpha}}

\inferrule*[lab=\rulename{Lft-Assum}]
  {(\lconstr{\alpha}{\beta}) \in \dfield{\Gamma}{constraints}}
  {\jlftle{\Gamma}{\alpha}{\beta}}

\inferrule*[lab=\rulename{Lft-Trans}]
  {\jlftle{\Gamma}{\alpha}{\beta} \\
   \jlftle{\Gamma}{\beta}{\gamma}}
  {\jlftle{\Gamma}{\alpha}{\gamma}}

\inferrule*[lab=\rulename{Lft-Dead-Le}]
  {\alpha \notin \Gamma}
  {\jlftle{\Gamma}{\alpha}{\beta}}
\end{mathparpagebreakable}

\myparagraph{Lifetimes of a type.}
$\plfts{\tau}$ is the set of the (non-empty) free lifetimes occurring in $\tau$,
ignoring the lifetimes that appear in layout annotations (e.g., inside bottoms);
we lift this to environments as $\plfts{\Omega} ::= \bigcup_{(x \shortmapsto \tau) \in \Omega} \plfts{\tau}$,
and write $\plfts{\Gamma} ::= \dfield{\Gamma}{live} \cup \dfield{\Gamma}{frozen}$.
The lifetimes of $\tau$ are all \emph{live} when:
\[
\jalllive{\Gamma}{\tau} \;::=\; \emptyset \notin \tau \land \plfts{\tau} \subseteq \Gamma
\]

\myparagraph{Killing lifetimes.} Ending a set of lifetimes $A$ removes all the
(non-strictly) shorter lifetimes from the lifetime context, as well as the
constraints which mention them:
\begin{align*}
\lclosure{\Gamma}{A} \;&::=\; C
\cup \text{$\{\lconstr{\gamma}{\gamma'} \in \text{$\dfield{\Gamma}{constraints}$} \mid \gamma \in C \lor \gamma' \in C\}$} \\
\text{where}\quad C \;&::=\; \text{$\{\beta \in \Gamma \mid \exists \alpha \in A.\; \jlftle{\Gamma}{\beta}{\alpha}\}$}
\end{align*}

\myparagraph{Removing a lifetime.} Removing a lifetime $\alpha$ drops $\alpha$
and every constraint mentioning $\alpha$ from the lifetime context (unlike
$\lkill{\Gamma}{\{\alpha\}}$, it does not remove lifetimes shorter than $\alpha$):
\begin{align*}
\lremove{\Gamma}{\alpha} \;&::=\;
  \{\kw{live} = \dfield{\Gamma}{live} \setminus \{\alpha\};\;
    \kw{frozen} = \dfield{\Gamma}{frozen} \setminus \{\alpha\}; \\
  &\phantom{::=\;\{}\;\kw{constraints} =
    \{\lconstr{\beta}{\gamma} \in \dfield{\Gamma}{constraints} \mid
      \beta \neq \alpha \land \gamma \neq \alpha\}\}
\end{align*}

\myparagraph{Lifetime context subsumption.}
\begin{align*}
\jlftctxle{\Gamma}{\Gamma'} \;::=\;
  & (\forall \alpha.\; \alpha \in \Gamma \Rightarrow \alpha \in \Gamma') \land
  (\forall \alpha.\; \Gamma \vdash \lfrozen{\alpha} \Rightarrow \Gamma' \vdash \lfrozen{\alpha}) \\
  & \land (\forall \alpha\, \beta.\; \jlftle{\Gamma}{\alpha}{\beta} \Rightarrow \jlftle{\Gamma'}{\alpha}{\beta})
\end{align*}

\myparagraph{Fresh lifetimes and extensions.} We write
$\pfreshv{\ov{\beta}}{X} ::= \nodup{\ov{\beta}} \land \emptyset \notin \{\ov{\beta}\} \land \{\ov{\beta}\} \cap X = \emptyset$.
Extending a lifetime context $\Gamma$ with fresh lifetimes $\ov{\beta}$ and constraints
$\lftCstrs$ kills the lifetimes that $\lftCstrs$ constrains to be shorter than a dead
lifetime, and ignores the constraints whose shorter lifetime is dead:
\begin{align*}
\lextend{\Gamma}{\ov{\beta}}{\lftCstrs} \;&::=\; \lkill{\Gamma_1}{A}
  \qquad \text{where} \\
\Gamma_1 \;&::=\; \{\kw{live} = \dfield{\Gamma}{live} \cup \ov{\beta};\;
  \kw{frozen} = \dfield{\Gamma}{frozen}; \\
  &\phantom{::=\;\{}\;\kw{constraints} = \dfield{\Gamma}{constraints} \cup
    \{\lconstr{\gamma}{\gamma'} \in \lftCstrs \mid \gamma, \gamma' \in \Gamma_1\}\} \\
A \;&::=\; \{\gamma \in \Gamma_1 \mid \exists (\lconstr{\gamma}{\gamma'}) \in \lftCstrs.\;
  \gamma' \notin \Gamma_1\}
\end{align*}

We write $\lfreshbelow{\Gamma}{\gamma}$ for the extension of $\Gamma$ with a non-empty
lifetime $\gamma$ shorter than all the live lifetimes of $\Gamma$.
$\preplacedead{\Gamma}{\gamma}{\tau}$ replaces with $\gamma$ every free lifetime of $\tau$
that is dead in $\Gamma$.

\myparagraph{Function pointers.} A function-pointer type
$\tfnptr{\ov{\alpha}}{\lftCstrs}{\ov{\tau_k}}{\tau}$ binds the lifetimes
$\ov{\alpha}$ in $\lftCstrs$, $\ov{\tau_k}$ and $\tau$ (up to renaming). We write
$\tau[\ov{\beta}/\ov{\alpha}]$ for the substitution of $\ov{\alpha}$ with $\ov{\beta}$
in $\tau$, which we use to open the binders of function pointers.
Given a function $f$ with $\dlookup{f} = f_d$ and
$\dfield{f_d}{inputs} = \ov{(x_k, \tau_k)}$, lifetimes $\ov{\gamma}$ to bind,
lifetime arguments $\ov{\alpha_i}$ and type arguments $\ov{\tau'_j}$, we define the
\emph{instantiated signature} of $f$:
\begin{align*}
\tfnsig{f}{\ov{\gamma}}{\ov{\alpha_i}}{\ov{\tau'_j}} \;&::=\;
  \tfnptr{\ov{\gamma}}{\lsubst{\sigma}{\dfield{f_d}{lifetimeConstraints}}}
    {\ov{\lsubst{\sigma}{\tau_k}}}{\lsubst{\sigma}{\dfield{f_d}{output}}} \\
\text{where}\quad \sigma \;&=\; \{\dat{f_d}{lifetimes}{i} \shortmapsto \alpha_i,\;
  \dat{f_d}{typeVars}{j} \shortmapsto \tau'_j\}
\end{align*}

\subsection{Well-Formed Types}
\label{sec:appendix-wf}

\[
\begin{array}{@{}l@{\;::=\;}l@{}}
\pwellformed{\Delta}{\tlit} & \ktrue \\
\pwellformed{\Delta}{a} & a \in \dfield{\Delta}{vars} \\
\pwellformed{\Delta}{(\ov{\tau_i})} & \forall i.\; \pwellformed{\Delta}{\tau_i} \\
\pwellformed{\Delta}{\tadt{T}{\ov{\alpha_i}}{\ov{\tau_j}}} &
  \exists T_d.\; \dlookup{T} = T_d \land
  \dlen{\dfield{T_d}{lifetimes}} = \dlen{\ov{\alpha_i}} \\
  & \quad \land\; \dlen{\dfield{T_d}{typeVars}} = \dlen{\ov{\tau_j}} \land
  \forall j.\; \pwellformed{\Delta}{\tau_j} \\
\pwellformed{\Delta}{\tcons{T}{n}{\ov{\tau_j}}{\ov{\upsilon_k}}} &
  (\forall j.\; \pwellformed{\Delta}{\tau_j}) \land
  (\forall k.\; \pwellformed{\Delta}{\upsilon_k}) \land
  \exists T_d.\; \dlookup{T} = T_d \\
  & \quad \land\; \dlen{\dfield{T_d}{typeVars}} = \dlen{\ov{\tau_j}} \land
  n < \dlen{\dfield{T_d}{constructors}} \\
  & \quad \land\; \dlen{\dfield{\dcons{T_d}{n}}{fields}} = \dlen{\ov{\upsilon_k}} \land
  \forall k.\; \jcompat{}{\lsubst{\sigma}{\dconsfield{T_d}{n}{k}}}{\upsilon_k} \\
  & \quad \text{where } \sigma = \{\dat{T_d}{lifetimes}{i} \shortmapsto \emptyset,\;
    \dat{T_d}{typeVars}{j} \shortmapsto \tau_j\} \\
\pwellformed{\Delta}{\tbox{\tau}} & \pwellformed{\Delta}{\tau} \\
\pwellformed{\Delta}{\tmutb{\alpha}{\tau_p}{\tau_c}} &
  \jcompat{}{\tau_p}{\tau_c} \land \pwellformed{\Delta}{\tau_p} \land \pwellformed{\Delta}{\tau_c} \\
\pwellformed{\Delta}{\tshrb{\alpha}{\tau}} & \pwellformed{\Delta}{\tau} \\
\pwellformed{\Delta}{\tresb{\alpha}{\tau_p}{\beta}{\tau_f}} &
  \jcompat{}{\tau_p}{\tau_f} \land \pwellformed{\Delta}{\tau_p} \land \pwellformed{\Delta}{\tau_f} \\
\pwellformed{\Delta}{\tmutl{\alpha}{\tau}} & \pwellformed{\Delta}{\tau} \\
\pwellformed{\Delta}{\tshrl{\alpha}{\tau}} & \pwellformed{\Delta}{\tau} \\
\pwellformed{\Delta}{\tresl{\alpha}{\tau_p}{\tau_c}{\beta}{\tau_f}} &
  \jcompat{}{\tau_p}{\tau_c} \land \jcompat{}{\tau_p}{\tau_f} \\
  & \quad \land\; \pwellformed{\Delta}{\tau_p} \land \pwellformed{\Delta}{\tau_c} \land \pwellformed{\Delta}{\tau_f} \\
\pwellformed{\Delta}{\tbot{\tau}} & \pwellformed{\Delta}{\tau} \\
\multicolumn{2}{@{}l@{}}{\pwellformed{\Delta}{\tfnptr{\ov{\alpha}}{\lftCstrs}{\ov{\tau_k}}{\tau}} \;::=\;} \\
  & \quad (\forall k.\; \pwellformed{\Delta}{\tau_k}) \land \pwellformed{\Delta}{\tau} \\
\pwellformed{\Delta}{\tsymb{s}{\tlit}} & \ktrue \\
\pwellformed{\Delta}{\tite{s}{\tau_0}{\tau_1}} &
  \jcompat{}{\tau_0}{\tau_1} \land \pwellformed{\Delta}{\tau_0} \land \pwellformed{\Delta}{\tau_1} \\
\pwellformed{\Delta}{\tvariants{T}{\ov{\tau_j}}{\vlookup{V}{n}}} &
  (\forall j.\; \pwellformed{\Delta}{\tau_j}) \land
  \exists T_d.\; \dlookup{T} = T_d \\
  & \quad \land\; \dlen{\dfield{T_d}{typeVars}} = \dlen{\ov{\tau_j}} \land
  \dlen{\dfield{T_d}{constructors}} = \dlen{V} \\
  & \quad \land\; \forall n, \ov{\upsilon_k}.\; \vlookup{V}{n} = \psome{\ov{\upsilon_k}} \Rightarrow
    \dlen{\dfield{\dcons{T_d}{n}}{fields}} = \dlen{\ov{\upsilon_k}} \\
  & \quad\quad \land\; (\forall k.\; \jcompat{}{\lsubst{\sigma}{\dconsfield{T_d}{n}{k}}}{\upsilon_k})
    \land (\forall k.\; \pwellformed{\Delta}{\upsilon_k}) \\
  & \quad \text{where } \sigma = \{\dat{T_d}{lifetimes}{i} \shortmapsto \emptyset,\;
    \dat{T_d}{typeVars}{j} \shortmapsto \tau_j\}
\end{array}
\]

\subsection{Compatibility}
\label{sec:appendix-compat}

\begin{mathparpagebreakable}
\inferrule*[lab=\rulename{Compat-Rfl}]
  { }
  {\jcompat{}{\tau}{\tau}}

\inferrule*[lab=\rulename{Compat-Symm}]
  {\jcompat{}{\tau'}{\tau}}
  {\jcompat{}{\tau}{\tau'}}

\inferrule*[lab=\rulename{Compat-Trans}]
  {\jcompat{}{\tau}{\tau''} \\
   \jcompat{}{\tau''}{\tau'}}
  {\jcompat{}{\tau}{\tau'}}

\inferrule*[lab=\rulename{Compat-Tuple}]
  {\dlen{\ov{\tau_i}} = \dlen{\ov{\tau'_i}} \\
   \forall i.\; \jcompat{}{\tau_i}{\tau'_i}}
  {\jcompat{}{(\ov{\tau_i})}{(\ov{\tau'_i})}}

\inferrule*[lab=\rulename{Compat-Lit-Value}]
  { }
  {\jcompat{}{\vlit}{\ttyof{\vlit}}}

\inferrule*[lab=\rulename{Compat-MutBorrow}]
  {\jcompat{}{\tau_1}{\tau'_1} \\
   \jcompat{}{\tau_2}{\tau'_2}}
  {\jcompat{}{\tmutb{\alpha}{\tau_1}{\tau_2}}{\tmutb{\beta}{\tau'_1}{\tau'_2}}}

\inferrule*[lab=\rulename{Compat-SharedBorrow}]
  {\jcompat{}{\tau}{\tau'}}
  {\jcompat{}{\tshrb{\alpha}{\tau}}{\tshrb{\beta}{\tau'}}}

\inferrule*[lab=\rulename{Compat-ReservedBorrow}]
  {\jcompat{}{\tmutb{\beta}{\tau_f}{\tau_p}}{\tau}}
  {\jcompat{}{\tresb{\alpha}{\tau_p}{\beta}{\tau_f}}{\tau}}

\inferrule*[lab=\rulename{Compat-Box}]
  {\jcompat{}{\tau}{\tau'}}
  {\jcompat{}{\tbox{\tau}}{\tbox{\tau'}}}

\inferrule*[lab=\rulename{Compat-MutLoan}]
  {\jcompat{}{\tau}{\tau'}}
  {\jcompat{}{\tmutl{\alpha}{\tau}}{\tau'}}

\inferrule*[lab=\rulename{Compat-SharedLoan}]
  {\jcompat{}{\tau}{\tau'}}
  {\jcompat{}{\tshrl{\alpha}{\tau}}{\tau'}}

\inferrule*[lab=\rulename{Compat-ReservedLoan}]
  {\jcompat{}{\tau_p}{\tau_c} \\
   \jcompat{}{\tau_c}{\tau_f} \\
   \jcompat{}{\tau_c}{\tau}}
  {\jcompat{}{\tresl{\alpha}{\tau_p}{\tau_c}{\beta}{\tau_f}}{\tau}}

\inferrule*[lab=\rulename{Compat-Bot}]
  {\jcompat{}{\tau}{\tau'}}
  {\jcompat{}{\tbot{\tau}}{\tau'}}

\inferrule*[lab=\rulename{Compat-Adt}]
  {\dlen{\ov{\alpha}} = \dlen{\ov{\alpha'}} \\
   \dlen{\ov{\tau_j}} = \dlen{\ov{\tau'_j}} \\
   \forall j.\; \jcompat{}{\tau_j}{\tau'_j}}
  {\jcompat{}{\tadt{T}{\ov{\alpha}}{\ov{\tau_j}}}{\tadt{T}{\ov{\alpha'}}{\ov{\tau'_j}}}}

\inferrule*[lab=\rulename{Compat-Cons-Adt}]
  {\dlookup{T} = T_d \\
   \dlen{\ov{\alpha'_i}} = \dlen{\dfield{T_d}{lifetimes}} \\\\
   \dlen{\ov{\tau_j}} = \dlen{\ov{\tau'_j}} = \dlen{\dfield{T_d}{typeVars}} \\
   \forall j.\; \jcompat{}{\tau_j}{\tau'_j} \\
   n < \dlen{\dfield{T_d}{constructors}} \\\\
   \sigma = \{\dat{T_d}{lifetimes}{i} \shortmapsto \alpha'_i,\;
     \dat{T_d}{typeVars}{j} \shortmapsto \tau'_j\} \\
   \dlen{\ov{\upsilon_k}} = \dlen{\dfield{\dcons{T_d}{n}}{fields}} \\\\
   \forall k.\; \jcompat{}{\upsilon_k}{\lsubst{\sigma}{\dconsfield{T_d}{n}{k}}}}
  {\jcompat{}{\tcons{T}{n}{\ov{\tau_j}}{\ov{\upsilon_k}}}{\tadt{T}{\ov{\alpha'_i}}{\ov{\tau'_j}}}}

\inferrule*[lab=\rulename{Compat-FnPtr}]
  {\dlen{\ov{\gamma}} = \dlen{\ov{\alpha}} \\
   \dlen{\ov{\gamma'}} = \dlen{\ov{\alpha'}} \\
   \dlen{\ov{\tau_k}} = \dlen{\ov{\tau'_k}} \\\\
   \forall k.\; \jcompat{}{\tau_k[\ov{\gamma}/\ov{\alpha}]}{\tau'_k[\ov{\gamma'}/\ov{\alpha'}]} \\
   \jcompat{}{\tau[\ov{\gamma}/\ov{\alpha}]}{\tau'[\ov{\gamma'}/\ov{\alpha'}]}}
  {\jcompat{}{\tfnptr{\ov{\alpha}}{\lftCstrs}{\ov{\tau_k}}{\tau}}
    {\tfnptr{\ov{\alpha'}}{\lftCstrs'}{\ov{\tau'_k}}{\tau'}}}

\inferrule*[lab=\rulename{Compat-Symbolic}]
  {\jcompat{}{\tlit}{\tau}}
  {\jcompat{}{\tsymb{s}{\tlit}}{\tau}}

\inferrule*[lab=\rulename{Compat-IfThenElse}]
  {\jcompat{}{\tau_0}{\tau'} \\
   \jcompat{}{\tau_1}{\tau'}}
  {\jcompat{}{\tite{s}{\tau_0}{\tau_1}}{\tau'}}

\inferrule*[lab=\rulename{Compat-Variants-Adt}]
  {\dlookup{T} = T_d \\
   \dlen{\ov{\alpha'_i}} = \dlen{\dfield{T_d}{lifetimes}} \\\\
   \dlen{\ov{\tau_j}} = \dlen{\ov{\tau'_j}} = \dlen{\dfield{T_d}{typeVars}} \\
   \forall j.\; \jcompat{}{\tau_j}{\tau'_j} \\
   \dlen{V} = \dlen{\dfield{T_d}{constructors}} \\\\
   \sigma = \{\dat{T_d}{lifetimes}{i} \shortmapsto \alpha'_i,\;
     \dat{T_d}{typeVars}{j} \shortmapsto \tau'_j\} \\\\
   \forall n, \ov{\upsilon_k}.\; \vlookup{V}{n} = \psome{\ov{\upsilon_k}} \Rightarrow
     \dlen{\ov{\upsilon_k}} = \dlen{\dfield{\dcons{T_d}{n}}{fields}} \land
     \forall k.\; \jcompat{}{\upsilon_k}{\lsubst{\sigma}{\dconsfield{T_d}{n}{k}}}}
  {\jcompat{}{\tvariants{T}{\ov{\tau_j}}{\vlookup{V}{n}}}{\tadt{T}{\ov{\alpha'_i}}{\ov{\tau'_j}}}}
\end{mathparpagebreakable}

\subsection{Subtyping}
\label{sec:appendix-subtyping}

\begin{align*}
\jmequiv{\Delta}{\Gamma}{m}{\tau}{\tau'} \;&::=\;
  \jmsubtype{}{\Delta}{\Gamma}{\emptyset}{m}{\tau}{\tau'} \land
  \jmsubtype{}{\Delta}{\Gamma}{\emptyset}{m}{\tau'}{\tau} \\
\pshare{m} \;&::=\; \kw{if}\; m = \mfnptr\; \kw{then}\; \mfnptr\; \kw{else}\; \mshared \\
\padtmode{T_d}{j}{m} \;&::=\; \kw{if}\; \dat{T_d}{call}{j}\; \kw{then}\; \mfnptr\; \kw{else}\; m \\
\vmsubtype{\Delta}{\Gamma}{m}{\vcovar}{\tau}{\tau'} \;&::=\;
  \jmsubtype{}{\Delta}{\Gamma}{\emptyset}{m}{\tau}{\tau'} \\
\vmsubtype{\Delta}{\Gamma}{m}{\vcontra}{\tau}{\tau'} \;&::=\;
  \jmsubtype{}{\Delta}{\Gamma}{\emptyset}{m}{\tau'}{\tau} \\
\vmsubtype{\Delta}{\Gamma}{m}{\vinv}{\tau}{\tau'} \;&::=\;
  \jmequiv{\Delta}{\Gamma}{m}{\tau}{\tau'} \\
\vlftcomp{\Gamma}{\vcovar}{\alpha}{\beta} \;&::=\; \jlftle{\Gamma}{\beta}{\alpha} \\
\vlftcomp{\Gamma}{\vcontra}{\alpha}{\beta} \;&::=\; \jlftle{\Gamma}{\alpha}{\beta} \\
\vlftcomp{\Gamma}{\vinv}{\alpha}{\beta} \;&::=\; \Gamma \vdash \alpha = \beta \\
\plftfilter{\Gamma}{\alpha}{A} \;&::=\;
  \{\gamma \in \Gamma \mid \jlftle{\Gamma}{\gamma}{\alpha} \land
    \exists \beta \in A.\; \jlftle{\Gamma}{\gamma}{\beta}\}
  \quad (\alpha \neq \emptyset) \\
\plftfilter{\Gamma}{\emptyset}{A} \;&::=\; \emptyset
\end{align*}
Subtyping and forgettability (\Cref{sec:appendix-forget}) are mutually recursive.

\begin{mathparpagebreakable}
\inferrule*[lab=\rulename{Subtype-Refl}]
  { }
  {\jmsubtype{}{\Delta}{\Gamma}{A}{m}{\tau}{\tau}}

\inferrule*[lab=\rulename{Subtype-Trans}]
  {\jmsubtype{}{\Delta}{\Gamma}{A}{m}{\tau_0}{\tau_1} \\
   \jmsubtype{}{\Delta}{\Gamma}{A}{m}{\tau_1}{\tau_2}}
  {\jmsubtype{}{\Delta}{\Gamma}{A}{m}{\tau_0}{\tau_2}}

\inferrule*[lab=\rulename{Subtype-Lit-Value}]
  { }
  {\jmsubtype{}{\Delta}{\Gamma}{A}{m}{\vlit}{\ttyof{\vlit}}}

\inferrule*[lab=\rulename{Subtype-MutBorrow}]
  {\jlftle{\Gamma}{\beta}{\alpha} \\
   \jmsubtype{}{\Delta}{\Gamma}{\emptyset}{m}{\tau'_p}{\tau_p} \\\\
   \jmsubtype{}{\Delta}{\Gamma}{\plftfilter{\Gamma}{\alpha}{A}}{m}{\tau_c}{\tau'_c}}
  {\jmsubtype{}{\Delta}{\Gamma}{A}{m}{\tmutb{\alpha}{\tau_p}{\tau_c}}{\tmutb{\beta}{\tau'_p}{\tau'_c}}}

\inferrule*[lab=\rulename{Subtype-SharedBorrow}]
  {\jlftle{\Gamma}{\beta}{\alpha} \\
   \jmsubtype{}{\Delta}{\Gamma}{\emptyset}{\pshare{m}}{\tau}{\tau'}}
  {\jmsubtype{}{\Delta}{\Gamma}{A}{m}{\tshrb{\alpha}{\tau}}{\tshrb{\beta}{\tau'}}}

\inferrule*[lab=\rulename{Subtype-ReservedBorrow}]
  {\jlftle{\Gamma}{\alpha}{\alpha'} \\
   \jlftle{\Gamma}{\beta'}{\beta} \\\\
   \jmsubtype{}{\Delta}{\Gamma}{\plftfilter{\Gamma}{\beta}{A}}{m}{\tau_p}{\tau'_p} \\
   \jmsubtype{}{\Delta}{\Gamma}{\emptyset}{m}{\tau'_f}{\tau_f}}
  {\jmsubtype{}{\Delta}{\Gamma}{A}{m}{\tresb{\alpha}{\tau_p}{\beta}{\tau_f}}{\tresb{\alpha'}{\tau'_p}{\beta'}{\tau'_f}}}

\inferrule*[lab=\rulename{Subtype-ReservedBorrow-Activate}]
  {m \neq \mfnptr \\
   \alpha \notin \Gamma}
  {\jmsubtype{}{\Delta}{\Gamma}{A}{m}{\tresb{\alpha}{\tau_p}{\beta}{\tau_f}}{\tmutb{\beta}{\tau_f}{\tau_p}}}

\inferrule*[lab=\rulename{Subtype-ReservedBorrow-Right}]
  { }
  {\jmsubtype{}{\Delta}{\Gamma}{A}{m}{\tmutb{\beta}{\tau_f}{\tau_p}}{\tresb{\alpha}{\tau_p}{\beta}{\tau_f}}}

\inferrule*[lab=\rulename{Subtype-MutLoan}]
  {\jlftle{\Gamma}{\alpha}{\beta} \\
   \jmsubtype{}{\Delta}{\Gamma}{A}{m}{\tau}{\tau'}}
  {\jmsubtype{}{\Delta}{\Gamma}{A}{m}{\tmutl{\alpha}{\tau}}{\tmutl{\beta}{\tau'}}}

\inferrule*[lab=\rulename{Subtype-SharedLoan}]
  {\jlftle{\Gamma}{\alpha}{\beta} \\
   \jmsubtype{}{\Delta}{\Gamma}{A \cup \{\beta\}}{m}{\tau}{\tau'}}
  {\jmsubtype{}{\Delta}{\Gamma}{A}{m}{\tshrl{\alpha}{\tau}}{\tshrl{\beta}{\tau'}}}

\inferrule*[lab=\rulename{Subtype-SharedLoan-Subsumed}]
  {m \neq \mfnptr \\
   \beta \in A \\
   \jlftle{\Gamma}{\alpha}{\beta} \\\\
   \jmsubtype{}{\Delta}{\Gamma}{A}{m}{\tau}{\tau'}}
  {\jmsubtype{}{\Delta}{\Gamma}{A}{m}{\tshrl{\alpha}{\tau}}{\tau'}}

\inferrule*[lab=\rulename{Subtype-ReservedLoan}]
  {\jlftle{\Gamma}{\alpha'}{\alpha} \\
   \jlftle{\Gamma}{\beta}{\beta'} \\
   \jmsubtype{}{\Delta}{\Gamma}{\emptyset}{m}{\tau'_p}{\tau_p} \\\\
   \jmsubtype{}{\Delta}{\Gamma}{\plftfilter{\Gamma}{\alpha}{A}}{m}{\tau_c}{\tau'_c} \\
   \jmsubtype{}{\Delta}{\Gamma}{A}{m}{\tau_f}{\tau'_f}}
  {\jmsubtype{}{\Delta}{\Gamma}{A}{m}{\tresl{\alpha}{\tau_p}{\tau_c}{\beta}{\tau_f}}{\tresl{\alpha'}{\tau'_p}{\tau'_c}{\beta'}{\tau'_f}}}

\inferrule*[lab=\rulename{Subtype-ReservedLoan-Activate}]
  {m \neq \mfnptr \\
   \alpha \notin \Gamma \\
   \jcompat{}{\tau_c}{\tau_f} \\\\
   \jforgetbc{}{\Delta}{\Gamma}{\emptyset}{\kout}{\tmutb{\alpha}{\tau_p}{\tau_c}}}
  {\jmsubtype{}{\Delta}{\Gamma}{A}{m}{\tresl{\alpha}{\tau_p}{\tau_c}{\beta}{\tau_f}}{\tmutl{\beta}{\tau_f}}}

\inferrule*[lab=\rulename{Subtype-ReservedLoan-Dead-Right}]
  {m \neq \mfnptr \\
   \alpha \notin \Gamma \\
   \jcompat{}{\tau_p}{\tau_c} \\
   \jcompat{}{\tau_c}{\tau_f}}
  {\jmsubtype{}{\Delta}{\Gamma}{A}{m}{\tmutl{\beta}{\tau_f}}{\tresl{\alpha}{\tau_p}{\tau_c}{\beta}{\tau_f}}}

\inferrule*[lab=\rulename{Subtype-Box}]
  {\jmsubtype{}{\Delta}{\Gamma}{A}{m}{\tau}{\tau'}}
  {\jmsubtype{}{\Delta}{\Gamma}{A}{m}{\tbox{\tau}}{\tbox{\tau'}}}

\inferrule*[lab=\rulename{Subtype-Bot}]
  {\jforgetbc{}{\Delta}{\Gamma}{A}{\kout}{\tau} \\
   \jcompat{}{\tau_b}{\tau} \\\\
   m = \mfnptr \Rightarrow \exists \tau''.\; \tau = \tbot{\tau''}}
  {\jmsubtype{}{\Delta}{\Gamma}{A}{m}{\tau}{\tbot{\tau_b}}}

\inferrule*[lab=\rulename{Subtype-MutBorrow-Dead-Right}]
  {m \neq \mfnptr \\
   \alpha \notin \Gamma \\
   \jforgetbc{}{\Delta}{\Gamma}{A}{\kout}{\tau_0} \\\\
   \jcompat{}{\tau_p}{\tau_c} \\
   \jcompat{}{\tau_0}{\tmutb{\alpha}{\tau_p}{\tau_c}}}
  {\jmsubtype{}{\Delta}{\Gamma}{A}{m}{\tau_0}{\tmutb{\alpha}{\tau_p}{\tau_c}}}

\inferrule*[lab=\rulename{Subtype-SharedBorrow-Dead-Right}]
  {m \neq \mfnptr \\
   \alpha \notin \Gamma \\\\
   \jforgetbc{}{\Delta}{\Gamma}{A}{\kout}{\tau_0} \\
   \jcompat{}{\tau_0}{\tshrb{\alpha}{\tau}}}
  {\jmsubtype{}{\Delta}{\Gamma}{A}{m}{\tau_0}{\tshrb{\alpha}{\tau}}}

\inferrule*[lab=\rulename{Subtype-MutLoan-Dead}]
  {m \neq \mfnptr \\
   \alpha \notin \Gamma \\\\
   \jmsubtype{}{\Delta}{\Gamma}{A}{m}{\tau}{\tau'}}
  {\jmsubtype{}{\Delta}{\Gamma}{A}{m}{\tmutl{\alpha}{\tau}}{\tau'}}

\inferrule*[lab=\rulename{Subtype-MutLoan-Forget}]
  {m \neq \mfnptr \\
   \jmsubtype{}{\Delta}{\lkill{\Gamma}{\alpha}}{A}{m}{\tau}{\tau'} \\\\
   \jforgetbc{}{\Delta}{\Gamma}{A}{\kin}{\tau}}
  {\jmsubtype{}{\Delta}{\Gamma}{A}{m}{\tau}{\tmutl{\alpha}{\tau'}}}

\inferrule*[lab=\rulename{Subtype-MutLoan-Right}]
  {\jmsubtype{}{\Delta}{\Gamma}{A}{m}{\tau}{\tau'}}
  {\jmsubtype{}{\Delta}{\Gamma}{A}{m}{\tau}{\tmutl{\alpha}{\tau'}}}

\inferrule*[lab=\rulename{Subtype-SharedLoan-Dead}]
  {m \neq \mfnptr \\
   \alpha \notin \Gamma \\\\
   \jmsubtype{}{\Delta}{\Gamma}{A}{m}{\tau}{\tau'}}
  {\jmsubtype{}{\Delta}{\Gamma}{A}{m}{\tshrl{\alpha}{\tau}}{\tau'}}

\inferrule*[lab=\rulename{Subtype-SharedLoan-Right}]
  {\jmsubtype{}{\Delta}{\Gamma}{A \cup \{\alpha\}}{m}{\tau}{\tau'}}
  {\jmsubtype{}{\Delta}{\Gamma}{A}{m}{\tau}{\tshrl{\alpha}{\tau'}}}

\inferrule*[lab=\rulename{Subtype-Tuple}]
  {\dlen{\ov{\tau_i}} = \dlen{\ov{\tau'_i}} \\
   \forall i.\; \jmsubtype{}{\Delta}{\Gamma}{A}{m}{\tau_i}{\tau'_i}}
  {\jmsubtype{}{\Delta}{\Gamma}{A}{m}{(\ov{\tau_i})}{(\ov{\tau'_i})}}

\inferrule*[lab=\rulename{Subtype-Adt}]
  {\dlookup{T} = T_d \\
   \dlen{\ov{\alpha_i}} = \dlen{\ov{\alpha'_i}} \\
   \dlen{\ov{\tau_j}} = \dlen{\ov{\tau'_j}} \\\\
   \forall i.\; \vlftcomp{\Gamma}{\dat{T_d}{lifetimes}{i}.\kw{variance}}{\alpha_i}{\alpha'_i} \\\\
   \forall j.\; \vmsubtype{\Delta}{\Gamma}{\padtmode{T_d}{j}{m}}{\dat{T_d}{typeVars}{j}.\kw{variance}}{\tau_j}{\tau'_j}}
  {\jmsubtype{}{\Delta}{\Gamma}{A}{m}{\tadt{T}{\ov{\alpha_i}}{\ov{\tau_j}}}{\tadt{T}{\ov{\alpha'_i}}{\ov{\tau'_j}}}}

\inferrule*[lab=\rulename{Subtype-Cons}]
  {\dlen{\ov{\tau_j}} = \dlen{\ov{\tau'_j}} \\
   \forall j.\; \jcompat{}{\tau_j}{\tau'_j} \\\\
   \dlen{\ov{\upsilon_k}} = \dlen{\ov{\upsilon'_k}} \\
   \forall k.\; \jmsubtype{}{\Delta}{\Gamma}{A}{m}{\upsilon_k}{\upsilon'_k}}
  {\jmsubtype{}{\Delta}{\Gamma}{A}{m}{\tcons{T}{n}{\ov{\tau_j}}{\ov{\upsilon_k}}}{\tcons{T}{n}{\ov{\tau'_j}}{\ov{\upsilon'_k}}}}

\inferrule*[lab=\rulename{Subtype-Cons-Adt}]
  {\dlookup{T} = T_d \\
   \dlen{\ov{\alpha'_i}} = \dlen{\dfield{T_d}{lifetimes}} \\\\
   \dlen{\ov{\tau_j}} = \dlen{\ov{\tau'_j}} = \dlen{\dfield{T_d}{typeVars}} \\
   \forall j.\; \jcompat{}{\tau_j}{\tau'_j} \\
   n < \dlen{\dfield{T_d}{constructors}} \\
   \dconsexists{T_d}{n} = \pempty \\\\
   \sigma = \{\dat{T_d}{lifetimes}{i} \shortmapsto \alpha'_i,\;
     \dat{T_d}{typeVars}{j} \shortmapsto \tau'_j\} \\
   \dlen{\ov{\upsilon_k}} = \dlen{\dfield{\dcons{T_d}{n}}{fields}} \\\\
   \forall k.\; \jmsubtype{}{\Delta}{\Gamma}{A}{m}{\upsilon_k}{\lsubst{\sigma}{\dconsfield{T_d}{n}{k}}}}
  {\jmsubtype{}{\Delta}{\Gamma}{A}{m}{\tcons{T}{n}{\ov{\tau_j}}{\ov{\upsilon_k}}}{\tadt{T}{\ov{\alpha'_i}}{\ov{\tau'_j}}}}

\inferrule*[lab=\rulename{Subtype-Adt-Struct}]
  {\dlookup{T} = T_d \\
   \dlen{\ov{\alpha_i}} = \dlen{\dfield{T_d}{lifetimes}} \\
   \dlen{\dfield{T_d}{constructors}} = 1 \\
   \dconsexists{T_d}{0} = \pempty \\\\
   \dlen{\ov{\tau_j}} = \dlen{\ov{\tau'_j}} = \dlen{\dfield{T_d}{typeVars}} \\
   \forall j.\; \jcompat{}{\tau_j}{\tau'_j} \\\\
   \sigma = \{\dat{T_d}{lifetimes}{i} \shortmapsto \alpha_i,\;
     \dat{T_d}{typeVars}{j} \shortmapsto \tau_j\} \\
   \dlen{\ov{\upsilon_k}} = \dlen{\dfield{\dcons{T_d}{0}}{fields}} \\\\
   \forall k.\; \jmsubtype{}{\Delta}{\Gamma}{A}{m}{\lsubst{\sigma}{\dconsfield{T_d}{0}{k}}}{\upsilon_k}}
  {\jmsubtype{}{\Delta}{\Gamma}{A}{m}{\tadt{T}{\ov{\alpha_i}}{\ov{\tau_j}}}{\tcons{T}{0}{\ov{\tau'_j}}{\ov{\upsilon_k}}}}

\inferrule*[lab=\rulename{Subtype-FnPtr}]
  {\gamma \neq \emptyset \\
   \gamma \notin \plfts{\Gamma} \cup \plfts{\tau_{\mathit{fn}}} \cup \plfts{\tau'_{\mathit{fn}}} \\
   \Gamma' = \lfreshbelow{\Gamma}{\gamma} \\\\
   \preplacedead{\Gamma}{\gamma}{\tau_{\mathit{fn}}} = \tfnptr{\ov{\alpha}}{\lftCstrs}{\ov{\tau_k}}{\tau} \\
   \preplacedead{\Gamma}{\gamma}{\tau'_{\mathit{fn}}} = \tfnptr{\ov{\alpha'}}{\lftCstrs'}{\ov{\tau'_k}}{\tau'} \\\\
   \dlen{\ov{\tau_k}} = \dlen{\ov{\tau'_k}} \\
   \dlen{\ov{\beta}} = \dlen{\ov{\alpha'}} \\
   \pfreshv{\ov{\beta}}{\plfts{\Gamma'} \cup \plfts{\tau_{\mathit{fn}}} \cup \plfts{\tau'_{\mathit{fn}}}} \\\\
   \Gamma'' = \lextend{\Gamma'}{\ov{\beta}}{\lftCstrs'[\ov{\beta}/\ov{\alpha'}]} \\
   \epsilon \neq \emptyset \\
   \epsilon \notin \plfts{\Gamma''} \cup \plfts{\tau_{\mathit{fn}}} \cup \plfts{\tau'_{\mathit{fn}}} \\
   \Gamma''' = \lfreshbelow{\Gamma''}{\epsilon} \\\\
   \dlen{\ov{\lambda_i}} = \dlen{\ov{\alpha}} \\
   \forall i.\; \lambda_i \in \Gamma''' \\
   \Gamma''' \vdash \lftCstrs[\ov{\lambda_i}/\ov{\alpha}] \\\\
   \forall k.\; \jmsubtype{}{\Delta}{\Gamma'''}{\emptyset}{\mfnptr}{\tau'_k[\ov{\beta}/\ov{\alpha'}]}{\tau_k[\ov{\lambda_i}/\ov{\alpha}]} \\\\
   \jmsubtype{}{\Delta}{\Gamma'''}{\emptyset}{\mfnptr}{\tau[\ov{\lambda_i}/\ov{\alpha}]}{\tau'[\ov{\beta}/\ov{\alpha'}]}}
  {\jmsubtype{}{\Delta}{\Gamma}{A}{m}{\tau_{\mathit{fn}}}{\tau'_{\mathit{fn}}}}

\inferrule*[lab=\rulename{Subtype-Symbolic-Elim}]
  {m \neq \mfnptr}
  {\jmsubtype{}{\Delta}{\Gamma}{A}{m}{\tsymb{s}{\tlit}}{\tlit}}

\inferrule*[lab=\rulename{Subtype-SymbolicSubtype}]
  {m \neq \mfnptr \\
   \jmsubtype{}{\Delta}{\Gamma}{A}{m}{\tlit}{\tlit'}}
  {\jmsubtype{}{\Delta}{\Gamma}{A}{m}{\tsymb{s}{\tlit}}{\tsymb{s}{\tlit'}}}

\inferrule*[lab=\rulename{Subtype-IfThenElse}]
  {\jmsubtype{}{\Delta}{\Gamma}{A}{m}{\tau_0}{\tau'_0} \\
   \jmsubtype{}{\Delta}{\Gamma}{A}{m}{\tau_1}{\tau'_1}}
  {\jmsubtype{}{\Delta}{\Gamma}{A}{m}{\tite{s}{\tau_0}{\tau_1}}{\tite{s}{\tau'_0}{\tau'_1}}}

\inferrule*[lab=\rulename{Subtype-Variants}]
  {\dlookup{T} = T_d \\
   \dlen{\ov{\tau_j}} = \dlen{\ov{\tau'_j}} = \dlen{\dfield{T_d}{typeVars}} \\
   \forall j.\; \jcompat{}{\tau_j}{\tau'_j} \\\\
   \dlen{V} = \dlen{V'} = \dlen{\dfield{T_d}{constructors}} \\
   \forall n.\; \vlookup{V}{n} \neq \pnone \Rightarrow \vlookup{V'}{n} \neq \pnone \\\\
   \forall n, \ov{\upsilon_k}, \ov{\upsilon'_k}.\;
     \vlookup{V}{n} = \psome{\ov{\upsilon_k}} \land \vlookup{V'}{n} = \psome{\ov{\upsilon'_k}} \Rightarrow
     \dlen{\ov{\upsilon_k}} = \dlen{\ov{\upsilon'_k}} \\\\
   \forall n, \ov{\upsilon_k}, \ov{\upsilon'_k}.\;
     \vlookup{V}{n} = \psome{\ov{\upsilon_k}} \land \vlookup{V'}{n} = \psome{\ov{\upsilon'_k}} \Rightarrow
     \forall k.\; \jmsubtype{}{\Delta}{\Gamma}{A}{m}{\upsilon_k}{\upsilon'_k} \\\\
   \sigma = \{\dat{T_d}{lifetimes}{i} \shortmapsto \emptyset,\;
     \dat{T_d}{typeVars}{j} \shortmapsto \tau'_j\} \\\\
   \forall n, \ov{\upsilon'_k}.\;
     \vlookup{V}{n} = \pnone \land \vlookup{V'}{n} = \psome{\ov{\upsilon'_k}} \Rightarrow
     \dlen{\ov{\upsilon'_k}} = \dlen{\dfield{\dcons{T_d}{n}}{fields}} \\\\
   \forall n, \ov{\upsilon'_k}.\;
     \vlookup{V}{n} = \pnone \land \vlookup{V'}{n} = \psome{\ov{\upsilon'_k}} \Rightarrow
     \forall k.\; \jcompat{}{\lsubst{\sigma}{\dconsfield{T_d}{n}{k}}}{\upsilon'_k}}
  {\jmsubtype{}{\Delta}{\Gamma}{A}{m}{\tvariants{T}{\ov{\tau_j}}{\vlookup{V}{n}}}{\tvariants{T}{\ov{\tau'_j}}{\vlookup{V'}{n}}}}

\inferrule*[lab=\rulename{Subtype-Cons-Variants}]
  {\dlookup{T} = T_d \\
   \dlen{V} = \dlen{\dfield{T_d}{constructors}} \\\\
   \vlookup{V}{n} = \psome{\ov{\upsilon}} \\
   \forall n'.\; n' \neq n \Rightarrow \vlookup{V}{n'} = \pnone}
  {\jmsubtype{}{\Delta}{\Gamma}{A}{m}{\tcons{T}{n}{\ov{\tau}}{\ov{\upsilon}}}{\tvariants{T}{\ov{\tau}}{\vlookup{V}{i}}}}

\inferrule*[lab=\rulename{Subtype-Variants-Cons}]
  {\dlookup{T} = T_d \\
   \dlen{V} = \dlen{\dfield{T_d}{constructors}} \\
   \dlen{\ov{\tau_j}} = \dlen{\ov{\tau'_j}} \\
   \forall j.\; \jcompat{}{\tau_j}{\tau'_j} \\\\
   \vlookup{V}{n} = \psome{\ov{\upsilon_k}} \\
   \forall n'.\; n' \neq n \Rightarrow \vlookup{V}{n'} = \pnone \\\\
   \dlen{\ov{\upsilon_k}} = \dlen{\ov{\upsilon'_k}} \\
   \forall k.\; \jmsubtype{}{\Delta}{\Gamma}{A}{m}{\upsilon_k}{\upsilon'_k}}
  {\jmsubtype{}{\Delta}{\Gamma}{A}{m}{\tvariants{T}{\ov{\tau_j}}{\vlookup{V}{i}}}{\tcons{T}{n}{\ov{\tau'_j}}{\ov{\upsilon'_k}}}}

\inferrule*[lab=\rulename{Subtype-Variants-Adt}]
  {\dlookup{T} = T_d \\
   \dlen{\ov{\alpha'_i}} = \dlen{\dfield{T_d}{lifetimes}} \\\\
   \dlen{\ov{\tau_j}} = \dlen{\ov{\tau'_j}} = \dlen{\dfield{T_d}{typeVars}} \\
   \forall j.\; \jcompat{}{\tau_j}{\tau'_j} \\
   \dlen{V} = \dlen{\dfield{T_d}{constructors}} \\\\
   \forall n, \ov{\upsilon_k}.\; \vlookup{V}{n} = \psome{\ov{\upsilon_k}} \Rightarrow \dconsexists{T_d}{n} = \pempty \\\\
   \sigma = \{\dat{T_d}{lifetimes}{i} \shortmapsto \alpha'_i,\;
     \dat{T_d}{typeVars}{j} \shortmapsto \tau'_j\} \\\\
   \forall n, \ov{\upsilon_k}.\; \vlookup{V}{n} = \psome{\ov{\upsilon_k}} \Rightarrow
     \dlen{\ov{\upsilon_k}} = \dlen{\dfield{\dcons{T_d}{n}}{fields}} \\\\
   \forall n, \ov{\upsilon_k}.\; \vlookup{V}{n} = \psome{\ov{\upsilon_k}} \Rightarrow
     \forall k.\; \jmsubtype{}{\Delta}{\Gamma}{A}{m}{\upsilon_k}{\lsubst{\sigma}{\dconsfield{T_d}{n}{k}}}}
  {\jmsubtype{}{\Delta}{\Gamma}{A}{m}{\tvariants{T}{\ov{\tau_j}}{\vlookup{V}{n}}}{\tadt{T}{\ov{\alpha'_i}}{\ov{\tau'_j}}}}
\end{mathparpagebreakable}

The shared subtyping mode admits the following additional rules.

\begin{mathparpagebreakable}
\inferrule*[lab=\rulename{Subtype-Shared-Bot}]
  {\jcompat{}{\tau}{\tau_p}}
  {\jmsubtype{}{\Delta}{\Gamma}{A}{\mshared}{\tau}{\tbot{\tau_p}}}

\inferrule*[lab=\rulename{Subtype-Shared-MutBorrow-Dead-Right}]
  {\alpha \notin \Gamma \\
   \jcompat{}{\tau_0}{\tmutb{\alpha}{\tau_p}{\tau_c}}}
  {\jmsubtype{}{\Delta}{\Gamma}{A}{\mshared}{\tau_0}{\tmutb{\alpha}{\tau_p}{\tau_c}}}

\inferrule*[lab=\rulename{Subtype-Shared-SharedBorrow-Dead-Right}]
  {\alpha \notin \Gamma \\
   \jcompat{}{\tau_0}{\tshrb{\alpha}{\tau}}}
  {\jmsubtype{}{\Delta}{\Gamma}{A}{\mshared}{\tau_0}{\tshrb{\alpha}{\tau}}}

\inferrule*[lab=\rulename{Subtype-Shared-MutLoan-Right}]
  {\jmsubtype{}{\Delta}{\lkill{\Gamma}{\alpha}}{A}{\mshared}{\tau}{\tau'}}
  {\jmsubtype{}{\Delta}{\Gamma}{A}{\mshared}{\tau}{\tmutl{\alpha}{\tau'}}}

\inferrule*[lab=\rulename{Subtype-Shared-SharedLoan-Left}]
  {\jmsubtype{}{\Delta}{\Gamma}{A}{\mshared}{\tau}{\tau'}}
  {\jmsubtype{}{\Delta}{\Gamma}{A}{\mshared}{\tshrl{\alpha}{\tau}}{\tau'}}

\inferrule*[lab=\rulename{Subtype-Shared-ReservedLoan}]
  {\jlftle{\Gamma}{\alpha'}{\alpha} \\
   \jlftle{\Gamma}{\beta}{\beta'} \\
   \jcompat{}{\tau_p}{\tau'_p} \\\\
   \jmsubtype{}{\Delta}{\Gamma}{\plftfilter{\Gamma}{\alpha}{A}}{\mshared}{\tau_c}{\tau'_c} \\
   \jmsubtype{}{\Delta}{\Gamma}{A}{\mshared}{\tau_f}{\tau'_f}}
  {\jmsubtype{}{\Delta}{\Gamma}{A}{\mshared}{\tresl{\alpha}{\tau_p}{\tau_c}{\beta}{\tau_f}}{\tresl{\alpha'}{\tau'_p}{\tau'_c}{\beta'}{\tau'_f}}}

\inferrule*[lab=\rulename{Subtype-Shared-ReservedLoan-Activate}]
  {\alpha \notin \Gamma \\
   \jcompat{}{\tau_p}{\tau_c} \\
   \jcompat{}{\tau_c}{\tau_f}}
  {\jmsubtype{}{\Delta}{\Gamma}{A}{\mshared}{\tresl{\alpha}{\tau_p}{\tau_c}{\beta}{\tau_f}}{\tmutl{\beta}{\tau_f}}}
\end{mathparpagebreakable}

\subsection{Forgettability}
\label{sec:appendix-forget}

\ruleref{Forget-Adt} uses the following auxiliary predicate, which checks that
the lifetime context entails the lifetime constraints declared by the ADT:
\begin{align*}
\padtlftforgettable{\Gamma}{T}{\ov{\alpha_i}} \;&::=\;
  \exists T_d.\; \dlookup{T} = T_d \\
  &\phantom{::=\;}\; \land \forall (\lconstr{\beta}{\gamma}) \in \dfield{T_d}{lifetimeConstraints}.\;
  \jlftle{\Gamma}{\lsubst{\sigma}{\beta}}{\lsubst{\sigma}{\gamma}} \\
\text{where}\quad \sigma \;&=\; \{\dat{T_d}{lifetimes}{i} \shortmapsto \alpha_i\}
\end{align*}

\begin{mathparpagebreakable}
\inferrule*[lab=\rulename{Forget-Subtype}]
  {\jmsubtype{}{\Delta}{\Gamma}{A}{\mregular}{\tau}{\tau'} \\
   \jforgetbc{}{\Delta}{\Gamma}{A}{\iota}{\tau'}}
  {\jforgetbc{}{\Delta}{\Gamma}{A}{\iota}{\tau}}

\inferrule*[lab=\rulename{Forget-Type}]
  {\jtyforget{\Delta}{a}}
  {\jforgetbc{}{\Delta}{\Gamma}{A}{\iota}{a}}

\inferrule*[lab=\rulename{Forget-Box}]
  {\jforgetbc{}{\Delta}{\Gamma}{A}{\kin}{\tau}}
  {\jforgetbc{}{\Delta}{\Gamma}{A}{\iota}{\tbox{\tau}}}

\inferrule*[lab=\rulename{Forget-Lit}]
  { }
  {\jforgetbc{}{\Delta}{\Gamma}{A}{\iota}{\tlit}}

\inferrule*[lab=\rulename{Forget-Bot}]
  { }
  {\jforgetbc{}{\Delta}{\Gamma}{A}{\iota}{\tbot{\tau}}}

\inferrule*[lab=\rulename{Forget-FnPtr}]
  { }
  {\jforgetbc{}{\Delta}{\Gamma}{A}{\iota}{\tfnptr{\ov{\alpha}}{\lftCstrs}{\ov{\tau_k}}{\tau}}}

\inferrule*[lab=\rulename{Forget-Tuple}]
  {\forall i.\; \jforgetbc{}{\Delta}{\Gamma}{A}{\iota}{\tau_i}}
  {\jforgetbc{}{\Delta}{\Gamma}{A}{\iota}{(\ov{\tau_i})}}

\inferrule*[lab=\rulename{Forget-MutBorrow}]
  {\jmsubtype{}{\Delta}{\lkill{\Gamma}{\beta}}{\emptyset}{\mregular}{\tau_c}{\tau_p} \\\\
   \jforgetbc{}{\Delta}{\Gamma}{\plftfilter{\Gamma}{\beta}{A}}{\kin}{\tau_c}}
  {\jforgetbc{}{\Delta}{\Gamma}{A}{\iota}{\tmutb{\beta}{\tau_p}{\tau_c}}}

\inferrule*[lab=\rulename{Forget-SharedBorrow}]
  { }
  {\jforgetbc{}{\Delta}{\Gamma}{A}{\iota}{\tshrb{\beta}{\tau}}}

\inferrule*[lab=\rulename{Forget-ReservedBorrow}]
  {\jforgetbc{}{\Delta}{\Gamma}{A}{\iota}{\tmutb{\beta}{\tau_f}{\tau_p}}}
  {\jforgetbc{}{\Delta}{\Gamma}{A}{\iota}{\tresb{\alpha}{\tau_p}{\beta}{\tau_f}}}

\inferrule*[lab=\rulename{Forget-MutLoan}]
  {\jforgetbc{}{\Delta}{\Gamma}{A}{\iota}{\tau} \\
   \iota = \kin \lor \beta \notin \Gamma}
  {\jforgetbc{}{\Delta}{\Gamma}{A}{\iota}{\tmutl{\beta}{\tau}}}

\inferrule*[lab=\rulename{Forget-SharedLoan}]
  {\jforgetbc{}{\Delta}{\Gamma}{A \cup \{\beta\}}{\iota}{\tau} \\\\
   \iota = \kin \lor \beta \notin \Gamma \lor
     (\exists \gamma \in A.\; \jlftle{\Gamma}{\beta}{\gamma})}
  {\jforgetbc{}{\Delta}{\Gamma}{A}{\iota}{\tshrl{\beta}{\tau}}}

\inferrule*[lab=\rulename{Forget-ReservedLoan}]
  {\jforgetbc{}{\Delta}{\Gamma}{A}{\iota}{\tmutb{\alpha}{\tau_p}{\tau_c}} \\
   \jforgetbc{}{\Delta}{\Gamma}{A}{\iota}{\tmutl{\beta}{\tau_f}}}
  {\jforgetbc{}{\Delta}{\Gamma}{A}{\iota}{\tresl{\alpha}{\tau_p}{\tau_c}{\beta}{\tau_f}}}

\inferrule*[lab=\rulename{Forget-Adt}]
  {\dlookup{T} = T_d \\
   \dlen{\dfield{T_d}{lifetimes}} = \dlen{\ov{\alpha}} \\
   \dlen{\dfield{T_d}{typeVars}} = \dlen{\ov{\tau_j}} \\\\
   \padtlftforgettable{\Gamma}{T}{\ov{\alpha}} \\
   \forall j.\; \dat{T_d}{forget}{j} \Rightarrow \jforgetbc{}{\Delta}{\Gamma}{\emptyset}{\kout}{\tau_j}}
  {\jforgetbc{}{\Delta}{\Gamma}{A}{\iota}{\tadt{T}{\ov{\alpha}}{\ov{\tau_j}}}}

\inferrule*[lab=\rulename{Forget-Cons}]
  {\dlookup{T} = T_d \\
   \dlen{\dfield{T_d}{typeVars}} = \dlen{\ov{\tau}} \\
   n < \dlen{\dfield{T_d}{constructors}} \\\\
   \dlen{\ov{\upsilon_k}} = \dlen{\dfield{\dcons{T_d}{n}}{fields}} \\
   \forall k.\; \jforgetbc{}{\Delta}{\Gamma}{A}{\iota}{\upsilon_k}}
  {\jforgetbc{}{\Delta}{\Gamma}{A}{\iota}{\tcons{T}{n}{\ov{\tau}}{\ov{\upsilon_k}}}}

\inferrule*[lab=\rulename{Forget-Struct}]
  {\dlookup{T} = T_d \\
   \dlen{\dfield{T_d}{lifetimes}} = \dlen{\ov{\alpha_i}} \\
   \dlen{\dfield{T_d}{typeVars}} = \dlen{\ov{\tau_j}} \\\\
   \dlen{\dfield{T_d}{constructors}} = 1 \\
   \dconsexists{T_d}{0} = \pempty \\\\
   \sigma = \{\dat{T_d}{lifetimes}{i} \shortmapsto \alpha_i,\;
     \dat{T_d}{typeVars}{j} \shortmapsto \tau_j\} \\
   \forall k < \dlen{\dfield{\dcons{T_d}{0}}{fields}}.\;
     \jforgetbc{}{\Delta}{\Gamma}{A}{\iota}{\lsubst{\sigma}{\dconsfield{T_d}{0}{k}}}}
  {\jforgetbc{}{\Delta}{\Gamma}{A}{\iota}{\tadt{T}{\ov{\alpha_i}}{\ov{\tau_j}}}}

\inferrule*[lab=\rulename{Forget-Symbolic}]
  { }
  {\jforgetbc{}{\Delta}{\Gamma}{A}{\iota}{\tsymb{s}{\tlit}}}

\inferrule*[lab=\rulename{Forget-IfThenElse}]
  {\jforgetbc{}{\Delta}{\Gamma}{A}{\iota}{\tau_0} \\
   \jforgetbc{}{\Delta}{\Gamma}{A}{\iota}{\tau_1}}
  {\jforgetbc{}{\Delta}{\Gamma}{A}{\iota}{\tite{s}{\tau_0}{\tau_1}}}

\inferrule*[lab=\rulename{Forget-Variants}]
  {\dlookup{T} = T_d \\
   \dlen{\dfield{T_d}{typeVars}} = \dlen{\ov{\tau}} \\
   \dlen{V} = \dlen{\dfield{T_d}{constructors}} \\\\
   \forall n, \ov{\upsilon_k}.\; \vlookup{V}{n} = \psome{\ov{\upsilon_k}} \Rightarrow
     \dlen{\ov{\upsilon_k}} = \dlen{\dfield{\dcons{T_d}{n}}{fields}} \land
     \forall k.\; \jforgetbc{}{\Delta}{\Gamma}{A}{\iota}{\upsilon_k}}
  {\jforgetbc{}{\Delta}{\Gamma}{A}{\iota}{\tvariants{T}{\ov{\tau}}{\vlookup{V}{n}}}}
\end{mathparpagebreakable}

\myparagraph{Environment subtyping.} We lift regular subtyping to
environments:
\begin{align*}
\jsubenv{}{\Delta}{\Gamma}{\pempty}{\pempty} \;&::=\; \ktrue \\
\jsubenv{}{\Delta}{\Gamma}{(x \shortmapsto \tau) :: \Omega}{(x' \shortmapsto \tau') :: \Omega'} \;&::=\;
  x = x' \land \jmsubtype{}{\Delta}{\Gamma}{\emptyset}{\mregular}{\tau}{\tau'} \land
  \jsubenv{}{\Delta}{\Gamma}{\Omega}{\Omega'}
\end{align*}

\subsection{Copyability, Copy and Moveability}
\label{sec:appendix-copy-move}

The judgement $\pcopyable{}{\Delta}{\tau}$ states that values of type
$\tau$ can be copied; an ADT is copyable only if its declaration has a copy clause.
The judgement $\jcopy{}{\Delta}{\tau}{\tau'}$ computes the copied type $\tau'$ of $\tau$
(copying ignores shared loans).

\begin{mathparpagebreakable}
\inferrule*[lab=\rulename{Copyable-Lit}]
  { }
  {\pcopyable{}{\Delta}{\tlit}}

\inferrule*[lab=\rulename{Copyable-Var}]
  {\jtycopy{\Delta}{a}}
  {\pcopyable{}{\Delta}{a}}

\inferrule*[lab=\rulename{Copyable-SharedBorrow}]
  {\alpha \neq \emptyset}
  {\pcopyable{}{\Delta}{\tshrb{\alpha}{\tau}}}

\inferrule*[lab=\rulename{Copyable-SharedLoan}]
  {\pcopyable{}{\Delta}{\tau}}
  {\pcopyable{}{\Delta}{\tshrl{\alpha}{\tau}}}

\inferrule*[lab=\rulename{Copyable-Tuple}]
  {\forall i.\; \pcopyable{}{\Delta}{\tau_i}}
  {\pcopyable{}{\Delta}{(\ov{\tau_i})}}

\inferrule*[lab=\rulename{Copyable-Symbolic}]
  { }
  {\pcopyable{}{\Delta}{\tsymb{s}{\tlit}}}

\inferrule*[lab=\rulename{Copyable-IfThenElse}]
  {\pcopyable{}{\Delta}{\tau_0} \\
   \pcopyable{}{\Delta}{\tau_1}}
  {\pcopyable{}{\Delta}{\tite{s}{\tau_0}{\tau_1}}}

\inferrule*[lab=\rulename{Copyable-FnPtr}]
  { }
  {\pcopyable{}{\Delta}{\tfnptr{\ov{\alpha}}{\lftCstrs}{\ov{\tau_k}}{\tau}}}

\inferrule*[lab=\rulename{Copyable-Adt}]
  {\dlookup{T} = T_d \\
   \dfield{T_d}{copy} = \kw{Some}(C) \\
   \forall i.\; \alpha_i \neq \emptyset \\\\
   \dlen{\ov{\tau_j}} = \dlen{\dfield{T_d}{typeVars}} \\
   \forall j.\; C[j] \Rightarrow \pcopyable{}{\Delta}{\tau_j}}
  {\pcopyable{}{\Delta}{\tadt{T}{\ov{\alpha_i}}{\ov{\tau_j}}}}

\inferrule*[lab=\rulename{Copyable-Cons}]
  {\forall k.\; \pcopyable{}{\Delta}{\upsilon_k}}
  {\pcopyable{}{\Delta}{\tcons{T}{n}{\ov{\tau}}{\ov{\upsilon_k}}}}

\inferrule*[lab=\rulename{Copyable-Variants}]
  {\forall n, \ov{\upsilon_k}.\; \vlookup{V}{n} = \psome{\ov{\upsilon_k}} \Rightarrow
     \forall k.\; \pcopyable{}{\Delta}{\upsilon_k}}
  {\pcopyable{}{\Delta}{\tvariants{T}{\ov{\tau}}{\vlookup{V}{n}}}}
\end{mathparpagebreakable}

\begin{mathparpagebreakable}
\inferrule*[lab=\rulename{Copy-Lit}]
  { }
  {\jcopy{}{\Delta}{\tlit}{\tlit}}

\inferrule*[lab=\rulename{Copy-Var}]
  {\jtycopy{\Delta}{a}}
  {\jcopy{}{\Delta}{a}{a}}

\inferrule*[lab=\rulename{Copy-SharedBorrow}]
  {\alpha \neq \emptyset}
  {\jcopy{}{\Delta}{\tshrb{\alpha}{\tau}}{\tshrb{\alpha}{\tau}}}

\inferrule*[lab=\rulename{Copy-Tuple}]
  {\dlen{\ov{\tau_i}} = \dlen{\ov{\tau'_i}} \\
   \forall i.\; \jcopy{}{\Delta}{\tau_i}{\tau'_i}}
  {\jcopy{}{\Delta}{(\ov{\tau_i})}{(\ov{\tau'_i})}}

\inferrule*[lab=\rulename{Copy-SharedLoan}]
  {\jcopy{}{\Delta}{\tau}{\tau'}}
  {\jcopy{}{\Delta}{\tshrl{\alpha}{\tau}}{\tau'}}

\inferrule*[lab=\rulename{Copy-Symbolic}]
  { }
  {\jcopy{}{\Delta}{\tsymb{s}{\tlit}}{\tsymb{s}{\tlit}}}

\inferrule*[lab=\rulename{Copy-IfThenElse}]
  {\jcopy{}{\Delta}{\tau_0}{\tau'_0} \\
   \jcopy{}{\Delta}{\tau_1}{\tau'_1}}
  {\jcopy{}{\Delta}{\tite{s}{\tau_0}{\tau_1}}{\tite{s}{\tau'_0}{\tau'_1}}}

\inferrule*[lab=\rulename{Copy-FnPtr}]
  { }
  {\jcopy{}{\Delta}{\tfnptr{\ov{\alpha}}{\lftCstrs}{\ov{\tau_k}}{\tau}}{\tfnptr{\ov{\alpha}}{\lftCstrs}{\ov{\tau_k}}{\tau}}}

\inferrule*[lab=\rulename{Copy-Adt}]
  {\dlookup{T} = T_d \\
   \dfield{T_d}{copy} = \kw{Some}(C) \\
   \forall i.\; \alpha_i \neq \emptyset \\\\
   \dlen{\ov{\tau_j}} = \dlen{\dfield{T_d}{typeVars}} \\
   \forall j.\; C[j] \Rightarrow \pcopyable{}{\Delta}{\tau_j}}
  {\jcopy{}{\Delta}{\tadt{T}{\ov{\alpha_i}}{\ov{\tau_j}}}{\tadt{T}{\ov{\alpha_i}}{\ov{\tau_j}}}}

\inferrule*[lab=\rulename{Copy-Cons}]
  {\dlen{\ov{\upsilon_k}} = \dlen{\ov{\upsilon'_k}} \\
   \forall k.\; \jcopy{}{\Delta}{\upsilon_k}{\upsilon'_k}}
  {\jcopy{}{\Delta}{\tcons{T}{n}{\ov{\tau}}{\ov{\upsilon_k}}}{\tcons{T}{n}{\ov{\tau}}{\ov{\upsilon'_k}}}}

\inferrule*[lab=\rulename{Copy-Variants}]
  {\dlen{V} = \dlen{V'} \\
   \forall n.\; \vlookup{V}{n} = \pnone \Leftrightarrow \vlookup{V'}{n} = \pnone \\\\
   \forall n, \ov{\upsilon_k}, \ov{\upsilon'_k}.\;
     \vlookup{V}{n} = \psome{\ov{\upsilon_k}} \land \vlookup{V'}{n} = \psome{\ov{\upsilon'_k}} \Rightarrow
     \dlen{\ov{\upsilon_k}} = \dlen{\ov{\upsilon'_k}} \land
     \forall k.\; \jcopy{}{\Delta}{\upsilon_k}{\upsilon'_k}}
  {\jcopy{}{\Delta}{\tvariants{T}{\ov{\tau}}{\vlookup{V}{n}}}{\tvariants{T}{\ov{\tau}}{\vlookup{V'}{n}}}}
\end{mathparpagebreakable}

The judgement $\pmoveable{}{\Delta}{\tau}$ states that a value of type $\tau$
can be moved. An ADT can only be moved if it has a moveability clause.

\begin{mathparpagebreakable}
\inferrule*[lab=\rulename{Move-Lit}]
  { }
  {\pmoveable{}{\Delta}{\tlit}}

\inferrule*[lab=\rulename{Move-Var}]
  {\jtymove{\Delta}{a}}
  {\pmoveable{}{\Delta}{a}}

\inferrule*[lab=\rulename{Move-MutBorrow}]
  { }
  {\pmoveable{}{\Delta}{\tmutb{\alpha}{\tau_p}{\tau_c}}}

\inferrule*[lab=\rulename{Move-SharedBorrow}]
  { }
  {\pmoveable{}{\Delta}{\tshrb{\alpha}{\tau}}}

\inferrule*[lab=\rulename{Move-ReservedBorrow}]
  { }
  {\pmoveable{}{\Delta}{\tresb{\alpha}{\tau_p}{\beta}{\tau_f}}}

\inferrule*[lab=\rulename{Move-Box}]
  { }
  {\pmoveable{}{\Delta}{\tbox{\tau}}}

\inferrule*[lab=\rulename{Move-Bot}]
  { }
  {\pmoveable{}{\Delta}{\tbot{\tau}}}

\inferrule*[lab=\rulename{Move-FnPtr}]
  { }
  {\pmoveable{}{\Delta}{\tfnptr{\ov{\alpha}}{\lftCstrs}{\ov{\tau_k}}{\tau}}}

\inferrule*[lab=\rulename{Move-Tuple}]
  {\forall i.\; \pmoveable{}{\Delta}{\tau_i}}
  {\pmoveable{}{\Delta}{(\ov{\tau_i})}}

\inferrule*[lab=\rulename{Move-Adt}]
  {\dlookup{T} = T_d \\
   \dfield{T_d}{move} = \kw{Some}(C) \\\\
   \dlen{\ov{\tau_j}} = \dlen{\dfield{T_d}{typeVars}} \\
   \forall j.\; C[j] \Rightarrow \pmoveable{}{\Delta}{\tau_j}}
  {\pmoveable{}{\Delta}{\tadt{T}{\ov{\alpha}}{\ov{\tau_j}}}}

\inferrule*[lab=\rulename{Move-Cons}]
  {\forall k.\; \pmoveable{}{\Delta}{\upsilon_k}}
  {\pmoveable{}{\Delta}{\tcons{T}{n}{\ov{\tau}}{\ov{\upsilon_k}}}}

\inferrule*[lab=\rulename{Move-MutLoan}]
  {\pmoveable{}{\Delta}{\tau}}
  {\pmoveable{}{\Delta}{\tmutl{\emptyset}{\tau}}}

\inferrule*[lab=\rulename{Move-SharedLoan}]
  {\pmoveable{}{\Delta}{\tau}}
  {\pmoveable{}{\Delta}{\tshrl{\emptyset}{\tau}}}

\inferrule*[lab=\rulename{Move-ReservedLoan}]
  {\pmoveable{}{\Delta}{\tau_f}}
  {\pmoveable{}{\Delta}{\tresl{\emptyset}{\tau_p}{\tau_c}{\emptyset}{\tau_f}}}

\inferrule*[lab=\rulename{Move-Symbolic}]
  { }
  {\pmoveable{}{\Delta}{\tsymb{s}{\tlit}}}

\inferrule*[lab=\rulename{Move-IfThenElse}]
  {\pmoveable{}{\Delta}{\tau_0} \\
   \pmoveable{}{\Delta}{\tau_1}}
  {\pmoveable{}{\Delta}{\tite{s}{\tau_0}{\tau_1}}}

\inferrule*[lab=\rulename{Move-Variants}]
  {\forall n, \ov{\upsilon_k}.\; \vlookup{V}{n} = \psome{\ov{\upsilon_k}} \Rightarrow
     \forall k.\; \pmoveable{}{\Delta}{\upsilon_k}}
  {\pmoveable{}{\Delta}{\tvariants{T}{\ov{\tau}}{\vlookup{V}{n}}}}
\end{mathparpagebreakable}

\subsection{Paths}
\label{sec:appendix-paths}

A path $\pi = \tpath{i}{\Pi}$ designates a sub-type in the environment, where $i$
is the position of a variable in the environment, and $\Pi$ is a list of path
projections. Path projections use the projection $\ploan$ to dive into loans.

\begin{mathparpagebreakable}
\inferrule*[lab=\rulename{Read-Base}]
  {\Omega[i] = \tau \\
   \jreadty{\tau}{\Pi}{\tau'}}
  {\jread{\Omega}{\tpath{i}{\Pi}}{\tau'}}

\inferrule*[lab=\rulename{Read-Empty}]
  { }
  {\jreadty{\tau}{\pempty}{\tau}}

\inferrule*[lab=\rulename{Read-DerefBox}]
  {\jreadty{\tau}{\Pi}{\tau'}}
  {\jreadty{(\tbox{\tau})}{* :: \Pi}{\tau'}}

\inferrule*[lab=\rulename{Read-MutBorrow}]
  {\jreadty{\tau_c}{\Pi}{\tau'}}
  {\jreadty{(\tmutb{\alpha}{\tau_p}{\tau_c})}{* :: \Pi}{\tau'}}

\inferrule*[lab=\rulename{Read-SharedBorrow}]
  {\jreadty{\tau}{\Pi}{\tau'}}
  {\jreadty{(\tshrb{\alpha}{\tau})}{* :: \Pi}{\tau'}}

\inferrule*[lab=\rulename{Read-MutLoan}]
  {\jreadty{\tau}{\Pi}{\tau'}}
  {\jreadty{\tmutl{\alpha}{\tau}}{\ploan :: \Pi}{\tau'}}

\inferrule*[lab=\rulename{Read-SharedLoan}]
  {\jreadty{\tau}{\Pi}{\tau'}}
  {\jreadty{\tshrl{\alpha}{\tau}}{\ploan :: \Pi}{\tau'}}

\inferrule*[lab=\rulename{Read-ReservedLoan}]
  {\jreadty{\tau_c}{\Pi}{\tau}}
  {\jreadty{\tresl{\alpha}{\tau_p}{\tau_c}{\beta}{\tau_f}}{\ploan :: \Pi}{\tau}}

\inferrule*[lab=\rulename{Read-FieldTuple}]
  {f < \dlen{\ov{\tau_i}} \\
   \jreadty{\tau_f}{\Pi}{\tau'}}
  {\jreadty{(\ov{\tau_i})}{.f :: \Pi}{\tau'}}

\inferrule*[lab=\rulename{Read-FieldCons}]
  {f < \dlen{\ov{\upsilon_k}} \\
   \jreadty{\upsilon_f}{\Pi}{\tau'}}
  {\jreadty{\tcons{T}{n}{\ov{\tau}}{\ov{\upsilon_k}}}{.f :: \Pi}{\tau'}}
\end{mathparpagebreakable}

\begin{mathparpagebreakable}
\inferrule*[lab=\rulename{Write-Base}]
  {\Omega[i] = \tau \\
   \jwrite{\tau}{\Pi}{\tau_{\mathit{new}}}{\tau'}}
  {\jwrite{\Omega}{\tpath{i}{\Pi}}{\tau_{\mathit{new}}}{\Omega[i := \tau']}}

\inferrule*[lab=\rulename{Write-Empty}]
  { }
  {\jwrite{\tau}{\pempty}{\tau_{\mathit{new}}}{\tau_{\mathit{new}}}}

\inferrule*[lab=\rulename{Write-DerefBox}]
  {\jwrite{\tau}{\Pi}{\tau_{\mathit{new}}}{\tau'}}
  {\jwrite{(\tbox{\tau})}{* :: \Pi}{\tau_{\mathit{new}}}{\tbox{\tau'}}}

\inferrule*[lab=\rulename{Write-MutBorrow}]
  {\jwrite{\tau_c}{\Pi}{\tau_{\mathit{new}}}{\tau'_c}}
  {\jwrite{(\tmutb{\alpha}{\tau_p}{\tau_c})}{* :: \Pi}{\tau_{\mathit{new}}}{\tmutb{\alpha}{\tau_p}{\tau'_c}}}

\inferrule*[lab=\rulename{Write-SharedBorrow}]
  {\jwrite{\tau}{\Pi}{\tau_{\mathit{new}}}{\tau'}}
  {\jwrite{(\tshrb{\alpha}{\tau})}{* :: \Pi}{\tau_{\mathit{new}}}{\tshrb{\alpha}{\tau'}}}

\inferrule*[lab=\rulename{Write-MutLoan}]
  {\jwrite{\tau}{\Pi}{\tau_{\mathit{new}}}{\tau'}}
  {\jwrite{\tmutl{\alpha}{\tau}}{\ploan :: \Pi}{\tau_{\mathit{new}}}{\tmutl{\alpha}{\tau'}}}

\inferrule*[lab=\rulename{Write-SharedLoan}]
  {\jwrite{\tau}{\Pi}{\tau_{\mathit{new}}}{\tau'}}
  {\jwrite{\tshrl{\alpha}{\tau}}{\ploan :: \Pi}{\tau_{\mathit{new}}}{\tshrl{\alpha}{\tau'}}}

\inferrule*[lab=\rulename{Write-ReservedLoan}]
  {\jwrite{\tau_c}{\Pi}{\tau_{\mathit{new}}}{\tau'_c}}
  {\jwrite{\tresl{\alpha}{\tau_p}{\tau_c}{\beta}{\tau_f}}{\ploan :: \Pi}{\tau_{\mathit{new}}}{\tresl{\alpha}{\tau_p}{\tau'_c}{\beta}{\tau_f}}}

\inferrule*[lab=\rulename{Write-FieldTuple}]
  {f < \dlen{\ov{\tau_i}} \\
   \jwrite{\tau_f}{\Pi}{\tau_{\mathit{new}}}{\tau'}}
  {\jwrite{(\ov{\tau_i})}{.f :: \Pi}{\tau_{\mathit{new}}}{(\ov{\tau_i}[f := \tau'])}}

\inferrule*[lab=\rulename{Write-FieldCons}]
  {f < \dlen{\ov{\upsilon_k}} \\
   \jwrite{\upsilon_f}{\Pi}{\tau_{\mathit{new}}}{\upsilon'}}
  {\jwrite{\tcons{T}{n}{\ov{\tau}}{\ov{\upsilon_k}}}{.f :: \Pi}{\tau_{\mathit{new}}}{\tcons{T}{n}{\ov{\tau}}{(\ov{\upsilon_k}[f := \upsilon'])}}}
\end{mathparpagebreakable}

\subsection{Place Evaluation}
\label{sec:appendix-places}

The judgement $\jplaceg{\Gamma}{\Omega}{p}{k}{\tau}{\pi}$ states that the
place $p$ is accessible with capability $k$, that it evaluates to path $\pi$, and that
the type at this path is $\tau$.

\begin{mathparpagebreakable}
\inferrule*[lab=\rulename{Place-Base}]
  {\efindpos{\Omega}{x} = i \\
   \Omega[i] = \tau \\
   \jplacetyg{\Gamma}{\tau}{P}{k}{\tau'}{\Pi}}
  {\jplaceg{\Gamma}{\Omega}{(x, P)}{k}{\tau'}{\tpath{i}{\Pi}}}

\inferrule*[lab=\rulename{PlaceProj-Base}]
  { }
  {\jplacetyg{\Gamma}{\tau}{\pempty}{k}{\tau}{\pempty}}

\inferrule*[lab=\rulename{PlaceProj-Deref-Box}]
  {\jplacetyg{\Gamma}{\tau}{P}{k}{\tau'}{\Pi}}
  {\jplacetyg{\Gamma}{(\tbox{\tau})}{* :: P}{k}{\tau'}{* :: \Pi}}

\inferrule*[lab=\rulename{PlaceProj-Deref-Mut}]
  {\alpha \neq \emptyset \\
   \jplacetyg{\Gamma}{\tau_c}{P}{k}{\tau'}{\Pi} \\\\
   k \in \{\kmut, \kimmut, \knoshrderef\} \lor
     (\exists \beta.\; k = \kderef{\beta} \land \jlftle{\Gamma}{\beta}{\alpha})}
  {\jplacetyg{\Gamma}{(\tmutb{\alpha}{\tau_p}{\tau_c})}{* :: P}{k}{\tau'}{* :: \Pi}}

\inferrule*[lab=\rulename{PlaceProj-Deref-Shared}]
  {\alpha \neq \emptyset \\
   \jplacetyg{\Gamma}{\tau}{P}{k}{\tau'}{\Pi} \\\\
   k = \kimmut \lor
     (\exists \beta.\; k = \kderef{\beta} \land \jlftle{\Gamma}{\beta}{\alpha})}
  {\jplacetyg{\Gamma}{(\tshrb{\alpha}{\tau})}{* :: P}{k}{\tau'}{* :: \Pi}}

\inferrule*[lab=\rulename{PlaceProj-Enter-MutLoan}]
  {\alpha \notin \Gamma \\
   \jplacetyg{\Gamma}{\tau}{P}{k}{\tau'}{\Pi}}
  {\jplacetyg{\Gamma}{\tmutl{\alpha}{\tau}}{P}{k}{\tau'}{\ploan :: \Pi}}

\inferrule*[lab=\rulename{PlaceProj-Enter-SharedLoan}]
  {k \neq \kmut \\
   \jplacetyg{\Gamma}{\tau}{P}{k}{\tau'}{\Pi}}
  {\jplacetyg{\Gamma}{\tshrl{\alpha}{\tau}}{P}{k}{\tau'}{\ploan :: \Pi}}

\inferrule*[lab=\rulename{PlaceProj-Enter-ReservedLoan}]
  {\alpha \in \Gamma \\
   \jplacetyg{\Gamma}{\tau_c}{P}{k}{\tau}{\Pi} \\\\
   k \in \{\kmut, \kimmut, \knoshrderef\} \lor
     (\exists \gamma.\; k = \kderef{\gamma} \land \jlftle{\Gamma}{\gamma}{\alpha})}
  {\jplacetyg{\Gamma}{\tresl{\alpha}{\tau_p}{\tau_c}{\beta}{\tau_f}}{P}{k}{\tau}{\ploan :: \Pi}}

\inferrule*[lab=\rulename{PlaceProj-Field-Tuple}]
  {i < \dlen{\ov{\tau_i}} \\
   \jplacetyg{\Gamma}{\tau_i}{P}{k}{\tau'}{\Pi}}
  {\jplacetyg{\Gamma}{(\ov{\tau_i})}{.i :: P}{k}{\tau'}{.i :: \Pi}}

\inferrule*[lab=\rulename{PlaceProj-Field-Cons}]
  {f < \dlen{\ov{\upsilon_k}} \\
   \jplacetyg{\Gamma}{\upsilon_f}{P}{k}{\tau'}{\Pi}}
  {\jplacetyg{\Gamma}{\tcons{T}{n}{\ov{\tau}}{\ov{\upsilon_k}}}{\pconsfield{T}{n}{f} :: P}{k}{\tau'}{.f :: \Pi}}
\end{mathparpagebreakable}

\subsection{Operands and Rvalues}
\label{sec:appendix-rvalues}

\begin{mathparpagebreakable}
\inferrule*[lab=\rulename{Op-Move}]
  {\jplaceg{\Gamma}{\Omega}{p}{\kmut}{\tau}{\pi} \\
   \pmoveable{}{\Delta}{\tau} \\
   \jwrite{\Omega}{\pi}{\tbot{\tau}}{\Omega'}}
  {\jeval{}{\Delta}{\Gamma}{\Omega}{\emove{p}}{\tau}{\Omega'}}

\inferrule*[lab=\rulename{Op-Copy}]
  {\jplaceg{\Gamma}{\Omega}{p}{\kimmut}{\tau}{\pi} \\
   \jcopy{}{\Delta}{\tau}{\tau'}}
  {\jeval{}{\Delta}{\Gamma}{\Omega}{\ecopy{p}}{\tau'}{\Omega}}

\inferrule*[lab=\rulename{Op-Literal}]
  { }
  {\jeval{}{\Delta}{\Gamma}{\Omega}{\vlit}{\ttyof{\vlit}}{\Omega}}

\inferrule*[lab=\rulename{Op-Lit-Value}]
  { }
  {\jeval{}{\Delta}{\Gamma}{\Omega}{\vlit}{\vlit}{\Omega}}

\inferrule*[lab=\rulename{Op-Tuple}]
  {\forall i < n.\; \jeval{}{\Delta}{\Gamma}{\Omega_i}{op_i}{\tau_i}{\Omega_{i+1}}}
  {\jeval{}{\Delta}{\Gamma}{\Omega_0}{(op_0, \ldots, op_{n-1})}{(\tau_0, \ldots, \tau_{n-1})}{\Omega_n}}

\inferrule*[lab=\rulename{Op-Cons}]
  {\dlookup{T} = T_d \\
   n < \dlen{\dfield{T_d}{constructors}} \\
   \dlen{\dfield{T_d}{typeVars}} = \dlen{\ov{\tau_j}} \\
   \forall j.\; \pwellformed{\Delta}{\tau_j} \\\\
   m = \dlen{\dfield{\dcons{T_d}{n}}{fields}} \\
   \forall k < m.\; \jeval{}{\Delta}{\Gamma}{\Omega_k}{op_k}{\upsilon_k}{\Omega_{k+1}} \\\\
   \sigma = \{\dat{T_d}{lifetimes}{i} \shortmapsto \emptyset,\;
     \dat{T_d}{typeVars}{j} \shortmapsto \tau_j\} \\
   \forall k < m.\; \jcompat{}{\lsubst{\sigma}{\dconsfield{T_d}{n}{k}}}{\upsilon_k}}
  {\jeval{}{\Delta}{\Gamma}{\Omega_0}{\ocons{T}{n}{}{\ov{\tau_j}}{op_0, \ldots, op_{m-1}}}{\tcons{T}{n}{\ov{\tau_j}}{(\upsilon_0, \ldots, \upsilon_{m-1})}}{\Omega_m}}
\end{mathparpagebreakable}

\begin{mathparpagebreakable}
\inferrule*[lab=\rulename{Rv-MutBorrow}]
  {\jplaceg{\Gamma}{\Omega}{p}{\kmut}{\tau_c}{\pi} \\
   \jcompat{}{\tau_p}{\tau_c} \\
   \plfts{\tau_p} \subseteq \Gamma \\\\
   \beta \in \Gamma \\
   \jlftle{\Gamma}{\beta}{\alpha} \\
   \jwrite{\Omega}{\pi}{\tmutl{\alpha}{\tau_p}}{\Omega'}}
  {\jeval{}{\Delta}{\Gamma}{\Omega}{\embrw{p}}{\tmutb{\beta}{\tau_p}{\tau_c}}{\Omega'}}

\inferrule*[lab=\rulename{Rv-SharedBorrow-Fresh}]
  {\jplaceg{\Gamma}{\Omega}{p}{\knoshrderef}{\tau}{\pi} \\
   \beta \in \Gamma \\
   \jlftle{\Gamma}{\beta}{\alpha} \\\\
   \plfts{\tau} \subseteq \Gamma \\
   \jwrite{\Omega}{\pi}{\tshrl{\alpha}{\tau}}{\Omega'}}
  {\jeval{}{\Delta}{\Gamma}{\Omega}{\ebrw{p}}{\tshrb{\beta}{\tau}}{\Omega'}}

\inferrule*[lab=\rulename{Rv-SharedBorrow-Borrow}]
  {\jplaceg{\Gamma}{\Omega}{p}{\kimmut}{\tshrb{\alpha}{\tau_l}}{\pi} \\
   \beta \in \Gamma \\
   \jlftle{\Gamma}{\beta}{\alpha} \\\\
   \jplacetyg{\Gamma}{\tau_l}{P}{\kderef{\beta}}{\tau}{\Pi'} \\
   \plfts{\tau} \subseteq \Gamma}
  {\jeval{}{\Delta}{\Gamma}{\Omega}{\ebrw{(p \pconcat [*] \pconcat P)}}{\tshrb{\beta}{\tau}}{\Omega}}

\inferrule*[lab=\rulename{Rv-SharedBorrow-Loan}]
  {\jplaceg{\Gamma}{\Omega}{p}{\knoshrderef}{\tshrl{\alpha}{\tau_l}}{\pi} \\
   \beta \in \Gamma \\
   \jlftle{\Gamma}{\beta}{\alpha} \\\\
   \jplacetyg{\Gamma}{\tau_l}{P}{\kderef{\beta}}{\tau}{\Pi'} \\
   \plfts{\tau} \subseteq \Gamma}
  {\jeval{}{\Delta}{\Gamma}{\Omega}{\ebrw{(p \pconcat P)}}{\tshrb{\beta}{\tau}}{\Omega}}

\inferrule*[lab=\rulename{Rv-ReservedBorrow}]
  {\jplaceg{\Gamma}{\Omega}{p}{\kmut}{\tau_c}{\pi} \\
   \alpha \in \Gamma \\
   \jlftle{\Gamma}{\alpha}{\beta} \\
   \jcompat{}{\tau_p}{\tau_c} \\
   \jcompat{}{\tau_p}{\tau_f} \\\\
   \plfts{\tau_p} \subseteq \Gamma \\
   \plfts{\tau_f} \subseteq \Gamma \\
   \jwrite{\Omega}{\pi}{\tresl{\alpha}{\tau_p}{\tau_c}{\beta}{\tau_f}}{\Omega'}}
  {\jeval{}{\Delta}{\Gamma}{\Omega}{\tpbrw{p}}{\tresb{\alpha}{\tau_p}{\beta}{\tau_f}}{\Omega'}}

\inferrule*[lab=\rulename{Rv-FnPtr}]
  {\dlookup{f} = f_d \\
   \dlen{\ov{\alpha_i}} = \dlen{\dfield{f_d}{lifetimes}} \\
   \dlen{\ov{\tau_j}} = \dlen{\dfield{f_d}{typeVars}} \\\\
   \dlen{\ov{\beta}} = \dlen{\ov{\gamma}} \\
   \pfreshv{\ov{\beta}}{\plfts{\Gamma} \cup \plfts{\ov{\alpha_i}} \cup \plfts{\ov{\tau_j}}} \\\\
   \tau_{\mathit{fn}} = \tfnsig{f}{\ov{\beta}}{\ov{\alpha_i}[\ov{\beta}/\ov{\gamma}]}{\ov{\tau_j}}
     = \tfnptr{\ov{\beta}}{\lftCstrs}{\ov{\tau'_k}}{\tau'} \\\\
   \forall i.\; \alpha_i[\ov{\beta}/\ov{\gamma}] \in \Gamma \cup \{\ov{\beta}\} \\
   \Gamma' = \lextend{\Gamma}{\ov{\beta}}{\lftCstrs} \\
   \forall j.\; \jalllive{\Gamma}{\tau_j} \\
   \forall j.\; \pwellformed{\Delta}{\tau_j} \\\\
   \forall j.\; \dat{f_d}{move}{j} \Rightarrow \pmoveable{}{\Delta}{\tau_j} \\
   \forall j.\; \dat{f_d}{copy}{j} \Rightarrow \pcopyable{}{\Delta}{\tau_j} \\\\
   \forall j.\; \dat{f_d}{forget}{j} \Rightarrow \jforgetbc{}{\Delta}{\Gamma'}{\emptyset}{\kout}{\tau_j} \\
   \forall j.\; \psymbof{\tau_j} = \emptyset}
  {\jeval{}{\Delta}{\Gamma}{\Omega}{\efnptr{f}{\ov{\gamma}}{\ov{\alpha_i}}{\ov{\tau_j}}}{\tau_{\mathit{fn}}}{\Omega}}

\inferrule*[lab=\rulename{Rv-BoolNot}]
  {\jeval{}{\Delta}{\Gamma}{\Omega}{op}{\tbool}{\Omega'}}
  {\jeval{}{\Delta}{\Gamma}{\Omega}{!op}{\tbool}{\Omega'}}

\inferrule*[lab=\rulename{Rv-BinOp-Arith}]
  {\jeval{}{\Delta}{\Gamma}{\Omega}{op_1}{\tint}{\Omega_1} \\
   \jeval{}{\Delta}{\Gamma}{\Omega_1}{op_2}{\tint}{\Omega_2}}
  {\jeval{}{\Delta}{\Gamma}{\Omega}{op_1 \oarith op_2}{\tint}{\Omega_2}}

\inferrule*[lab=\rulename{Rv-BinOp-Cmp}]
  {\jeval{}{\Delta}{\Gamma}{\Omega}{op_1}{\tint}{\Omega_1} \\
   \jeval{}{\Delta}{\Gamma}{\Omega_1}{op_2}{\tint}{\Omega_2}}
  {\jeval{}{\Delta}{\Gamma}{\Omega}{op_1 \ocmp op_2}{\tbool}{\Omega_2}}

\inferrule*[lab=\rulename{Rv-BinOp-BoolCmp}]
  {\jeval{}{\Delta}{\Gamma}{\Omega}{op_1}{\tbool}{\Omega_1} \\
   \jeval{}{\Delta}{\Gamma}{\Omega_1}{op_2}{\tbool}{\Omega_2}}
  {\jeval{}{\Delta}{\Gamma}{\Omega}{op_1 \ocmp op_2}{\tbool}{\Omega_2}}

\inferrule*[lab=\rulename{Rv-IntNot}]
  {\jeval{}{\Delta}{\Gamma}{\Omega}{op}{\tint}{\Omega'}}
  {\jeval{}{\Delta}{\Gamma}{\Omega}{!op}{\tint}{\Omega'}}

\inferrule*[lab=\rulename{Rv-IntNeg}]
  {\jeval{}{\Delta}{\Gamma}{\Omega}{op}{\tint}{\Omega'} \\
   \psigned{\tint}}
  {\jeval{}{\Delta}{\Gamma}{\Omega}{-op}{\tint}{\Omega'}}

\inferrule*[lab=\rulename{Rv-BinOp-Bit}]
  {\jeval{}{\Delta}{\Gamma}{\Omega}{op_1}{\tint}{\Omega_1} \\
   \jeval{}{\Delta}{\Gamma}{\Omega_1}{op_2}{\tint}{\Omega_2}}
  {\jeval{}{\Delta}{\Gamma}{\Omega}{op_1 \obit op_2}{\tint}{\Omega_2}}

\inferrule*[lab=\rulename{Rv-BinOp-BoolBit}]
  {\jeval{}{\Delta}{\Gamma}{\Omega}{op_1}{\tbool}{\Omega_1} \\
   \jeval{}{\Delta}{\Gamma}{\Omega_1}{op_2}{\tbool}{\Omega_2}}
  {\jeval{}{\Delta}{\Gamma}{\Omega}{op_1 \obit op_2}{\tbool}{\Omega_2}}

\inferrule*[lab=\rulename{Rv-BinOp-Shift}]
  {\jeval{}{\Delta}{\Gamma}{\Omega}{op_1}{\tint}{\Omega_1} \\
   \jeval{}{\Delta}{\Gamma}{\Omega_1}{op_2}{\tint'}{\Omega_2}}
  {\jeval{}{\Delta}{\Gamma}{\Omega}{op_1 \oshift op_2}{\tint}{\Omega_2}}

\inferrule*[lab=\rulename{Rv-IntCast}]
  {\jeval{}{\Delta}{\Gamma}{\Omega}{op}{\tint'}{\Omega'}}
  {\jeval{}{\Delta}{\Gamma}{\Omega}{\ecast{op}{\tint}}{\tint}{\Omega'}}

\inferrule*[lab=\rulename{Rv-BoolCast}]
  {\jeval{}{\Delta}{\Gamma}{\Omega}{op}{\tbool}{\Omega'}}
  {\jeval{}{\Delta}{\Gamma}{\Omega}{\ecast{op}{\tint}}{\tint}{\Omega'}}

\inferrule*[lab=\rulename{Rv-New}]
  {\jeval{}{\Delta}{\Gamma}{\Omega}{op}{\tau}{\Omega'}}
  {\jeval{}{\Delta}{\Gamma}{\Omega}{\enew{op}}{\tbox{\tau}}{\Omega'}}
\end{mathparpagebreakable}

\subsection{Reorganizations}
\label{sec:appendix-reorg}

\myparagraph{Endability.} The judgement $\pendable{}{\Delta}{\Gamma}{\tau}$
states the conditions under which we can end a set of lifetimes, where for $\Gamma$
we use the lifetime context \emph{after} the lifetimes have been killed.

\begin{mathparpagebreakable}
\inferrule*[lab=\rulename{Endable-Lit}]
  { }
  {\pendable{}{\Delta}{\Gamma}{\tlit}}

\inferrule*[lab=\rulename{Endable-Var}]
  { }
  {\pendable{}{\Delta}{\Gamma}{a}}

\inferrule*[lab=\rulename{Endable-Tuple}]
  {\forall i.\; \pendable{}{\Delta}{\Gamma}{\tau_i}}
  {\pendable{}{\Delta}{\Gamma}{(\ov{\tau_i})}}

\inferrule*[lab=\rulename{Endable-MutBorrow-Dead}]
  {\alpha \notin \Gamma \\
   \jforgetbc{}{\Delta}{\Gamma}{\emptyset}{\kout}{\tmutb{\alpha}{\tau_p}{\tau_c}}}
  {\pendable{}{\Delta}{\Gamma}{\tmutb{\alpha}{\tau_p}{\tau_c}}}

\inferrule*[lab=\rulename{Endable-MutBorrow-Live}]
  {\alpha \in \Gamma \\
   \pendable{}{\Delta}{\Gamma}{\tau_c}}
  {\pendable{}{\Delta}{\Gamma}{\tmutb{\alpha}{\tau_p}{\tau_c}}}

\inferrule*[lab=\rulename{Endable-SharedBorrow}]
  { }
  {\pendable{}{\Delta}{\Gamma}{\tshrb{\alpha}{\tau}}}

\inferrule*[lab=\rulename{Endable-ReservedBorrow}]
  {\pendable{}{\Delta}{\Gamma}{\tau_p} \\
   \beta \notin \Gamma \Rightarrow \jmsubtype{}{\Delta}{\Gamma}{\emptyset}{\mregular}{\tau_p}{\tau_f}}
  {\pendable{}{\Delta}{\Gamma}{\tresb{\alpha}{\tau_p}{\beta}{\tau_f}}}

\inferrule*[lab=\rulename{Endable-MutLoan}]
  {\pendable{}{\Delta}{\Gamma}{\tau}}
  {\pendable{}{\Delta}{\Gamma}{\tmutl{\alpha}{\tau}}}

\inferrule*[lab=\rulename{Endable-SharedLoan}]
  {\pendable{}{\Delta}{\Gamma}{\tau}}
  {\pendable{}{\Delta}{\Gamma}{\tshrl{\alpha}{\tau}}}

\inferrule*[lab=\rulename{Endable-ReservedLoan}]
  {\pendable{}{\Delta}{\Gamma}{\tau_c} \\
   \pendable{}{\Delta}{\Gamma}{\tau_f} \\\\
   \alpha \notin \Gamma \Rightarrow
     \jmsubtype{}{\Delta}{\Gamma}{\emptyset}{\mregular}{\tmutb{\alpha}{\tau_p}{\tau_c}}{\tbot{\tmutb{\alpha}{\tau_p}{\tau_c}}}}
  {\pendable{}{\Delta}{\Gamma}{\tresl{\alpha}{\tau_p}{\tau_c}{\beta}{\tau_f}}}

\inferrule*[lab=\rulename{Endable-Box}]
  {\pendable{}{\Delta}{\Gamma}{\tau}}
  {\pendable{}{\Delta}{\Gamma}{\tbox{\tau}}}

\inferrule*[lab=\rulename{Endable-Bot}]
  { }
  {\pendable{}{\Delta}{\Gamma}{\tbot{\tau}}}

\inferrule*[lab=\rulename{Endable-FnPtr}]
  { }
  {\pendable{}{\Delta}{\Gamma}{\tfnptr{\ov{\alpha}}{\lftCstrs}{\ov{\tau_k}}{\tau}}}

\inferrule*[lab=\rulename{Endable-Adt}]
  {\dlookup{T} = T_d \\\\
   \kw{if}\; (\exists i.\; \alpha_i \notin \Gamma)\;
   \kw{then}\; \jforgetbc{}{\Delta}{\Gamma}{\emptyset}{\kout}{\tadt{T}{\ov{\alpha_i}}{\ov{\tau_j}}}\;
   \kw{else}\; \forall j.\; \dat{T_d}{forget}{j} \Rightarrow \pendable{}{\Delta}{\Gamma}{\tau_j}}
  {\pendable{}{\Delta}{\Gamma}{\tadt{T}{\ov{\alpha_i}}{\ov{\tau_j}}}}

\inferrule*[lab=\rulename{Endable-Cons}]
  {\forall k.\; \pendable{}{\Delta}{\Gamma}{\upsilon_k}}
  {\pendable{}{\Delta}{\Gamma}{\tcons{T}{n}{\ov{\tau}}{\ov{\upsilon_k}}}}

\inferrule*[lab=\rulename{Endable-Symbolic}]
  { }
  {\pendable{}{\Delta}{\Gamma}{\tsymb{s}{\tlit}}}

\inferrule*[lab=\rulename{Endable-IfThenElse}]
  {\pendable{}{\Delta}{\Gamma}{\tau_0} \\
   \pendable{}{\Delta}{\Gamma}{\tau_1}}
  {\pendable{}{\Delta}{\Gamma}{\tite{s}{\tau_0}{\tau_1}}}

\inferrule*[lab=\rulename{Endable-Variants}]
  {\forall n, \ov{\upsilon_k}.\; \vlookup{V}{n} = \psome{\ov{\upsilon_k}} \Rightarrow
     \forall k.\; \pendable{}{\Delta}{\Gamma}{\upsilon_k}}
  {\pendable{}{\Delta}{\Gamma}{\tvariants{T}{\ov{\tau}}{\vlookup{V}{n}}}}
\end{mathparpagebreakable}

\myparagraph{Folding and borrow/loan-free paths.}
To fold ADT constructors that capture existentially quantified lifetimes, we use
the folding judgement $\jfold{}{\Delta}{\Gamma}{\ov{\gamma_l}}{\tau}{\tau'}$,
which folds a constructor application into an ADT $\tau'$ while binding its
existential lifetimes to $\ov{\gamma_l}$:

\begin{mathparpagebreakable}
\inferrule*[lab=\rulename{Fold-Cons}]
  {\dlookup{T} = T_d \\
   n < \dlen{\dfield{T_d}{constructors}} \\
   \dlen{\ov{\alpha'_i}} = \dlen{\dfield{T_d}{lifetimes}} \\\\
   \dlen{\ov{\tau_j}} = \dlen{\ov{\tau'_j}} \\
   \forall j.\; \jcompat{}{\tau_j}{\tau'_j} \\
   \dlen{\ov{\gamma_l}} = \dlen{\dconsexists{T_d}{n}} \\
   \nodup{\ov{\gamma_l}} \\\\
   \sigma = \{\dat{T_d}{lifetimes}{i} \shortmapsto \alpha'_i,\;
     \dat{T_d}{typeVars}{j} \shortmapsto \tau'_j,\;
     \dconsexistsat{T_d}{n}{l} \shortmapsto \gamma_l\} \\\\
   \dlen{\ov{\upsilon_k}} = \dlen{\dfield{\dcons{T_d}{n}}{fields}} \\
   \forall k.\; \jmsubtype{}{\Delta}{\Gamma}{\emptyset}{\mregular}{\upsilon_k}{\lsubst{\sigma}{\dconsfield{T_d}{n}{k}}}}
  {\jfold{}{\Delta}{\Gamma}{\ov{\gamma_l}}{\tcons{T}{n}{\ov{\tau_j}}{\ov{\upsilon_k}}}{\tadt{T}{\ov{\alpha'_i}}{\ov{\tau'_j}}}}
\end{mathparpagebreakable}

The predicate $\pnoborrowloanpath{\tau}{\Pi}$ states that the path projection
$\Pi$ traverses only box dereferences and field projections (it does not dereference borrows
nor traverses loans):
\[
\begin{array}{@{}l@{\;::=\;}l@{}}
\pnoborrowloanpath{\tau}{\pempty} & \ktrue \\
\pnoborrowloanpath{\tbox{\tau}}{* :: \Pi} & \pnoborrowloanpath{\tau}{\Pi} \\
\pnoborrowloanpath{(\ov{\tau_i})}{.i :: \Pi} & \pnoborrowloanpath{\tau_i}{\Pi} \\
\pnoborrowloanpath{\tcons{T}{n}{\ov{\tau}}{\ov{\upsilon_f}}}{.f :: \Pi} & \pnoborrowloanpath{\upsilon_f}{\Pi} \\
\pnoborrowloanpath{\tau}{\Pi} & \kfalse \quad \text{otherwise.}
\end{array}
\]

\myparagraph{Reorganization rules.}

\begin{mathparpagebreakable}
\inferrule*[lab=\rulename{Reorg-Refl}]
  { }
  {\jreorg{}{\Delta}{\Gamma}{\Omega}{\Gamma}{\Omega}}

\inferrule*[lab=\rulename{Reorg-Trans}]
  {\jreorg{}{\Delta}{\Gamma}{\Omega}{\Gamma_1}{\Omega_1} \\
   \jreorg{}{\Delta}{\Gamma_1}{\Omega_1}{\Gamma'}{\Omega'}}
  {\jreorg{}{\Delta}{\Gamma}{\Omega}{\Gamma'}{\Omega'}}

\inferrule*[lab=\rulename{Reorg-EndLifetimes}]
  {\Gamma' = \lkill{\Gamma}{A} \\
   \forall \alpha.\; \Gamma \vdash \lfrozen{\alpha} \Rightarrow \alpha \in \Gamma' \\
   \pendable{}{\Delta}{\Gamma'}{\Omega} \\\\
   \Omega' = \kw{subst}(\{\alpha \shortmapsto \emptyset \mid \alpha \in \lclosure{\Gamma}{A}\}, \Omega)}
  {\jreorg{}{\Delta}{\Gamma}{\Omega}{\Gamma'}{\Omega'}}

\inferrule*[lab=\rulename{Reorg-Equiv}]
  {\jlftctxle{\Gamma}{\Gamma'} \\
   \jlftctxle{\Gamma'}{\Gamma}}
  {\jreorg{}{\Delta}{\Gamma}{\Omega}{\Gamma'}{\Omega}}

\inferrule*[lab=\rulename{Reorg-FreshLifetime}]
  {\alpha \neq \emptyset \\
   \alpha \notin \Gamma}
  {\jreorg{}{\Delta}{\Gamma}{\Omega}{\Gamma \cup \{\alpha\}}{\Omega}}

\inferrule*[lab=\rulename{Reorg-AddConstraint}]
  {\alpha \in \Gamma \\
   \beta \in \Gamma}
  {\jreorg{}{\Delta}{\Gamma}{\Omega}{\Gamma \cup \{\lconstr{\alpha}{\beta}\}}{\Omega}}

\inferrule*[lab=\rulename{Reorg-CollapseLifetimes}]
  {\alpha, \beta \in \Gamma \\
   \lsubst{\sigma}{\beta} = \alpha \\
   \Gamma \vdash \alpha = \beta \\\\
   \beta \notin \Gamma.\kw{frozen} \\
   \forall \beta' \neq \beta.\; \lsubst{\sigma}{\beta'} = \beta'}
  {\jreorg{}{\Delta}{\Gamma}{\Omega}{\lsubst{\sigma}{\Gamma}}{\lsubst{\sigma}{\Omega}}}

\inferrule*[lab=\rulename{Reorg-EliminateLifetime}]
  {\alpha \notin \Gamma.\kw{frozen} \\
   \alpha \notin \plfts{\Omega} \\
   \Gamma' = \lremove{\Gamma}{\alpha} \\\\
   \forall \beta\, \gamma.\; \beta \neq \alpha \Rightarrow \gamma \neq \alpha \Rightarrow
     \jlftle{\Gamma}{\beta}{\gamma} \Rightarrow \jlftle{\Gamma'}{\beta}{\gamma}}
  {\jreorg{}{\Delta}{\Gamma}{\Omega}{\Gamma'}{\Omega}}

\inferrule*[lab=\rulename{Reorg-SubstLifetimes}]
  {\sigma\; \text{injective} \\
   \lsubst{\sigma}{\emptyset} = \emptyset \\
   \forall \alpha.\; \Gamma \vdash \lfrozen{\alpha} \Rightarrow \lsubst{\sigma}{\alpha} = \alpha \\\\
   \lsubst{\sigma}{\Gamma} = \Gamma' \\
   \lsubst{\sigma}{\Omega} = \Omega'}
  {\jreorg{}{\Delta}{\Gamma}{\Omega}{\Gamma'}{\Omega'}}

\inferrule*[lab=\rulename{Reorg-Subtype}]
  {\Omega[x] = \tau \\
   \jmsubtype{}{\Delta}{\Gamma}{\emptyset}{\mregular}{\tau}{\tau'} \\\\
   \plfts{\tau'} \subseteq \Gamma \\
   \Omega' = \Omega[x := \tau']}
  {\jreorg{}{\Delta}{\Gamma}{\Omega}{\Gamma}{\Omega'}}

\inferrule*[lab=\rulename{Reorg-Fold}]
  {\jplaceg{\Gamma}{\Omega}{p}{\kmut}{\tau}{\pi} \\
   \jfold{}{\Delta}{\Gamma}{\ov{\gamma_l}}{\tau}{\tau'} \\\\
   \{\ov{\gamma_l}\} \subseteq \dfield{\Gamma}{live} \\
   \{\ov{\gamma_l}\} \cap \dfield{\Gamma}{frozen} = \emptyset \\\\
   \forall (\lconstr{\alpha}{\beta}) \in \dfield{\Gamma}{constraints}.\;
     \alpha \neq \beta \Rightarrow \alpha \notin \{\ov{\gamma_l}\} \land \beta \notin \{\ov{\gamma_l}\} \\\\
   \ov{\gamma_l} \neq \pempty \Rightarrow \pendable{}{\Delta}{\Gamma}{\Omega} \\\\
   \jwrite{\Omega}{\pi}{\tau'}{\Omega'} \\
   \Gamma' = \lkill{\Gamma}{\{\ov{\gamma_l}\}} \\
   \plfts{\Omega'} \subseteq \Gamma'}
  {\jreorg{}{\Delta}{\Gamma}{\Omega}{\Gamma'}{\Omega'}}

\inferrule*[lab=\rulename{Reorg-Unfold}]
  {\jplaceg{\Gamma}{\Omega}{p}{\kmut}{\tadt{T}{\ov{\alpha}}{\ov{\tau}}}{\pi} \\
   \dlookup{T} = T_d \\
   \dlen{\dfield{T_d}{constructors}} = 1 \\\\
   \dlen{\ov{\gamma}} = \dlen{\dconsexists{T_d}{0}} \\
   \pfreshv{\ov{\gamma}}{\plfts{\Gamma}} \\
   \Gamma' = \lextend{\Gamma}{\ov{\gamma}}{\emptyset} \\\\
   \jwrite{\Omega}{\pi}{\tcons{T}{0}{\ov{\tau}}{(\dfieldtypes{T_d}{0}{\ov{\alpha}}{\ov{\tau}}{\ov{\gamma}})}}{\Omega'}}
  {\jreorg{}{\Delta}{\Gamma}{\Omega}{\Gamma'}{\Omega'}}

\inferrule*[lab=\rulename{Reorg-Forget-MutBorrow}]
  {\jplaceg{\Gamma}{\Omega}{p}{\kmut}{\tmutb{\beta}{\tau_p}{\tau_c}}{\pi} \\
   \beta \neq \emptyset \\
   \dlen{\ov{\Pi_k}} = \dlen{\ov{\ov{\gamma}_k}} = n \\
   \tau_0 = \tau_c \\
   H = \{\ov{\gamma}_0 \pconcat \cdots \pconcat \ov{\gamma}_{n-1}\} \\\\
   \forall k < n.\; \pnoborrowloanpath{\tau_k}{\Pi_k} \land
     \jreadty{\tau_k}{\Pi_k}{\upsilon_k} \\\\
   \forall k < n.\;
     \jfold{}{\Delta}{\lkill{\Gamma}{\beta}}{\ov{\gamma}_k}{\upsilon_k}{\upsilon'_k} \land
     \jwrite{\tau_k}{\Pi_k}{\upsilon'_k}{\tau_{k+1}} \\\\
   \nodup{\ov{\gamma}_0 \pconcat \cdots \pconcat \ov{\gamma}_{n-1}} \\
   H \subseteq \dfield{\Gamma}{live} \\
   H \cap \dfield{\Gamma}{frozen} = \emptyset \\
   \beta \notin H \\\\
   \forall (\lconstr{\alpha}{\alpha'}) \in \dfield{\Gamma}{constraints}.\;
     \alpha \neq \alpha' \Rightarrow \alpha \notin H \land \alpha' \notin H \\\\
   H \cap (\plfts{\tau_n} \cup \plfts{\tau_p}) = \emptyset \\
   H \neq \emptyset \Rightarrow \pendable{}{\Delta}{\Gamma}{\Omega} \\\\
   \jmsubtype{}{\Delta}{\lkill{\Gamma}{\beta}}{\emptyset}{\mregular}{\tau_n}{\tau_p} \\
   \jforgetbc{}{\Delta}{\Gamma \cup \{\lconstr{\beta}{\gamma} \mid \gamma \in H\}}{\emptyset}{\kin}{\tau_c} \\\\
   \jwrite{\Omega}{\pi}{\tbot{\tmutb{\beta}{\tau_p}{\tau_c}}}{\Omega'} \\
   \Gamma' = \lkill{\Gamma}{H} \\
   \plfts{\Omega'} \subseteq \Gamma'}
  {\jreorg{}{\Delta}{\Gamma}{\Omega}{\Gamma'}{\Omega'}}

\inferrule*[lab=\rulename{Reorg-FreshSymbolic}]
  {s \notin \psymbof{\Omega} \\
   \jplaceg{\Gamma}{\Omega}{p}{\kmut}{\tlit}{\pi} \\
   \jwrite{\Omega}{\pi}{\tsymb{s}{\tlit}}{\Omega'}}
  {\jreorg{}{\Delta}{\Gamma}{\Omega}{\Gamma}{\Omega'}}

\inferrule*[lab=\rulename{Reorg-AddIfThenElse-True}]
  {\jplaceg{\Gamma}{\Omega}{p}{\kimmut}{\tsymb{s}{\ktrue}}{\pi} \\
   \jplaceg{\Gamma}{\Omega}{p'}{\kmut}{\tau}{\pi'} \\\\
   \jcompat{}{\tau}{\tau'} \\
   \plfts{\tau'} \subseteq \Gamma \\
   \pwellformed{\Delta}{\tau'} \\
   \jwrite{\Omega}{\pi'}{\tite{s}{\tau}{\tau'}}{\Omega'}}
  {\jreorg{}{\Delta}{\Gamma}{\Omega}{\Gamma}{\Omega'}}

\inferrule*[lab=\rulename{Reorg-AddIfThenElse-False}]
  {\jplaceg{\Gamma}{\Omega}{p}{\kimmut}{\tsymb{s}{\kfalse}}{\pi} \\
   \jplaceg{\Gamma}{\Omega}{p'}{\kmut}{\tau}{\pi'} \\\\
   \jcompat{}{\tau}{\tau'} \\
   \plfts{\tau'} \subseteq \Gamma \\
   \pwellformed{\Delta}{\tau'} \\
   \jwrite{\Omega}{\pi'}{\tite{s}{\tau'}{\tau}}{\Omega'}}
  {\jreorg{}{\Delta}{\Gamma}{\Omega}{\Gamma}{\Omega'}}
\end{mathparpagebreakable}

\subsection{Statements and Blocks}
\label{sec:appendix-statements}

Because statements and blocks may branch, they evaluate to a \emph{set} of
outcomes $\kOut$: the judgements $\jevalstmt{}{\Delta}{\Gamma}{\Omega}{s}{\kOut}$ and
$\jevalblock{}{\Delta}{\Gamma}{\Omega}{\sblock}{\kOut}$ state that evaluating the
statement $s$ (resp.\ the block $\sblock$) may give back control in the ways described
by $\kOut$.

\ruleref{Eval-Loop} is checked against a fixed point $(\Gamma_f, \Omega_f)$, and every
evaluation of the body must end with an explicit $\kw{break}$, $\kw{continue}$,
$\ereturn$ or $\eabort$. It relies on the following auxiliary definition, that
describes how control flow tokens are propagated outside the loop (note that
$\olift{\cdot}$ is undefined on $\runit$ and $\econtinue{0}$):
\begin{align*}
\olift{\ostate{\ereturn}{\Gamma}{\Omega}} \;&::=\; \ostate{\ereturn}{\Gamma}{\Omega} &
\olift{\ostate{\ebreak{0}}{\Gamma}{\Omega}} \;&::=\; \ostate{\runit}{\Gamma}{\Omega} \\
\olift{\ostate{\ebreak{(n + 1)}}{\Gamma}{\Omega}} \;&::=\; \ostate{\ebreak{n}}{\Gamma}{\Omega} &
\olift{\ostate{\econtinue{(n + 1)}}{\Gamma}{\Omega}} \;&::=\; \ostate{\econtinue{n}}{\Gamma}{\Omega}
\end{align*}
$\pislit{\tau}$ states that $\tau$ is a literal type, and
$\pexpand{s}{b}{\tau}$ simplifies the conditional types over the symbolic value
$s$, knowing that $s$ evaluates to the boolean $b$: it replaces every
$\tite{s}{\tau_0}{\tau_1}$ by $\pexpand{s}{b}{\tau_0}$ if $b = \ktrue$ and by
$\pexpand{s}{b}{\tau_1}$ otherwise, recursively diving into types.

Finally, \ruleref{Eval-Match-Adt} forbids unfolding a constructor with existential
lifetimes through a shared borrow or shared loan, by means of the predicate
$\pnoshared{\Omega}{\pi}$:
\[
\begin{array}{@{}l@{\;::=\;}l@{}}
\pnoshared{\Omega}{\tpath{i}{\Pi}} & \pnoshared{\Omega[i]}{\Pi} \\
\pnoshared{\tau}{\pempty} & \ktrue \\
\pnoshared{\tbox{\tau}}{* :: \Pi} & \pnoshared{\tau}{\Pi} \\
\pnoshared{\tmutl{\alpha}{\tau}}{\ploan :: \Pi} & \pnoshared{\tau}{\Pi} \\
\pnoshared{\tmutb{\alpha}{\tau_p}{\tau_c}}{* :: \Pi} & \pnoshared{\tau_c}{\Pi} \\
\pnoshared{\tresl{\alpha}{\tau_p}{\tau_c}{\beta}{\tau_f}}{\ploan :: \Pi} & \pnoshared{\tau_c}{\Pi} \\
\pnoshared{\tshrb{\alpha}{\tau}}{* :: \Pi} & \kfalse \\
\pnoshared{\tshrl{\alpha}{\tau}}{\ploan :: \Pi} & \kfalse \\
\pnoshared{(\ov{\tau_i})}{.i :: \Pi} & \pnoshared{\tau_i}{\Pi} \\
\pnoshared{\tcons{T}{n}{\ov{\tau}}{\ov{\upsilon_f}}}{.f :: \Pi} & \pnoshared{\upsilon_f}{\Pi}
\end{array}
\]

\begin{mathparpagebreakable}
\inferrule*[lab=\rulename{Eval-Abort}]
  { }
  {\jevalstmt{}{\Delta}{\Gamma}{\Omega}{\eabort}{\emptyset}}

\inferrule*[lab=\rulename{Eval-Nop}]
  { }
  {\jevalstmt{}{\Delta}{\Gamma}{\Omega}{\enop}{\{\ostate{\runit}{\Gamma}{\Omega}\}}}

\inferrule*[lab=\rulename{Eval-Return}]
  { }
  {\jevalstmt{}{\Delta}{\Gamma}{\Omega}{\ereturn}{\{\ostate{\ereturn}{\Gamma}{\Omega}\}}}

\inferrule*[lab=\rulename{Eval-Break}]
  { }
  {\jevalstmt{}{\Delta}{\Gamma}{\Omega}{\ebreak{n}}{\{\ostate{\ebreak{n}}{\Gamma}{\Omega}\}}}

\inferrule*[lab=\rulename{Eval-Continue}]
  { }
  {\jevalstmt{}{\Delta}{\Gamma}{\Omega}{\econtinue{n}}{\{\ostate{\econtinue{n}}{\Gamma}{\Omega}\}}}

\inferrule*[lab=\rulename{Eval-Assign}]
  {\jeval{}{\Delta}{\Gamma}{\Omega}{\mathit{rv}}{\tau_{\mathit{rv}}}{\Omega_1} \\
   \jplaceg{\Gamma}{\Omega_1}{p}{\kmut}{\tau_{\mathit{dest}}}{\pi_{\mathit{dest}}} \\\\
   \jforgetbc{}{\Delta}{\Gamma}{\emptyset}{\kout}{\tau_{\mathit{dest}}} \\
   \jcompat{}{\tau_{\mathit{rv}}}{\tau_{\mathit{dest}}} \\
   \jwrite{\Omega_1}{\pi_{\mathit{dest}}}{\tau_{\mathit{rv}}}{\Omega_2}}
  {\jevalstmt{}{\Delta}{\Gamma}{\Omega}{\eassign{p}{\mathit{rv}}}{\{\ostate{\runit}{\Gamma}{\Omega_2}\}}}

\inferrule*[lab=\rulename{Eval-Free}]
  {\jplaceg{\Gamma}{\Omega}{p}{\kmut}{\tbox{\tau}}{\pi} \\
   \jforgetbc{}{\Delta}{\Gamma}{\emptyset}{\kout}{\tau} \\\\
   \jcompat{}{\tau_b}{\tbox{\tau}} \\
   \jwrite{\Omega}{\pi}{\tbot{\tau_b}}{\Omega'}}
  {\jevalstmt{}{\Delta}{\Gamma}{\Omega}{\efree{p}}{\{\ostate{\runit}{\Gamma}{\Omega'}\}}}

\inferrule*[lab=\rulename{Eval-Switch}]
  {\jplaceg{\Gamma}{\Omega}{p}{\kimmut}{\tlit}{\pi} \\
   \pislit{\tlit} \\\\
   (\text{no fallback}) \Rightarrow \forall \vlit : \tlit.\; \exists i.\; \vlit = \vlit_i \\\\
   \forall i.\; \jevalblock{}{\Delta}{\Gamma}{\Omega}{\sblock_i}{\kOut_i} \land \kOut_i \subseteq \kOut \\\\
   (\text{fallback } \sblock_d) \Rightarrow
     \jevalblock{}{\Delta}{\Gamma}{\Omega}{\sblock_d}{\kOut_d}
     \land \kOut_d \subseteq \kOut}
  {\jevalstmt{}{\Delta}{\Gamma}{\Omega}{\eswitch{p}{\mid \ov{\vlit_i \to \sblock_i}}{(\mid \_ \to \sblock_d)^?}}{\kOut}}

\inferrule*[lab=\rulename{Eval-Match-Cons}]
  {\jplaceg{\Gamma}{\Omega}{p}{\kimmut}{\tcons{T}{n}{\ov{\tau}}{\ov{\upsilon}}}{\pi} \\
   l < \dlen{\ov{\dcons{T}{n_l} \to \sblock_l}} \\
   n_l = n \\\\
   \jevalblock{}{\Delta}{\Gamma}{\Omega}{\sblock_l}{\kOut_l} \\
   \kOut_l \subseteq \kOut}
  {\jevalstmt{}{\Delta}{\Gamma}{\Omega}{\ematch{p}{\mid \ov{\dcons{T}{n_l} \to \sblock_l}}}{\kOut}}

\inferrule*[lab=\rulename{Eval-Match-Adt}]
  {\jplaceg{\Gamma}{\Omega}{p}{\kimmut}{\tadt{T}{\ov{\alpha_i}}{\ov{\tau_j}}}{\pi} \\
   \dlookup{T} = T_d \\\\
   \forall k.\; n_k < \dlen{\dfield{T_d}{constructors}} \\
   \forall n < \dlen{\dfield{T_d}{constructors}}.\; \exists k.\; n_k = n \\\\
   \forall k.\; \dlen{\ov{\gamma_{k,l}}} = \dlen{\dconsexists{T_d}{n_k}} \land
     \pfreshv{\ov{\gamma_{k,l}}}{\plfts{\Gamma}} \land
     \Gamma_k = \lextend{\Gamma}{\ov{\gamma_{k,l}}}{\emptyset} \\\\
   \forall k.\; \dconsexists{T_d}{n_k} \neq \pempty \Rightarrow \pnoshared{\Omega}{\pi} \\\\
   \forall k.\; \jwrite{\Omega}{\pi}{\tcons{T}{n_k}{\ov{\tau_j}}{(\dfieldtypes{T_d}{n_k}{\ov{\alpha_i}}{\ov{\tau_j}}{\ov{\gamma_{k,l}}})}}{\Omega_k} \\\\
   \forall k.\; \jevalblock{}{\Delta}{\Gamma_k}{\Omega_k}{\sblock_k}{\kOut_k} \land \kOut_k \subseteq \kOut}
  {\jevalstmt{}{\Delta}{\Gamma}{\Omega}{\ematch{p}{\mid \ov{\dcons{T}{n_k} \to \sblock_k}}}{\kOut}}

\inferrule*[lab=\rulename{Eval-Match-Variants}]
  {\jplaceg{\Gamma}{\Omega}{p}{\kimmut}{\tvariants{T}{\ov{\tau_j}}{\vlookup{V}{m}}}{\pi} \\
   \dlookup{T} = T_d \\\\
   \forall k.\; n_k < \dlen{\dfield{T_d}{constructors}} \\
   \forall n, \ov{\upsilon}.\; \vlookup{V}{n} = \psome{\ov{\upsilon}} \Rightarrow \exists k.\; n_k = n \\\\
   \forall k, \ov{\upsilon}.\; \vlookup{V}{n_k} = \psome{\ov{\upsilon}} \Rightarrow\;
     \jwrite{\Omega}{\pi}{\tcons{T}{n_k}{\ov{\tau_j}}{\ov{\upsilon}}}{\Omega_k} \\\\
   \forall k, \ov{\upsilon}.\; \vlookup{V}{n_k} = \psome{\ov{\upsilon}} \Rightarrow\;
     \jevalblock{}{\Delta}{\Gamma}{\Omega_k}{\sblock_k}{\kOut_k} \land \kOut_k \subseteq \kOut}
  {\jevalstmt{}{\Delta}{\Gamma}{\Omega}{\ematch{p}{\mid \ov{\dcons{T}{n_k} \to \sblock_k}}}{\kOut}}

\inferrule*[lab=\rulename{Eval-Loop}]
  {\jlftctxle{\Gamma}{\Gamma_f} \\
   \jsubenv{}{\Delta}{\Gamma}{\Omega}{\Omega_f} \\
   \plfts{\Omega_f} \subseteq \Gamma_f \\
   \jevalblock{}{\Delta}{\Gamma_f}{\Omega_f}{\sblock}{\kOut} \\\\
   \forall \ostate{r'}{\Gamma'}{\Omega'} \in \kOut.\;
     r' \neq \runit \land (r' = \econtinue{0} \Rightarrow
       \jlftctxle{\Gamma'}{\Gamma_f} \land \jsubenv{}{\Delta}{\Gamma'}{\Omega'}{\Omega_f}) \\\\
   \kOut' = \{o' \mid \exists o \in \kOut.\; \olift{o} = o'\}}
  {\jevalstmt{}{\Delta}{\Gamma}{\Omega}{\eloop{\sblock}}{\kOut'}}

\inferrule*[lab=\rulename{Eval-Call}]
  {\dlookup{f} = f_d \\
   \dlen{\ov{\alpha_i}} = \dlen{\dfield{f_d}{lifetimes}} \\
   \dlen{\ov{\tau_j}} = \dlen{\dfield{f_d}{typeVars}} \\
   m = \dlen{\ov{op_k}} = \dlen{\dfield{f_d}{inputs}} \\\\
   \sigma = \{\dat{f_d}{lifetimes}{i} \shortmapsto \alpha_i,\;
     \dat{f_d}{typeVars}{j} \shortmapsto \tau_j\} \\
   \forall i.\; \alpha_i \in \Gamma \\
   \forall j.\; \jalllive{\Gamma}{\tau_j} \\
   \forall j.\; \pwellformed{\Delta}{\tau_j} \\\\
   \forall (\lconstr{\alpha}{\beta}) \in \dfield{f_d}{lifetimeConstraints}.\;
     \jlftle{\Gamma}{\lsubst{\sigma}{\alpha}}{\lsubst{\sigma}{\beta}} \\
   \forall j.\; \dat{f_d}{move}{j} \Rightarrow \pmoveable{}{\Delta}{\tau_j} \\\\
   \forall j.\; \dat{f_d}{copy}{j} \Rightarrow \pcopyable{}{\Delta}{\tau_j} \\
   \forall j.\; \dat{f_d}{forget}{j} \Rightarrow \jforgetbc{}{\Delta}{\Gamma}{\emptyset}{\kout}{\tau_j} \\\\
   \forall k < m.\; \jeval{}{\Delta}{\Gamma}{\Omega_k}{op_k}{\upsilon_k}{\Omega_{k+1}} \\
   \forall k.\; \jmsubtype{}{\Delta}{\Gamma}{\emptyset}{\mregular}{\upsilon_k}{\lsubst{\sigma}{\dat{f_d}{inputs}{k}.\kw{type}}} \\\\
   \tau_{\mathit{out}} = \lsubst{\sigma}{\dfield{f_d}{output}} \\
   \jplaceg{\Gamma}{\Omega_m}{p}{\kmut}{\tau_{\mathit{dest}}}{\pi_{\mathit{dest}}} \\
   \jforgetbc{}{\Delta}{\Gamma}{\emptyset}{\kout}{\tau_{\mathit{dest}}} \\\\
   \jcompat{}{\tau_{\mathit{out}}}{\tau_{\mathit{dest}}} \\
   \jwrite{\Omega_m}{\pi_{\mathit{dest}}}{\tau_{\mathit{out}}}{\Omega'}}
  {\jevalstmt{}{\Delta}{\Gamma}{\Omega_0}{\ecall{p}{f}{\ov{\alpha_i}}{\ov{\tau_j}}{\ov{op_k}}}{\{\ostate{\runit}{\Gamma}{\Omega'}\}}}

\inferrule*[lab=\rulename{Eval-CallPtr}]
  {\jeval{}{\Delta}{\Gamma}{\Omega}{op_f}{\tfnptr{\ov{\beta}}{\lftCstrs}{\ov{\tau_k}}{\tau_{\mathit{out}}}}{\Omega_0} \\
   \dlen{\ov{\alpha_i}} = \dlen{\ov{\beta}} \\
   \forall i.\; \alpha_i \in \Gamma \\\\
   \forall k.\; \tau'_k = \tau_k[\ov{\alpha_i}/\ov{\beta}] \\
   \tau'_{\mathit{out}} = \tau_{\mathit{out}}[\ov{\alpha_i}/\ov{\beta}] \\
   \Gamma \vdash \lftCstrs[\ov{\alpha_i}/\ov{\beta}] \\
   \forall k.\; \jalllive{\Gamma}{\tau'_k} \\
   \jalllive{\Gamma}{\tau'_{\mathit{out}}} \\\\
   m = \dlen{\ov{op_k}} = \dlen{\ov{\tau_k}} \\
   \forall k < m.\; \jeval{}{\Delta}{\Gamma}{\Omega_k}{op_k}{\upsilon_k}{\Omega_{k+1}} \\
   \forall k.\; \jmsubtype{}{\Delta}{\Gamma}{\emptyset}{\mregular}{\upsilon_k}{\tau'_k} \\\\
   \jplaceg{\Gamma}{\Omega_m}{p}{\kmut}{\tau_{\mathit{dest}}}{\pi_{\mathit{dest}}} \\
   \jforgetbc{}{\Delta}{\Gamma}{\emptyset}{\kout}{\tau_{\mathit{dest}}} \\
   \jcompat{}{\tau'_{\mathit{out}}}{\tau_{\mathit{dest}}} \\
   \jwrite{\Omega_m}{\pi_{\mathit{dest}}}{\tau'_{\mathit{out}}}{\Omega'}}
  {\jevalstmt{}{\Delta}{\Gamma}{\Omega}{\ecallptr{p}{op_f}{\ov{\alpha_i}}{\ov{op_k}}}{\{\ostate{\runit}{\Gamma}{\Omega'}\}}}

\inferrule*[lab=\rulename{Eval-Switch-Symbolic}]
  {\jplaceg{\Gamma}{\Omega}{p}{\kimmut}{\tsymb{s}{\tbool}}{\pi} \\\\
   \Omega_{\ktrue} = \pexpand{s}{\ktrue}{\Omega} \\
   \jevalblock{}{\Delta}{\Gamma}{\Omega_{\ktrue}}{\sblock_{\ktrue}}{\kOut_{\ktrue}} \\\\
   \Omega_{\kfalse} = \pexpand{s}{\kfalse}{\Omega} \\
   \jevalblock{}{\Delta}{\Gamma}{\Omega_{\kfalse}}{\sblock_{\kfalse}}{\kOut_{\kfalse}} \\\\
   \kOut_{\ktrue} \cup \kOut_{\kfalse} \subseteq \kOut}
  {\jevalstmt{}{\Delta}{\Gamma}{\Omega}{\eswitch{p}{\mid \ktrue \to \sblock_{\ktrue}}{\mid \kfalse \to \sblock_{\kfalse}}}{\kOut}}
\end{mathparpagebreakable}

Note that when evaluating a block, we may apply a reorganization at any time.

\begin{mathparpagebreakable}
\inferrule*[lab=\rulename{Eval-Block-Empty}]
  {\jreorg{}{\Delta}{\Gamma}{\Omega}{\Gamma'}{\Omega'}}
  {\jevalblock{}{\Delta}{\Gamma}{\Omega}{\bnil}{\{\ostate{\runit}{\Gamma'}{\Omega'}\}}}

\inferrule*[lab=\rulename{Eval-Block-Seq}]
  {\jreorg{}{\Delta}{\Gamma}{\Omega}{\Gamma'}{\Omega'} \\
   \jevalstmt{}{\Delta}{\Gamma'}{\Omega'}{s}{\kOut} \\\\
   \forall o \in \kOut.\; \forall \Gamma_o\, \Omega_o.\;
     o = \ostate{\runit}{\Gamma_o}{\Omega_o} \Rightarrow
     \jevalblock{}{\Delta}{\Gamma_o}{\Omega_o}{\sblock}{\kOut_o} \\\\
   \forall o \in \kOut.\; (\forall \Gamma_o\, \Omega_o.\; o \neq \ostate{\runit}{\Gamma_o}{\Omega_o})
     \Rightarrow \kOut_o = \{o\} \\
   \kOut' = \textstyle\bigcup_{o \in \kOut} \kOut_o}
  {\jevalblock{}{\Delta}{\Gamma}{\Omega}{\bcons{s}{\sblock}}{\kOut'}}
\end{mathparpagebreakable}

\fi

\end{document}